\documentclass[lettersize,journal,10pt]{IEEEtran}
\usepackage{amsmath,amsfonts}
\usepackage{algorithmic}
\usepackage{algorithm}
\usepackage{array}
\usepackage{textcomp}
\usepackage{stfloats}
\usepackage{url}
\usepackage{verbatim}
\usepackage{graphicx}
\usepackage{cite}
\usepackage[nolist,nohyperlinks]{acronym}
\begin{acronym}
    \acro{HAP}{High-altitude platform station}
    \acro{NTN}{Non-terrestrial network}
    \acro{LEO}{low Earth orbit}
    \acro{TBS}{Terrestrial Base Stations}
    \acro{CCDF}{complementary cumulative density function}
    \acro{CDF}{cumulative density function}
    \acro{PDF}{probability density function}
    \acro{PPP}{Poisson point process}
    \acro{BPP}{binomial point process}
    \acro{SINR}{signal-to-interference-plus-noise ratio}
    \acro{SIR}{signal-to-interference ratio}
    \acro{SNR}{signal-to-noise ratio}
    \acro{LOS}{line-of-sight}
    \acro{NLOS}{non line-of-sight}
    \acro{PGFL}{probability generating functional}
    \acro{5G}{fifth generation}
    \acro{PLP}{Poisson line process}
    \acro{BLP}{binomial line process}
    \acro{SG}{Stochastic geometry}
    \acro{PLE}{path-loss exponent}
    \acro{NOMA}{non-orthogonal multiple access}
    \acro{UE}{user equipment}
    \acro{CEE}{coverage energy efficiency}
    \acro{SCR-PCP}{small-circle ring Poisson Cox process}
    \acro{SCR-BCP}{small-circle ring binomial Cox process}
    \acro{SAGIN}{space-air-ground integrated network}
    \acro{RF}{radio-frequency}
    \acro{L2G}{LEO-to-ground}
    \acro{L2H}{LEO-to-HAPs}
    \acro{H2G}{HAPs-to-ground}
    \acro{FSO}{free-space optical}
    \acro{UAV}{unmanned aerial vehicle}
    \acro{CSP}{conditional success probability}
    \acro{MD}{meta distribution}
\end{acronym}

\usepackage{subfig}

\usepackage{xcolor}
\usepackage{float}
\usepackage{svg}
\usepackage{pdfpages}
\usepackage{comment}

\usepackage{graphicx,wrapfig,lipsum}
\usepackage{rotating}
\usepackage{amsmath, amssymb, amsthm}
\usepackage{stmaryrd}
\usepackage{tikz}
\usepackage{verbatim}
\usepackage{url}
\usepackage[utf8]{inputenc}
\usepackage[english]{babel}

\newtheorem{theorem}{Theorem}[]
\newtheorem{corollary}{Corollary}[]

\newtheorem{lemma}[]{Lemma}

\usepackage{multicol}

\usepackage{scalerel}
\usepackage{multicol}
\usepackage{setspace}
\newtheorem{definition}{Definition}
\usepackage{booktabs}
\usepackage{bbm}
\usepackage[normalem]{ulem}
\usepackage{color}
\usepackage{dsfont}
\usepackage{bm}
\usepackage{setspace}

\usetikzlibrary{automata}
\usetikzlibrary{arrows}
\usetikzlibrary{shapes.geometric, arrows}
\usepackage[]{footmisc}
\usetikzlibrary{positioning}
\usetikzlibrary{calc}
\usetikzlibrary{arrows}
\usepackage{dirtytalk}
\allowdisplaybreaks

\usepackage{lipsum}

\usepackage[margin = 0.2cm]{caption}
\usepackage{mathtools}
\usepackage{csquotes}

\makeatletter
\newcommand{\svast}{\bBigg@{2}}
\newcommand{\vast}{\bBigg@{3}}
\newcommand{\Vast}{\bBigg@{4}}
\makeatother

\usepackage{multirow}
\usepackage{tabularx}

\begin{document}

% \title{Coverage and Reliability of LEO-HAP Networks: A Spherical Stochastic Geometry Framework}
\title{Large-Scale Modeling and Reliability Analysis of Integrated LEO-HAP Networks}

\author{
\IEEEauthorblockN{Mohammad~Taha~Shah}, {\it Graduate Student Member, IEEE}, \IEEEauthorblockN{ Mohamed-Slim~Alouini}, {\it Fellow, IEEE}
\thanks{Mohammad Taha Shah and Mohamed-Slim Alouini are with the CEMSE division, KAUST, Thuwal, Saudi Arabia, 23955-6900; Email: \{mohammadtaha.shah, slim.alouini\}@kaust.edu.sa}
\vspace*{-0.4cm}
}

\maketitle

\begin{abstract}
Assessing the reliability of integrated low Earth orbit (LEO) satellite and high-altitude platform (HAP) networks requires spatial models that preserve orbital structure, localized patrol geometry, and link visibility. This paper develops a unified spherical stochastic geometry framework for direct LEO-to-ground (L2G) communication and two-hop LEO-HAP-ground relaying. The satellite tier comprises a fixed number of independently oriented orbital planes with a fixed satellite population per plane, while the HAP tier follows a small-circle ring binomial cluster process (SCR-BCP) with spherical Poisson anchors supporting fixed platform populations on tangent-plane patrol rings. The relay architecture combines a noise-limited free-space optical feeder link under Gamma-Gamma turbulence with an interference-limited radio-frequency access link. Accounting for link-specific elevation constraints and structured interference, we derive nearest-visible serving-distance distributions and generalized moments of the conditional success probabilities (CSPs), and establish end-to-end moment factorization across independent isotropic tiers. These results yield a unified characterization of coverage probability, meta distribution (MD), successful relay transmission density, and local delay under slotted ALOHA. The numerical results identify regimes in which relaying compensates for limited direct visibility or strong direct-link interference, whereas direct transmission can be preferable at intermediate constellation populations. The results further reveal how patrol geometry, platform population, and deployment density jointly shape the trade-off between link reliability, spatial transmission efficiency, and delay. Moreover, maximizing successful relay transmission density and minimizing local delay call for distinct transmission probabilities, underscoring the need to co-design aerial deployment and channel access.
\end{abstract}
\begin{IEEEkeywords}
Non-terrestrial networks, low Earth orbit satellites, high-altitude platforms, spherical stochastic geometry, meta distribution.
\end{IEEEkeywords}

\section{Introduction}
\subsection{Background and Practical Motivation}
\acp{NTN} are increasingly recognized as an important means of extending the coverage, capacity, and resilience of future wireless systems beyond the limits of terrestrial infrastructure \cite{giordani2020non,azari2022evolution}. By complementing ground networks with satellite and aerial platforms, they can provide connectivity to remote and sparsely populated regions, maintain service continuity during terrestrial-network disruptions, and supply additional capacity in congested areas. Within this broader vision, \acp{SAGIN} jointly employs the satellite, aerial, and terrestrial segments to provide scalable and globally connected communication services \cite{liu2018space}. Their principal advantage lies in the complementary capabilities of the constituent tiers: satellites provide broad and potentially global coverage, whereas aerial platforms offer flexible regional service and shorter communication links to ground users.

Among the non-terrestrial platforms, \ac{LEO} satellite constellations have become a prominent architecture for broadband communications because of their relatively low propagation latency, high throughput, and ability to provide wide-area coverage through large-scale deployments \cite{kodheli2020satellite,handley2019using}. Practical systems are organized into structured orbital configurations, such as Walker constellations, with multiple orbital planes populated by several satellites to provide approximately uniform global or regional coverage \cite{walker1984satellite,kodheli2020satellite}. Their high orbital velocity, however, produces rapidly changing topology, intermittent visibility, and frequent handovers, which complicate the reliable and continuous provision of ground connectivity. \acp{HAP} operating in the stratosphere provide a complementary aerial layer with wide service footprints, flexible deployment, and a high probability of line-of-sight connectivity \cite{mohammed2011role,kurt2021vision}. They can support access, backhaul, and relay communications and, in particular, enable a two-hop \ac{LEO}-\ac{HAP}-ground route whose space-to-air feeder and air-to-ground access links can be designed according to their distinct propagation and interference conditions.

Characterizing large-scale \ac{LEO}-\ac{HAP} networks remains analytically challenging because they couple multiple structured spatial tiers with Earth curvature, elevation-dependent visibility, and heterogeneous propagation and interference conditions. While constellation-level simulations can model specific deployments in detail, their computational cost grows rapidly with the number of orbital planes, satellites, patrol regions, and aerial platforms, while yielding limited analytical insight into design trade-offs. \ac{SG} offers a complementary approach by representing network entities through spatial point processes and enabling tractable characterization of serving distances, aggregate interference, coverage probability, and reliability \cite{haenggi2013stochastic}. For non-terrestrial systems, such models must additionally preserve spherical geometry, structured orbital or patrol trajectories, and visibility constraints imposed by the Earth horizon \cite{wang2025modeling}.

\subsection{Related Work and Research Gaps}
Existing studies relevant to the considered architecture can be grouped into the research areas discussed below. Although these studies provide valuable analytical tools, their spatial abstractions and performance objectives differ substantially, and a unified treatment remains limited.

\subsubsection{\ac{LEO} Satellite Network Models} Early \ac{SG}-based studies modeled \ac{LEO} satellites as isotropic point processes on spherical shells. Homogeneous spherical \acp{PPP} and \acp{BPP} enabled tractable characterization of nearest-satellite distances, coverage probability, aggregate interference, and achievable rate while explicitly preserving Earth curvature \cite{okati2020downlink,talgat2020nearest,talgat2020stochastic}. Okati \emph{et al.}~\cite{okati2020downlink}, for example, represented a finite satellite population by a spherical \ac{BPP} and derived downlink coverage and average-rate expressions. Talgat \emph{et al.}~\cite{talgat2020nearest,talgat2020stochastic} established nearest-neighbor and contact-distance distributions for spherical satellite processes, thereby providing a basis for comparing the finite-population fidelity of \acp{BPP} with the analytical tractability of \acp{PPP}. Subsequent studies enriched these shell-based models by considering randomly distributed users, shadowed-Rician propagation, and concentric-sphere downlink analysis \cite{na2021performance,jung2022performance,park2022tractable}. Further extensions account for distance-dependent shadowing and heterogeneous satellite altitudes through spherical point processes with random heights \cite{choi2024low,kim2023spherical}. Wang \emph{et al.}~\cite{wang2025modeling} provide a broader taxonomy of non-orbital, stochastic-orbital, and fixed-orbital satellite formulations.

Although isotropic shell models preserve spherical geometry, they generally treat satellites as exchangeable points and suppress the dependence induced by common orbital planes. Authors in \cite{choi2024novel} addressed this limitation through an orbit-aware Cox model in which random orbital planes are generated first and subsequently populated by one-dimensional satellite \acp{PPP}. This hierarchical construction preserves the spatial correlation among satellites on the same orbit and enables tractable analysis of randomly generated constellations. Unlike Poisson-populated orbital models or deterministic constellation descriptions, we use a finite orbit-based process with exactly $N$ independently oriented planes and $M$ independently and uniformly positioned satellites per plane. The model therefore retains common-orbit dependence while exposing both constellation dimensions as design parameters, and is integrated with an anchored patrol-based \ac{HAP} tier.

\subsubsection{Trajectory-Aware and Network-Scale \ac{HAP} Models} Research on \ac{HAP} communication networks has developed along two related directions. The first treats the flight trajectory as part of the communication-system design. Existing work has jointly considered communication performance and aerodynamic constraints for solar-powered \acp{HAP} \cite{javed2023interdisciplinary}, repetitive or circular trajectories with beam steering to maintain fixed ground cells \cite{hsieh2020uav}, trajectory optimization for nonuniform user distributions \cite{mori2023haps}, mobility-induced channel variations in circular-flight \ac{FSO} backhauling \cite{elamassie2024channel}, and urban downlink performance for a circularly patrolling \ac{HAP} \cite{jang2026analytical}. These studies generally focus on individual platforms, prescribed fleets, or deterministic service regions rather than network-scale dependence among geographically distributed station-keeping regions. Related trajectory-constrained models for lower-altitude aerial networks combine \ac{SG} with multi-purpose \ac{UAV} trajectory design \cite{qin2023stochastic} or model aerial base stations along finite corridors using one-dimensional point processes, shadowing-aware association, and interference analysis \cite{armeniakos2026performance}. These frameworks provide a methodological precedent for trajectory-constrained aerial point processes; however, their geometries primarily describe open planar corridors rather than geographically anchored, closed patrols on the spherical Earth.

A complementary body of work addresses \acp{HAP} at the network scale, including \ac{HAP}-terrestrial spectrum sharing \cite{wei2023spectrum}, spherical deployments with directional beams \cite{lou2025coverage}, percolation-based connectivity \cite{lin2025connectivity}, and island and maritime coverage \cite{lin2026haps}. These models capture spatial randomness, interference, and propagation effects but generally omit the dependence between geographical service centers and platform patrol trajectories. At network scale, this dependence affects both the serving geometry and the spatial concentration of co-channel interferers. Shah \emph{et al.}~\cite{shah2026spherical} introduced the \ac{SCR-PCP} and \ac{SCR-BCP} to represent this anchor-loiter relationship through spherical \ac{PPP} anchors and localized tangent-plane patrol rings. Their standalone \ac{HAP} framework, however, does not include an orbit-structured \ac{LEO} tier or end-to-end relay reliability.

\subsubsection{Integrated \ac{SAGIN} and Relay Architectures} Beyond the separate analysis of satellite and aerial networks, \ac{SG} has increasingly been applied to integrated space-air-ground architectures \cite{cui2022space,chen2025space}. Tian \emph{et al.}~\cite{tian2022stochastic} analyzed cooperative satellite-\ac{UAV} systems under stochastic aerial deployments and derived outage-probability and ergodic-capacity expressions, while Song \emph{et al.}~\cite{song2022cooperative} developed a unified framework for multi-tier communication under heterogeneous spatial deployments. These studies demonstrate the potential benefit of an intermediate aerial relay but employ spatial abstractions different from the structured orbital and patrol models considered here. Broader frameworks have considered interactions among terrestrial, aerial, maritime, and satellite segments \cite{xu2023space}, as well as clustered users, aerial vehicles, and satellites on concentric spherical shells \cite{liu2024space}. For \ac{HAP}-assisted relaying, Tarhouni \emph{et al.}~\cite{tarhouni2025performance} analyzed access and backhaul rates and backhaul-rate exceedance under \ac{RF}/\ac{FSO} communications using concentric-shell deployments. Complementarily, \cite{swaminathan2021haps} studied single-hop and \ac{HAP}-relayed hybrid \ac{FSO}/\ac{RF} satellite uplinks under turbulence and pointing errors and quantified the reliability benefits of aerial relaying and \ac{RF} backup.

Despite these advances, integrated-network studies typically rely on less structured spatial abstractions than standalone tier models. Satellites are commonly modeled as isotropic spherical point processes without common-orbit dependence, whereas aerial platforms are treated as independent or static points on a spherical shell. Consequently, existing integrated frameworks do not combine a dimensioned orbit-based \ac{LEO} constellation with geographically anchored patrol rings carrying fixed-size \ac{HAP} fleets.

\subsubsection{Fine-Grained Reliability in \acp{NTN}} The \emph{\ac{MD}} overcomes this limitation by characterizing the distribution of the \ac{CSP} across spatial realizations through its generalized moments \cite{haenggi2015meta}, quantifying the fraction of links that satisfy a prescribed reliability level for a given \ac{SIR}, \ac{SINR}, or \ac{SNR} threshold. Recent \ac{NTN} studies have applied this framework to narrow-beam \ac{LEO} uplinks \cite{angervuori2025meta}, downlink \ac{LEO}-terrestrial millimeter-wave relay networks via a Beta approximation \cite{lin2021fine}, and \ac{UAV}-assisted cellular networks with probabilistic \ac{LOS} propagation and mean local delay \cite{shi2022meta}. Although \cite{kurt2021vision} highlights the relevance of \ac{MD} analysis for \acp{HAP}, dedicated network-scale patrol-based treatments remain limited. Random and probabilistic medium access has also been studied extensively in satellite and aerial communication systems, ranging from conventional ALOHA to more advanced schemes for machine-type and IoT traffic \cite{casini2007contention,le2024survey}. Nevertheless, existing random-access and \ac{MD} studies do not jointly account for a finite orbit-based \ac{LEO} constellation, geographically anchored \acp{HAP}, visibility constraints on platform locations, and two-hop hybrid \ac{FSO}/\ac{RF} relaying. In this work, we adopt slotted ALOHA as a tractable co-channel activity model for the \ac{HAP} tier to examine how patrol geometry and fleet dimensioning shape the transmission policies.

\subsection{Motivation and Scope of the Proposed Framework}
\label{subsec:motivation_scope}
The preceding gaps motivate a unified spherical \ac{SG} framework that couples a dimensioned orbit-based \ac{LEO} constellation with a patrol-based \ac{HAP} tier \cite{shah2026spherical}, while maintaining analytical tractability. Quasi-stationary \ac{HAP} operation does not imply physical immobility. Fixed-wing platforms maintain flight near designated service regions, motivating geographically anchored patrol models supported by engineering studies and flight demonstrations \cite{itu2018haps,hapsalliance2021flight,belmekki2024cellular, softbank2025haps}. In particular, ITU-R Report F.2439-0 specifies bounded cylindrical station-keeping regions with representative maximum horizontal flight radii of $1$--$5$~km. A circular trajectory therefore provides a canonical and analytically tractable representation of bounded station keeping, without implying that every platform follows a perfect circle. This abstraction preserves the dependence between the actual platform location and its service-region center, which affects both the feeder and access link geometries.

We investigate two downlink architectures under link-specific elevation constraints imposed on the actual three-dimensional node locations. Here, $\mathrm L$, $\mathrm H$, and $\mathrm G$ denote the \ac{LEO}, \ac{HAP}, and ground tiers, respectively, and the ordering in each link label identifies the transmitter and receiver; the numeral ``2'' is read as ``to.'' Thus, L2G, L2H, and H2G denote the \ac{LEO}-to-ground, \ac{LEO}-to-\ac{HAP}, and \ac{HAP}-to-ground downlinks, respectively. In Model~1, the typical ground user connects directly to its nearest visible \ac{LEO} satellite over an \ac{RF} \ac{L2G} link. In Model~2, communication proceeds over a two-hop decode-and-forward \ac{LEO}-\ac{HAP}-ground route comprising a noise-limited \ac{FSO} \ac{L2H} feeder link and an interference-limited \ac{RF} \ac{H2G} access link. Direct transmission avoids the two-hop reliability requirement, whereas relaying can compensate for limited direct visibility or strong \ac{L2G} interference. To regulate co-channel interference in Model~2, we introduce independent slotted-ALOHA activity on the \ac{H2G} tier while retaining static nearest-visible-\ac{HAP} association. The scope of the framework is geometry-driven performance rather than mobility, handover, queueing, or packet-level contention dynamics.

\subsection{Contributions}
The main contributions are summarized as follows.
\begin{itemize}
    \item We develop a spherical \ac{SG} framework that combines a finite orbit-based \ac{LEO} constellation with an \ac{SCR-BCP} \ac{HAP} tier. The model preserves both same-orbit satellite dependence and anchor-patrol \ac{HAP} dependence, and accommodates direct \ac{L2G} communication and two-hop \ac{LEO}-\ac{HAP}-ground relaying under link-specific elevation constraints on the actual platform locations.
    \item We derive the nearest-visible serving-distance distributions and generalized moments of the \acp{CSP} for the \ac{L2G}, \ac{L2H}, and \ac{H2G} links, accounting for finite orbital geometry, Gamma-Gamma optical turbulence, and both same-ring and other-ring \ac{H2G} interference. Using tier independence, satellite isotropy, and the common \ac{HAP} radial distance, we prove that the end-to-end relay moments factorize into the corresponding hop moments, from which the link and relay coverage probabilities follow as first moments.
    \item Under slotted ALOHA with static nearest-visible-\ac{HAP} association, we use the generalized moments to characterize the constituent and end-to-end \acp{MD}, successful relay transmission density, and local-delay metric. We formulate separate transmission-probability optimization problems for maximizing spatial transmission efficiency and minimizing local delay.
    \item We validate the direct-link coverage analysis through three-dimensional Monte Carlo simulations and conduct a systematic numerical study of the direct and relay-assisted architectures. The results clarify how the constellation structure, patrol deployment, visibility constraints, propagation conditions, and channel-access policy jointly affect coverage, fine-grained reliability, spatial transmission efficiency, and local delay. This evaluation identifies the operating regimes in which direct transmission or \ac{HAP}-assisted relaying is preferable and provides guidelines for the joint configuration of the satellite constellation, \ac{HAP} tier, and medium-access parameters.
\end{itemize}

\subsection{Notation and Organization}
\label{subsec:notation_organization}
Throughout the paper, bold symbols denote three-dimensional locations or vectors, while scalar symbols denote distances, angles, and system parameters. In the link labels \ac{L2G}, \ac{L2H}, and \ac{H2G}, the numeral ``2'' means ``to,'' and the ordering identifies the transmitter and receiver tiers. The corresponding mathematical subscripts $\mathrm{LG}$, $\mathrm{LH}$, and $\mathrm{HG}$ follow the same ordering. Thus, $D_{\rm LG}$, $D_{\rm LH}$, and $D_{\rm HG}$ denote the serving distances of the \ac{LEO}-to-ground, \ac{LEO}-to-\ac{HAP}, and \ac{HAP}-to-ground links, respectively. For two nonzero position vectors, $\angle(\mathbf x,\mathbf y)$ denotes their geocentric separation angle. We identify a point process with its set of locations when writing node membership or summing over its points. Angles are measured in radians unless degrees are stated explicitly. The principal notation is summarized in Table~\ref{tab:not_table}.

The remainder of the paper is organized as follows. Section~\ref{sec:system_model} introduces the \ac{LEO} constellation, the patrol-based \ac{HAP} tier, the visibility constraints, and the hybrid \ac{RF}/\ac{FSO} channel models. Section~\ref{sec:spatial_coverage} derives the nearest-visible serving-distance statistics for the three links. Section~\ref{sec:conditional_reliability} establishes the \acp{CSP} of the direct link and the relay-assisted architecture. Section~\ref{sec:meta_distribution} characterizes the \acp{MD} and generalized moments of the \acp{CSP}. Section~\ref{sec:numerical_results} validates the analytical results, investigates the effects of the main system parameters, and provides network-design insights. Finally, Section~\ref{sec:conclusion} concludes the paper.
\begin{table}[t]
\small
\centering
\renewcommand{\arraystretch}{1.1}
\setlength{\tabcolsep}{4pt}
\renewcommand\tabularxcolumn[1]{m{#1}} % Vertically centers X-column text so l/c columns align to the middle
\begin{tabularx}{\linewidth}{|c|X|}
\hline
\textbf{Symbol} & \multicolumn{1}{c|}{\textbf{Definition}} \\
\hline
\hline
$R_{\rm L},R_{\rm H},R_{\rm F}$ &
Satellite, patrol-anchor, and actual HAP shell radii. \\
\hline
$h_{\rm L},h_{\rm H},H_{\rm F}$ &
Satellite, patrol-anchor, and actual HAP altitudes. \\
\hline
$N,M$ &
Number of orbital planes and satellites per plane. \\
\hline
% $d_{\rm sh}(\chi;R_1,R_2)$ & Euclidean distance between two nodes. \\
% \hline
$D_{\min}^{\rm LG},D_{\min}^{\rm HG},D_{\min}^{\rm LH}$ & Minimum attainable distances of the \ac{L2G}, \ac{H2G}, and \ac{L2H} links, respectively. \\
\hline
$\mathbf X_0$ & Location of the satellite serving the typical user in the direct \ac{L2G} architecture. \\
\hline
$\zeta$ & Minimum geocentric separation between an orbit and the receiver's radial direction. \\
\hline
$\lambda_{\rm u}$ & Surface intensity of the patrol-anchor process. \\
\hline
$\varphi_i$ & Geocentric angle between patrol anchor $i$ and the typical ground user. \\
\hline
$a$ & Euclidean radius of tangent-plane patrol ring. \\
\hline
$n_{\rm H}$ & Number of \acp{HAP} assigned to each patrol ring. \\
\hline
$\alpha_{i,k}$ & Patrol phase of \ac{HAP} $k$ on patrol ring $i$. \\
\hline
$\mathbf Y_0$ & Location of the nearest visible \ac{HAP} serving the typical ground user. \\
\hline
$\varphi_{\rm s},\alpha_{\rm s}$ & Anchor angle and local patrol phase associated with the serving \ac{HAP}. \\
\hline
$E_{\min}^{\rm LG},E_{\min}^{\rm HG},E_{\min}^{\rm LH}$ & Minimum elevation angles of the \ac{L2G}, \ac{H2G}, and \ac{L2H} links, respectively. \\
\hline
$\mathcal D_{\rm LG},\mathcal D_{\rm HG},\mathcal D_{\rm LH}$ & Maximum eligible distances imposed by the corresponding elevation masks. \\
\hline
$\theta_{\max}^{\rm LG}, \phi_{\max}^{\rm HG}, \psi_{\max}^{\rm LH}$ & Maximum visible geocentric separation for the \ac{L2G}, \ac{H2G}, and \ac{L2H} links, respectively. \\
\hline
$\theta_0,\phi_0,\psi_{\rm LH}$ & Serving-link geocentric angles of the \ac{L2G}, \ac{H2G}, and \ac{L2H} links, respectively. \\
\hline
$D_{\rm LG}, D_{\rm HG}$ & Distance from the typical ground user to its serving \ac{LEO} satellite and \ac{HAP} respectively. \\
\hline
$D_{\rm LH}$ & Distance from the serving \ac{HAP} to its associated feeder \ac{LEO} satellite. \\
\hline
$\tau_{\rm LG},\tau_{\rm HG},\tau_{\rm LH}$ & Target thresholds of the \ac{L2G}, \ac{H2G}, and \ac{L2H} links, respectively. \\
\hline
$p_{\rm A}$ & Slotted-ALOHA transmission probability. \\
\hline
$P_s(\boldsymbol{\tau}\mid\mathcal G)$ & Conditional end-to-end relay success probability. \\
\hline
$P_{{\rm c},{\rm L2G}}$ & \ac{L2G} coverage probability. \\
\hline
$P_{{\rm c},{\rm H2G}},P_{{\rm c},{\rm L2H}}$ & Coverage probabilities of the \ac{H2G} access link and the \ac{L2H} feeder link, respectively. \\
\hline
$P_{{\rm c},{\rm r}}$ & End-to-end coverage probability of the relay-assisted architecture. \\
\hline
$\mathcal S$ & Successful relay transmission density. \\
\hline
$\mathcal D$ & Mean local delay. \\
\hline
\end{tabularx}
\caption{Principal notation used throughout the paper.}
\label{tab:not_table}
\end{table}

\section{System Model and Network Geometry}
\label{sec:system_model}
We consider a vertical multi-tier \ac{SAGIN} comprising terrestrial users, patrol-based \acp{HAP}, and \ac{LEO} satellites. The Earth's center is the origin of a three-dimensional Cartesian coordinate system, and $\mathbb S_R\triangleq\{\mathbf x\in\mathbb R^3:\|\mathbf x\|=R\}$ denotes a spherical shell of radius $R$. Let $R_{\rm e}$ denote the Earth radius. The \ac{LEO} constellation and the \ac{HAP} anchor process are independent and isotropic. We may therefore place the typical ground user at the North Pole, $\mathbf n=(0,0,R_{\rm e})$, without loss of generality. We consider two downlink architectures:
\begin{enumerate}
    \item \textbf{Model~1: Standalone \ac{LEO} network.} The typical ground user is served by its nearest visible \ac{LEO} satellite through an \ac{RF} \ac{L2G} link.
    \item \textbf{Model~2: \ac{LEO}-\ac{HAP} relay network.} The typical ground user is served by its nearest visible \ac{HAP}, which receives its feeder signal from the nearest \ac{LEO} satellite visible to that HAP. The resulting decode-and-forward path comprises an \ac{FSO} \ac{L2H} feeder link and an \ac{RF} \ac{H2G} access link.
\end{enumerate}
Both architectures use the same finite orbit-based \ac{LEO} model.

\subsection{Multi-Tier Spatial Point Process Framework}
\subsubsection{Tier 1: \ac{LEO} Satellite Orbit Model}
The satellites lie on $\mathbb S_{R_{\rm L}}\triangleq\{\mathbf x\in\mathbb R^3:\|\mathbf x\|=R_{\rm L}\}$, where $R_{\rm L}\triangleq R_{\rm e}+h_{\rm L}$ and $h_{\rm L}>0$ is the satellite altitude. The constellation contains exactly $N$ independently oriented orbital planes, each carrying exactly $M$ satellites. 

For orbital plane $\ell$, let $(\Theta_\ell,\Phi_\ell)\in[0,\pi)\times[0,\pi)$ specify a representative unit normal $\mathbf m_\ell = \left( \sin\Phi_\ell\cos\Theta_\ell, \sin\Phi_\ell\sin\Theta_\ell, \cos\Phi_\ell \right).$ Antipodal normals describe the same orbital plane. Selecting one representative from each antipodal pair, the isotropic orientation density is $f_{\Theta,\Phi}(\theta,\phi)=\frac{\sin\phi}{2\pi}$, $(\theta,\phi)\in[0,\pi)\times[0,\pi).$ The corresponding great-circle orbit is $l_\ell \triangleq \left\{ \mathbf x\in\mathbb S_{R_{\rm L}}: \mathbf x\cdot\mathbf m_\ell=0 \right\}$, $\ell=1,\ldots,N.$ Let $\mathbf b_{\ell,1}$ and $\mathbf b_{\ell,2}$ be orthonormal vectors perpendicular to $\mathbf m_\ell$. Conditioned on the orbital planes, the satellite phases $\omega_{\ell,j}$ are independent and uniformly distributed on $[0,2\pi)$, and satellite $j$ on orbit $\ell$ is located at
\begin{align}
    \mathbf X_{\ell,j} &= R_{\rm L} \left[ \cos(\omega_{\ell,j})\mathbf b_{\ell,1} + \sin(\omega_{\ell,j})\mathbf b_{\ell,2} \right],
    \label{eq:LEO_position_system}
\end{align}
where $j=1,\ldots,M$. The resulting satellite point process is $\Psi_{\rm L} = \sum_{\ell=1}^{N} \sum_{j=1}^{M} \delta_{\mathbf X_{\ell,j}},$ where $\delta_{\mathbf x}$ denotes a unit point mass at $\mathbf x$. This construction retains the spatial dependence induced by satellites sharing an orbital plane.

\subsubsection{Tier 2: Patrol-Based \ac{HAP} Relay Model}
The \ac{HAP} tier follows the \ac{SCR-BCP} construction in~\cite{shah2026spherical}. Its loitering centers, referred to as patrol anchors, form a homogeneous \ac{PPP} $\Phi_{\rm u}$ on $\mathbb S_{R_{\rm H}}\triangleq\{\mathbf x\in\mathbb R^3:\|\mathbf x\|=R_{\rm H}\}$, where $R_{\rm H}\triangleq R_{\rm e}+h_{\rm H}$ and $h_{\rm H}>0$ is the anchor altitude. The surface intensity $\lambda_{\rm u}$ is measured in anchors per unit area of this anchor shell.

\begin{figure}[t]
    \centering
    \includegraphics[trim={0.15cm 0.5cm 0.35cm 0.25cm},clip,width=0.45\textwidth]{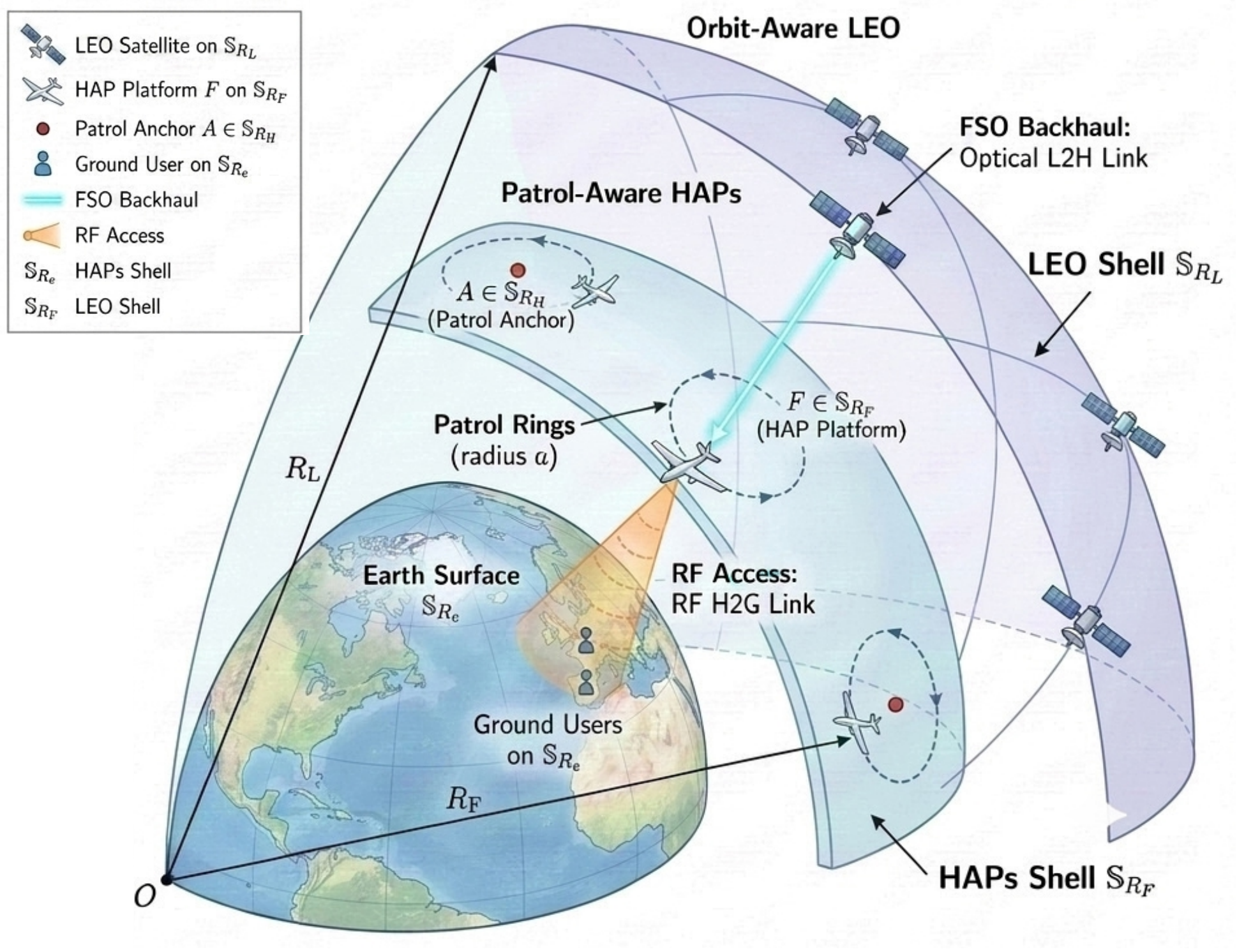}
    \caption{Representative realization\protect\footnotemark of the multi-tier network. The \ac{LEO} satellites occupy orbits on $\mathbb S_{R_{\rm L}}$, while the \acp{HAP} occupy tangent-plane patrol rings centered at anchors on $\mathbb S_{R_{\rm H}}$. The actual \acp{HAP} lie on $\mathbb S_{R_{\rm F}}$, and the ground users lie on $\mathbb S_{R_{\rm e}}$. The illustrated links represent optical \ac{L2H} connections and \ac{RF} \ac{H2G} access connections.}
    \label{fig:network_realization}
\end{figure}

For an anchor $\mathbf u_i\in\Phi_{\rm u}$, define its outward unit normal and its geocentric angle relative to the typical user as $\widehat{\mathbf u}_i \triangleq \frac{\mathbf u_i}{R_{\rm H}}$, $\varphi_i \triangleq \angle(\mathbf u_i,\mathbf n).$ The affine tangent plane at $\mathbf u_i$ is $\mathcal T_{\mathbf u_i} \triangleq \left\{ \mathbf x\in\mathbb R^3: (\mathbf x-\mathbf u_i)\cdot\widehat{\mathbf u}_i=0 \right\}.$ Let $\mathbf e_{i,1}$ and $\mathbf e_{i,2}$ be orthonormal vectors perpendicular to $\widehat{\mathbf u}_i$. Each anchor generates a Euclidean patrol circle of radius $a>0$,
\begin{align}
    \mathcal C_i \triangleq \left\{ \mathbf u_i + a\left[ \cos\alpha\mathbf e_{i,1} + \sin\alpha\mathbf e_{i,2} \right]: \alpha\in[0,2\pi) \right\}.
    \label{eq:HAP_patrol_ring_system}
\end{align}
We choose the angular origin at the point of the ring closest to the typical user. Equivalently, for $\varphi_i\in(0,\pi)$, $\mathbf e_{i,1}$ points along the projection of $\mathbf n$ onto the tangent direction space. At $\varphi_i\in\{0,\pi\}$, all points on the ring are equidistant from the user, and the angular origin can be chosen arbitrarily. Each patrol ring contains exactly $n_{\rm H}$ platforms. Their phases $\alpha_{i,k}$ are conditionally independent and uniformly distributed on $[0,2\pi)$, giving the platform locations
\begin{align}
    \mathbf Y_{i,k} &= \mathbf u_i + a\cos(\alpha_{i,k})\mathbf e_{i,1} + a\sin(\alpha_{i,k})\mathbf e_{i,2},
    \label{eq:HAP_position_system}
\end{align}
where $k=1,\ldots,n_{\rm H}$. These phases describe a spatial snapshot of platforms moving along their assigned patrol trajectories. Since the patrol displacement is perpendicular to the anchor vector, $\|\mathbf Y_{i,k}\| = R_{\rm F} \triangleq \sqrt{R_{\rm H}^{2}+a^{2}},$ and the actual platform altitude is $H_{\rm F} \triangleq R_{\rm F}-R_{\rm e}.$ Thus, $R_{\rm H}$ and $H_{\rm F}$ describe the patrol anchors, whereas $R_{\rm F}$ and $H_{\rm F}$ describe the actual platforms. We assume $R_{\rm e}<R_{\rm H}<R_{\rm F}<R_{\rm L}$. The aggregate \ac{HAP} point process is $\Phi_{\rm H} = \sum_{\mathbf u_i\in\Phi_{\rm u}} \sum_{k=1}^{n_{\rm H}} \delta_{\mathbf Y_{i,k}}.$ This Poisson-parent binomial cluster construction preserves the dependence between each geographical service-region anchor and its associated platform locations. The anchor process, patrol phases, orbital-plane orientations, and satellite phases are mutually independent across the two tiers. Figure~\ref{fig:network_realization} illustrates a representative realization of the proposed spatial framework, highlighting the orbital structure of the \ac{LEO} constellation and the geographically anchored patrol rings of the \ac{HAP} tier.

For a ring with anchor angle $\varphi$, the minimum distance from the typical user to the geometric ring is
\begin{align}
    D_{\rm r}(\varphi) &= \sqrt{ \left(R_{\rm e}\cos\varphi-R_{\rm H}\right)^2 + \left(R_{\rm e}\sin\varphi-a\right)^2 }.
    \label{eq:Dr_patrol_geometry}
\end{align}
The user-to-platform distance at local patrol phase $\alpha$ is
\begin{align}
    d(\varphi,\alpha) &= \sqrt{ D_{\rm r}^{2}(\varphi) + 2aR_{\rm e}\sin\varphi(1-\cos\alpha) }.
    \label{eq:d_phi_alpha_link_model}
\end{align}
In particular, $d(\varphi,0)=D_{\rm r}(\varphi)$. The quantity $D_{\rm r}(\varphi)$ describes the closest point of the continuous patrol circle; a finitely populated ring need not contain a platform at that point. 
\footnotetext{Schematic illustration was generated using Nano Banana 3 of Google Gemini based on the authors' original figure and verified by the authors for notational and technical consistency.}

\subsection{Elevation Masks, Visibility, and Serving Association}
\label{sec:visibility_cap}
For two nodes at radial distances $R_1$ and $R_2$ with geocentric separation $\chi$, their Euclidean separation is
\begin{align}
    d_{\rm sh}(\chi;R_1,R_2) \triangleq \sqrt{ R_1^2+R_2^2-2R_1R_2\cos\chi }.
    \label{eq:shell_distance}
\end{align}
This relation applies to all three links because the ground user, actual \acp{HAP}, and satellites lie at radii $R_{\rm e}$, $R_{\rm F}$, and $R_{\rm L}$, respectively. Elevation is measured above the local horizontal plane at the receiving node. For a transmitter at $\mathbf x$ and receiver at $\mathbf y$, it satisfies $\sin E(\mathbf x;\mathbf y) = \frac{ (\mathbf x-\mathbf y)\cdot \left(\mathbf y/\|\mathbf y\|\right) }{ \|\mathbf x-\mathbf y\| }.$ Accordingly, the \ac{L2H} elevation is measured relative to the actual \ac{HAP} radial direction $\mathbf Y/R_{\rm F}$. Consider a transmitter radius $R_{\rm t}>R_{\rm r}$ and a receiver radius $R_{\rm r}$. For a minimum elevation angle $E_{\min}\in[0,\pi/2)$, the maximum eligible link distance is
\begin{align*}
    \mathcal D_{\rm vis}(E_{\min};R_{\rm t},R_{\rm r}) &= \sqrt{ R_{\rm t}^{2} - R_{\rm r}^{2}\cos^{2}E_{\min} } - R_{\rm r}\sin E_{\min},
\end{align*}
and the corresponding maximum geocentric separation is
\begin{align}
    \chi_{\max} &= \arccos\left( \frac{ R_{\rm t}^{2}+R_{\rm r}^{2} - \mathcal D^{2}(E_{\min};R_{\rm t},R_{\rm r}) }{ 2R_{\rm t}R_{\rm r} } \right) \nonumber\\ 
    &= \arccos\left( \frac{R_{\rm r}}{R_{\rm t}}\cos E_{\min} \right) - E_{\min}.
    \label{eq:generic_visibility_angle}
\end{align}
We use \textbf{visible} to mean eligible under the corresponding elevation mask. The serving node is the nearest node within that visibility region. If the eligible set is empty, the corresponding serving distance is set to $\infty$ and no serving-location vector is assigned. All serving-location and Euclidean-distance identities below apply when the associated serving node exists.

\subsubsection{\ac{L2G} Visibility and Serving Distance}
For a satellite at $\mathbf X\in\Psi_{\rm L}$, define $\theta(\mathbf X)\triangleq\angle(\mathbf X,\mathbf n)$. Under the ground-user elevation mask $E_{\min}^{\rm LG}$, the maximum \ac{L2G} distance is
\begin{align}
    \mathcal D_{\rm LG} &= \sqrt{ R_{\rm L}^{2} - R_{\rm e}^{2}\cos^{2}E_{\min}^{\rm LG} } - R_{\rm e}\sin E_{\min}^{\rm LG},
    \label{eq:dbar_LG}
\end{align}
and the visibility-cap half-angle is
\begin{align}
    \theta_{\max}^{\rm LG} &= \arccos\left( \frac{ R_{\rm L}^{2}+R_{\rm e}^{2} - \mathcal D_{\rm LG}^{2} }{ 2R_{\rm L}R_{\rm e} } \right).
    \label{eq:theta_max_LG}
\end{align}
A satellite is visible when $\theta(\mathbf X)\leq\theta_{\max}^{\rm LG}$. Let $\mathbf X_0$ denote the location of the nearest visible satellite serving the ground user in Model~1, and let $\theta_0\triangleq\theta(\mathbf X_0)$. Its serving distance is
\begin{align}
    D_{\rm LG} &\triangleq \|\mathbf X_0-\mathbf n\| = d_{\rm sh}(\theta_0;R_{\rm L},R_{\rm e}) \nonumber\\ &= \sqrt{ R_{\rm L}^{2}+R_{\rm e}^{2} - 2R_{\rm L}R_{\rm e}\cos\theta_0 }.
    \label{eq:DLG_serving_location}
\end{align}
The finite serving-distance support is $D_{\min}^{\rm LG}\leq D_{\rm LG}\leq\mathcal D_{\rm LG}$, where $D_{\min}^{\rm LG}\triangleq R_{\rm L}-R_{\rm e}=h_{\rm L}$.

\subsubsection{\ac{H2G} Visibility and Serving Distance}
For a platform at $\mathbf Y\in\Phi_{\rm H}$, define $\phi(\mathbf Y)\triangleq\angle(\mathbf Y,\mathbf n)$. In particular, $\phi_{i,k}\triangleq\phi(\mathbf Y_{i,k})$ is the geocentric angle of the actual platform, whereas $\varphi_i$ is the angle of its patrol anchor. Using the actual platform radius $R_{\rm F}$, the maximum \ac{H2G} distance under elevation mask $E_{\min}^{\rm HG}$ is
\begin{align}
    \mathcal D_{\rm HG} &= \sqrt{ R_{\rm F}^{2} - R_{\rm e}^{2}\cos^{2}E_{\min}^{\rm HG} } - R_{\rm e}\sin E_{\min}^{\rm HG},
    \label{eq:dbar_HG}
\end{align}
and the corresponding visibility-cap half-angle is
\begin{align}
    \phi_{\max}^{\rm HG} &= \arccos\left( \frac{ R_{\rm F}^{2}+R_{\rm e}^{2} - \mathcal D_{\rm HG}^{2} }{ 2R_{\rm F}R_{\rm e} } \right).
    \label{eq:phi_max_HG}
\end{align}
A platform is visible when $\phi(\mathbf Y)\leq\phi_{\max}^{\rm HG}$. This condition applies to each platform location. Let $\mathbf Y_0$ denote the location of the nearest visible HAP serving the ground user, and let $\phi_0\triangleq\phi(\mathbf Y_0)$. Its serving distance is $D_{\rm HG} \triangleq \|\mathbf Y_0-\mathbf n\| = d_{\rm sh}(\phi_0;R_{\rm F},R_{\rm e}).$ If $\varphi_{\rm s}$ is the angle of the serving patrol anchor and $\alpha_{\rm s}$ is the serving platform's local phase, the same distance satisfies $D_{\rm HG} = d(\varphi_{\rm s},\alpha_{\rm s}).$ The finite serving-distance support is $D_{\min}^{\rm HG}\leq D_{\rm HG}\leq\mathcal D_{\rm HG}$, where $D_{\min}^{\rm HG}\triangleq R_{\rm F}-R_{\rm e}=H_{\rm F}$. The serving phase $\alpha_{\rm s}$ is distinct from the exclusion half-angle $\alpha_0(x,\varphi)$ introduced in the subsequent spatial analysis.

\subsubsection{\ac{L2H} Visibility and Serving Distance}
For a satellite at $\mathbf X$ and a HAP at $\mathbf Y$, define $\psi(\mathbf X,\mathbf Y)\triangleq\angle(\mathbf X,\mathbf Y)$. The minimum feeder-link elevation $E_{\min}^{\rm LH}$ is measured at the receiving HAP. The maximum eligible \ac{L2H} distance is
\begin{align}
    \mathcal D_{\rm LH} &= \sqrt{ R_{\rm L}^{2} - R_{\rm F}^{2}\cos^{2}E_{\min}^{\rm LH} } - R_{\rm F}\sin E_{\min}^{\rm LH},
    \label{eq:dbar_LH}
\end{align}
and the corresponding visibility-cap half-angle is
\begin{align}
    \psi_{\max}^{\rm LH} &= \arccos\left( \frac{ R_{\rm L}^{2}+R_{\rm F}^{2} - \mathcal D_{\rm LH}^{2} }{ 2R_{\rm L}R_{\rm F} } \right).
    \label{eq:psi_max_LH}
\end{align}
A satellite is visible to a HAP at $\mathbf Y$ when $\psi(\mathbf X,\mathbf Y)\leq\psi_{\max}^{\rm LH}$. Given an existing serving HAP $\mathbf Y_0$, let $\mathbf X_{0,{\rm H}}$ denote the location of its nearest visible feeder satellite. Define $\psi_{\rm LH}\triangleq\psi(\mathbf X_{0,{\rm H}},\mathbf Y_0)$. The feeder-link serving distance is
\begin{align}
    D_{\rm LH} &\triangleq \|\mathbf X_{0,{\rm H}}-\mathbf Y_0\| = d_{\rm sh}(\psi_{\rm LH};R_{\rm L},R_{\rm F}) \nonumber\\ 
    &= \sqrt{ R_{\rm L}^{2}+R_{\rm F}^{2} - 2R_{\rm L}R_{\rm F}\cos\psi_{\rm LH} }.
    \label{eq:DLH_RF}
\end{align}
Its finite support is $D_{\min}^{\rm LH}\leq D_{\rm LH}\leq\mathcal D_{\rm LH}$, where $D_{\min}^{\rm LH}\triangleq R_{\rm L}-R_{\rm F}=h_{\rm L}-H_{\rm F}$. If the selected HAP has no visible satellite, $D_{\rm LH}=\infty$ and its relay path is unavailable. The symbols $\mathbf X_0$ and $\mathbf X_{0,{\rm H}}$ distinguish the satellite serving roles in the two architectures; they need not identify different satellites. 
% In Model~2, the HAP is selected using the \ac{H2G} geometry, after which its feeder satellite is selected using the \ac{L2H} geometry.

\subsection{Hybrid \ac{RF}/\ac{FSO} Link Characterization}
\label{subsec:hybrid_link_characterization}
The \ac{RF} links experience independent Rayleigh fading, represented by unit-mean exponential power gains. Let $H_{0,{\rm L}}$ and $H_{0,{\rm H}}$ denote the desired-link fading gains on the \ac{L2G} and \ac{H2G} links, respectively. The interfering-link gains are denoted by $H_{\mathbf X}$ for satellites and $H_{\mathbf Y}$ for HAPs. All fading gains are independent of the spatial processes and the optical turbulence.

We consider co-channel interference within each \ac{RF} tier and exclude cross-tier \ac{RF} interference. Within each tier, the desired and interfering transmissions use the same transmit power and deterministic antenna gain. 
% The baseline coverage model assumes that all potential co-channel interferers are active. Slotted-ALOHA activity on the \ac{H2G} tier is introduced in the meta-distribution analysis, with the serving association retained.

\subsubsection{\ac{LEO}-to-Ground Downlink (\ac{RF})}
The received power from the direct serving satellite is $P_{\rm r,L} = P_{\rm t,L}^{\rm (RF)} g_{\rm L} H_{0,{\rm L}} D_{\rm LG}^{-\alpha_{\rm L}},$ where $P_{\rm t,L}^{\rm (RF)}$ is the satellite \ac{RF} transmit power, $g_{\rm L}$ is the antenna power gain, and $\alpha_{\rm L}>0$ is the path-loss exponent. The visible co-channel interfering satellites form the set $\Psi_{\rm L}^{\rm I} \triangleq \left\{ \mathbf X\in\Psi_{\rm L}\setminus\{\mathbf X_0\}: \theta(\mathbf X)\leq\theta_{\max}^{\rm LG} \right\}.$
% \begin{align}
%     \Psi_{\rm L}^{\rm I} \triangleq \left\{ \mathbf X\in\Psi_{\rm L}\setminus\{\mathbf X_0\}: \theta(\mathbf X)\leq\theta_{\max}^{\rm LG} \right\}.
%     \label{eq:LEO_interferer_set}
% \end{align}
Their aggregate interference is 
\begin{align}
    I_{\rm L} = \sum_{\mathbf X\in\Psi_{\rm L}^{\rm I}} P_{\rm t,L}^{\rm (RF)} g_{\rm L} H_{\mathbf X} \|\mathbf X-\mathbf n\|^{-\alpha_{\rm L}}.
    \label{eq:LEO_interference_system}
\end{align}
With receiver noise power $\sigma_{\rm L}^{2}$, the instantaneous \ac{SINR} is
\begin{align}
    \mathrm{SINR}_{\rm L2G} = \frac{ P_{\rm t,L}^{\rm (RF)} g_{\rm L} H_{0,{\rm L}} D_{\rm LG}^{-\alpha_{\rm L}} }{ I_{\rm L}+\sigma_{\rm L}^{2} }.
    \label{eq:SINR_L2G}
\end{align}

\subsubsection{\ac{HAP}-to-Ground Downlink (\ac{RF})}
The received power from the serving HAP is $P_{\rm r,H} = P_{\rm t,H}^{\rm (RF)} g_{\rm H} H_{0,{\rm H}} D_{\rm HG}^{-\alpha_{\rm H}},$ where $P_{\rm t,H}^{\rm (RF)}$ is the HAP \ac{RF} transmit power, $g_{\rm H}$ is the antenna power gain, and $\alpha_{\rm H}>0$ is the path-loss exponent. The potential visible co-channel interferers form the set 
\begin{align}
    \Phi_{\rm H}^{\rm I} \triangleq \left\{ \mathbf Y\in\Phi_{\rm H}\setminus\{\mathbf Y_0\}: \phi(\mathbf Y)\leq\phi_{\max}^{\rm HG} \right\}.
    \label{eq:HAP_interferer_set}
\end{align}
Their aggregate interference is 
\begin{align}
    I_{\rm H} = \sum_{\mathbf Y\in\Phi_{\rm H}^{\rm I}} P_{\rm t,H}^{\rm (RF)} g_{\rm H} H_{\mathbf Y} \|\mathbf Y-\mathbf n\|^{-\alpha_{\rm H}}.
    \label{eq:HAP_interference_system}
\end{align}
For the interference-limited \ac{H2G} link, the common transmit-power and antenna-gain factors cancel, yielding
\begin{align}
    \mathrm{SIR}_{\rm H2G} = \frac{ H_{0,{\rm H}}D_{\rm HG}^{-\alpha_{\rm H}} }{ \displaystyle \sum_{\mathbf Y\in\Phi_{\rm H}^{\rm I}} H_{\mathbf Y} \|\mathbf Y-\mathbf n\|^{-\alpha_{\rm H}} }.
    \label{eq:SIR_H2G_system}
\end{align}
For an existing serving HAP with no visible interferers, the \ac{SIR} is taken as $\infty$. Nearest-visible association ensures that every potential interferer is at least as far from the user as the serving HAP; distance ties occur with probability zero.

\subsubsection{\ac{LEO}-to-\ac{HAP} Feeder Link (\ac{FSO})}
The feeder satellite at $\mathbf X_{0,{\rm H}}$ communicates with the serving HAP at $\mathbf Y_0$ through a directional optical link. The received optical power is modeled as
\begin{align}
    P_{\rm r,LH} &= P_{\rm t,L}^{\rm (opt)} \eta_{\rm tx}\eta_{\rm rx} A_{\rm col} \exp(-\beta_{\rm vis}D_{\rm LH}) \nonumber\\ &\qquad\times \mathcal A_{\rm p} \frac{4}{ \pi(\theta_{\rm div}D_{\rm LH})^2 } H_{\rm t},
    \label{eq:received_power_L2H}
\end{align}
where $P_{\rm t,L}^{\rm (opt)}$ is the optical transmit power, $\eta_{\rm tx}$ and $\eta_{\rm rx}$ are the transmitter and receiver efficiencies, $A_{\rm col}$ is the receiver collection area, $\beta_{\rm vis}$ is the atmospheric attenuation coefficient, and $\theta_{\rm div}$ is the beam-divergence angle. The pointing-loss factor $\mathcal A_{\rm p}\in(0,1]$ is treated as a fixed coefficient, independent of the patrol radius and platform altitude. All attenuation coefficients are expressed in consistent units. The normalized turbulence-induced irradiance gain $H_{\rm t}>0$ follows the Gamma-Gamma model~\cite{safi2020analytical}. Specifically, $H_{\rm t} = U_{\rm t}V_{\rm t},$ where
\begin{align}
    U_{\rm t} &\sim \mathrm G\left( \alpha_{\rm G},\frac{1}{\alpha_{\rm G}} \right), \qquad V_{\rm t} \sim \mathrm G\left( \beta_{\rm G},\frac{1}{\beta_{\rm G}} \right),
    \label{eq:GG_components_system_model}
\end{align}
where $U_{\rm t}$ and $V_{\rm t}$ are independent and represent the large-scale and small-scale irradiance fluctuations. The second arguments are scale parameters, and $\alpha_{\rm G},\beta_{\rm G}>0$. Hence, $\mathbb E[U_{\rm t}]=\mathbb E[V_{\rm t}]=\mathbb E[H_{\rm t}]=1$. The corresponding PDF and CCDF are given in Section~\ref{subsec:L2H_conditional_success}. Define the deterministic optical channel gain at distance $d$ as $\mathcal G_{\rm LH}(d) \triangleq \eta_{\rm tx}\eta_{\rm rx} A_{\rm col} \mathcal A_{\rm p} \frac{ 4\exp(-\beta_{\rm vis}d) }{ \pi\theta_{\rm div}^{2}d^{2} }.$ The received power then has the compact form $P_{\rm r,LH} = P_{\rm t,L}^{\rm (opt)} \mathcal G_{\rm LH}(D_{\rm LH}) H_{\rm t}.$ Owing to directional transmission and point-to-point tracking, co-channel optical interference is neglected. The feeder link is therefore noise-limited. Under heterodyne detection, let $\kappa_{\rm LH}>0$ denote the effective optical-to-electrical conversion-to-noise coefficient. The instantaneous electrical \ac{SNR} is
\begin{align}
    \mathrm{SNR}_{\rm L2H} &= \kappa_{\rm LH}P_{\rm r,LH} = \bar\gamma_{\rm LH}(D_{\rm LH})H_{\rm t},
    \label{eq:SNR_L2H}
\end{align}
where 
\begin{align}
    \bar\gamma_{\rm LH}(d) = C_{\rm LH} \frac{\exp(-\beta_{\rm vis}d)}{d^2},
    \label{eq:gamma_bar_L2H}
\end{align}
and $C_{\rm LH} = \frac{ 4\kappa_{\rm LH} P_{\rm t,L}^{\rm (opt)} \eta_{\rm tx}\eta_{\rm rx} A_{\rm col}\mathcal A_{\rm p} }{ \pi\theta_{\rm div}^{2} }.$ The constant $C_{\rm LH}$ collects the fixed optical link-budget parameters and is independent of the network geometry. Changes in patrol radius, platform altitude, or constellation configuration affect the feeder-link performance through the serving distance and its distribution. 
% Since $\mathbb E[H_{\rm t}]=1$, $\bar\gamma_{\rm LH}(d)$ is the conditional average electrical \ac{SNR} given $D_{\rm LH}=d$.

\subsection{Operational Link States}
A link is geometrically available when its receiver has at least one eligible transmitter under the corresponding elevation mask. For Model~2, relay availability requires both a visible serving HAP and a satellite visible to that selected HAP. An unavailable link is assigned zero success probability. The success events below are considered empty when the required serving node does not exist.

For target thresholds $\tau_{\rm LG}>0$, $\tau_{\rm HG}>0$, and $\tau_{\rm LH}>0$, the direct-link success event is $\mathcal C_{\rm L2G} \triangleq \left\{ \mathrm{SINR}_{\rm L2G}>\tau_{\rm LG} \right\}.$ The two relay-hop success events are $\mathcal C_{\rm L2H} \triangleq \left\{ \mathrm{SNR}_{\rm L2H}>\tau_{\rm LH} \right\}$ and $\mathcal C_{\rm H2G} \triangleq \left\{ \mathrm{SIR}_{\rm H2G}>\tau_{\rm HG} \right\}$. Successful decode-and-forward delivery requires both hops to succeed, giving $\mathcal C_{\rm r} \triangleq \mathcal C_{\rm L2H}\cap\mathcal C_{\rm H2G}.$ The optical turbulence and \ac{RF} fading are independent, while the two relay hops share the serving-HAP location. The subsequent analysis accounts for this common geometry when deriving the serving-distance distributions, interference statistics, and end-to-end coverage probability.

\section{Spatial Statistics}
\label{sec:spatial_coverage}
This section characterizes the serving-distance distributions of the \ac{LEO} constellation and the \ac{SCR-BCP} \ac{HAP} tier. We use the serving distances, visibility limits, and serving-anchor angle defined in Section~\ref{sec:system_model}. The distributions retain their probability masses at infinity, corresponding to the absence of an eligible serving node. Accordingly, the densities describe the finite components of the distance distributions.

\subsection{Distance Distributions}
We first characterize the direct \ac{L2G} serving distance, followed by the joint distribution of the \ac{H2G} serving distance and serving-anchor angle. We then obtain the \ac{L2H} feeder-distance distribution.

\subsubsection{Distance to the Nearest Visible \ac{LEO} Satellite}
\label{subsec:nearest_visible_leo}
We consider the direct serving distance $D_{\rm LG}$ defined in \eqref{eq:DLG_serving_location}. For $D_{\min}^{\rm LG}\leq d\leq\mathcal D_{\rm LG}$, let
\begin{align*}
    \xi(d) \triangleq \arccos\left( \frac{ R_{\rm L}^{2}+R_{\rm e}^{2}-d^{2} }{ 2R_{\rm L}R_{\rm e} } \right)
\end{align*}
denote the angular radius of the satellite cap within distance $d$ of the user. Let $\zeta\in[0,\pi/2]$ denote the minimum geocentric separation between an orbital great circle and the user's radial direction. For an orbit intersecting this cap, the probability that a uniformly positioned satellite lies inside it is
\begin{align}
    p_{\rm cap}(d,\zeta) = \frac{1}{\pi} \arccos\left( \frac{\cos\xi(d)}{\cos\zeta} \right), \quad 0\leq\zeta\leq\xi(d).
    \label{eq:p_cap_LG}
\end{align}

\begin{lemma}
\label{lem:DL_ccdf}
Under the finite orbit-based satellite model, the CCDF of $D_{\rm LG}$, for finite $d$, is
\begin{align}
    \mathbb P(D_{\rm LG}>d) =
    \begin{cases}
        1, & d<D_{\min}^{\rm LG},\\[0.3em]
        \big[V_{\rm orbit}(d)\big]^N, & D_{\min}^{\rm LG}\leq d\leq\mathcal D_{\rm LG},\\[0.3em]
        \big[V_{\rm orbit}(\mathcal D_{\rm LG})\big]^N, & d>\mathcal D_{\rm LG},
    \end{cases}
    \label{eq:lem_ccdf_DL}
\end{align}
where
\begin{align}
    V_{\rm orbit}(d) &= 1-\sin\xi(d) \nonumber\\ 
    &\quad+ \int_0^{\xi(d)} \left[ 1-p_{\rm cap}(d,\zeta) \right]^M \cos\zeta\,\mathrm d\zeta.
    \label{eq:V_orbit_L}
\end{align}
Here, $V_{\rm orbit}(d)$ is the probability that a randomly oriented orbit contains no satellite within distance $d$ of the typical user.
\end{lemma}

\begin{IEEEproof}
See Appendix~\ref{app:lemma1}    
\end{IEEEproof}

For $D_{\min}^{\rm LG}<d<\mathcal D_{\rm LG}$, the finite-component density is
\begin{align}
    f_{D_{\rm LG}}(d) = -\frac{\mathrm d}{\mathrm d d} \left[ V_{\rm orbit}(d) \right]^N.
    \label{eq:pdf_DLG}
\end{align}
The probability mass at infinity is $\mathbb P(D_{\rm LG}=\infty) = \big[V_{\rm orbit}(\mathcal D_{\rm LG})\big]^N$.

\subsubsection{Nearest-Visible \ac{HAP} Serving Geometry}
\label{subsec:nearest_visible_hap}
We next characterize $D_{\rm HG}$ jointly with the serving-anchor angle $\varphi_{\rm s}$ introduced in Section~\ref{sec:system_model}. Using the ring-minimum distance $D_{\rm r}(\varphi)$ in \eqref{eq:Dr_patrol_geometry}, define, for $x\geq0$ and $0<\varphi<\pi$,
\begin{align}
    \Psi(\varphi,x) \triangleq \frac{ x^2-D_{\rm r}^{2}(\varphi) }{ 2aR_{\rm e}\sin\varphi }.
    \label{eq:Psi_HG_cov}
\end{align}
From \eqref{eq:d_phi_alpha_link_model}, the angular half-width of the portion of the patrol ring lying within distance $x$ of the user is
\begin{align}
    \alpha_0(x,\varphi) =
    \begin{cases}
        0, & \Psi(\varphi,x)<0,\\[0.3em]
        \arccos\!\left(1-\Psi(\varphi,x)\right), & 0\leq\Psi(\varphi,x)<2,\\[0.3em]
        \pi, & \Psi(\varphi,x)\geq2.
    \end{cases}
    \label{eq:alpha0_HG}
\end{align}
The corresponding Euclidean arc length is $L(\varphi,x)=2a\alpha_0(x,\varphi).$ For $\varphi\in\{0,\pi\}$, the arc is determined directly from the ring geometry because all points on the ring are equidistant from the user. These anchor angles have zero measure in the subsequent angular integrals. When the serving distance is $x$, $\alpha_0(x,\varphi)$ determines the exclusion arc associated with nearest-visible association. The visible half-width is 
\begin{align}
    \alpha_{\rm v}(\varphi) \triangleq \alpha_0(\mathcal D_{\rm HG},\varphi).
    \label{eq:alpha_v_HG}
\end{align}
Since $\alpha_0(x,\varphi)$ is nondecreasing in $x$, it satisfies $\alpha_0(x,\varphi)\leq\alpha_{\rm v}(\varphi)$ for $x\leq\mathcal D_{\rm HG}$.

For $D_{\min}^{\rm HG}\leq x\leq\mathcal D_{\rm HG}$, every platform within distance $x$ is also visible. Independence of the $n_{\rm H}$ platform phases on a ring therefore gives the ring-wise void probability
\begin{align}
    p_{{\rm void},{\rm B}}^{\rm v}(\varphi,x) &\triangleq \left( 1-\frac{L(\varphi,x)}{2\pi a} \right)^{n_{\rm H}} \nonumber\\ 
    &= \left( 1-\frac{\alpha_0(x,\varphi)}{\pi} \right)^{n_{\rm H}}.
    \label{eq:void_visible_ring_joint}
\end{align}
The following serving-geometry statistics follow from the \ac{SCR-BCP} construction in~\cite{shah2026spherical}, expressed using the visibility and location conventions of the present model.
\begin{lemma}
\label{lem:DH_ccdf}
Under the \ac{SCR-BCP} model, the CCDF of $D_{\rm HG}$, for finite $x$, is
\begin{align}
    \mathbb P(D_{\rm HG}>x) =
    \begin{cases}
        1, & x<D_{\min}^{\rm HG},\\[0.4em]
        V_{\rm H}(x), & D_{\min}^{\rm HG}\leq x\leq\mathcal D_{\rm HG},\\[0.4em]
        V_{\rm H}(\mathcal D_{\rm HG}), & x>\mathcal D_{\rm HG},
    \end{cases}
    \label{eq:DH_ccdf}
\end{align}
where
\begin{align}
    &V_{\rm H}(x) \!=\! \exp\left(\!\! -2\pi\lambda_{\rm u}R_{\rm H}^{2} \!\int_0^\pi\!\! \left[ 1 \!-\! \left(\! 1 \!-\! \frac{L(\varphi,x)}{2\pi a} \right)^{n_{\rm H}} \right]\! \sin\varphi\,\mathrm d\varphi\!\! \right).
    \label{eq:VH_unrestricted}
\end{align}
For $D_{\min}^{\rm HG}<x<\mathcal D_{\rm HG}$, define $w_{\rm B}(\varphi,x) \triangleq -\frac{\partial}{\partial x} p_{{\rm void},{\rm B}}^{\rm v}(\varphi,x).$ The finite-component serving-distance density is
\begin{align}
    f_{D_{\rm HG}}(x) &= -V_{\rm H}'(x) \nonumber\\ 
    &= 2\pi\lambda_{\rm u}R_{\rm H}^{2} V_{\rm H}(x) \int_0^\pi w_{\rm B}(\varphi,x) \sin\varphi\,\mathrm d\varphi.
    \label{eq:pdf_DHG}
\end{align}
For a finite serving distance $x$ with $f_{D_{\rm HG}}(x)>0$, the conditional serving-anchor density is
\begin{align*}
    f_{\varphi_{\rm s}\mid D_{\rm HG}}(\varphi\mid x) = \frac{ w_{\rm B}(\varphi,x)\sin\varphi }{ \displaystyle \int_0^\pi w_{\rm B}(\vartheta,x) \sin\vartheta\,\mathrm d\vartheta }, \qquad 0\leq\varphi\leq\pi.
\end{align*}
Consequently, the joint density of the finite serving distance and serving-anchor angle is
\begin{align}
    &f_{D_{\rm HG},\varphi_{\rm s}}(x,\varphi) = 2\pi\lambda_{\rm u}R_{\rm H}^{2} V_{\rm H}(x) w_{\rm B}(\varphi,x) \sin\varphi \nonumber\\ 
    &= -2\pi\lambda_{\rm u}R_{\rm H}^{2} V_{\rm H}(x) \frac{\partial}{\partial x} p_{{\rm void},{\rm B}}^{\rm v}(\varphi,x) \sin\varphi.
    \label{eq:joint_pdf_DHG_phi_void}
\end{align}
\end{lemma}

\begin{IEEEproof}
For $x\leq\mathcal D_{\rm HG}$, every HAP within distance $x$ satisfies the visibility constraint. Conditioned on the anchors, the platform configurations on different rings are independent. Applying the PGFL of the anchor \ac{PPP}, whose angular intensity measure is $2\pi\lambda_{\rm u}R_{\rm H}^{2}\sin\varphi\,\mathrm d\varphi$, gives \eqref{eq:VH_unrestricted}. The minimum-distance and visibility bounds then yield \eqref{eq:DH_ccdf}. Mark each anchor by the distance to its nearest visible platform. On the finite support, the conditional mark density is $w_{\rm B}(\varphi,x)$. Thus, the marked-anchor intensity is $2\pi\lambda_{\rm u}R_{\rm H}^{2} w_{\rm B}(\varphi,x) \sin\varphi\,\mathrm d\varphi\,\mathrm dx.$ By the Slivnyak-Mecke theorem, the remaining anchors retain their original \ac{PPP} distribution. The probability that every other ring contains no visible platform closer than $x$ is therefore $V_{\rm H}(x)$. Multiplying this probability by the marked-anchor intensity gives \eqref{eq:joint_pdf_DHG_phi_void}. Integration over $\varphi$ yields \eqref{eq:pdf_DHG}, and dividing the joint density by this marginal gives the conditional serving-anchor density. For a detailed proof see Theorem~3~\cite{shah2026spherical}.
\end{IEEEproof}

For $0<\varphi<\pi$ and $0<\Psi(\varphi,x)<2$, differentiation of \eqref{eq:void_visible_ring_joint} gives
\begin{align}
    w_{\rm B}(\varphi,x) &= \frac{ n_{\rm H}x }{ \pi aR_{\rm e}\sin\varphi } \frac{ \left( 1-\dfrac{L(\varphi,x)}{2\pi a} \right)^{n_{\rm H}-1} }{ \sqrt{ \Psi(\varphi,x) \left[2-\Psi(\varphi,x)\right] } }.
    \label{eq:wB_HG_explicit}
\end{align}
Outside this partial-intersection regime, $w_{\rm B}(\varphi,x)=0$ almost everywhere. Hence, the conditional serving-anchor density is supported on the anchor angles for which the distance-$x$ sphere cuts the patrol ring. The angular integrals nevertheless extend over the full anchor shell, because visibility is imposed on the actual platform locations.

The probability that no visible HAP is available is $\mathbb P(D_{\rm HG}=\infty) = V_{\rm H}(\mathcal D_{\rm HG}).$ Accordingly, the total mass of the finite joint density is
\begin{align}
    \int_{D_{\min}^{\rm HG}}^{\mathcal D_{\rm HG}} \int_0^\pi f_{D_{\rm HG},\varphi_{\rm s}}(x,\varphi) \,\mathrm d\varphi\,\mathrm dx = 1-V_{\rm H}(\mathcal D_{\rm HG}).
    \label{eq:joint_pdf_mass_HG}
\end{align}

\subsubsection{Distance to the Nearest Visible \ac{LEO} Satellite from the Serving \ac{HAP}}
\label{subsec:nearest_visible_leo_hap}
We now characterize the feeder distance $D_{\rm LH}$ defined in \eqref{eq:DLH_RF}. Throughout this subsection, probabilities and densities are evaluated for an existing serving HAP $\mathbf Y_0$. They retain the possibility that this HAP has no visible feeder satellite. For $D_{\min}^{\rm LH}\leq d\leq\mathcal D_{\rm LH}$, define
\begin{align*}
    \xi_{\rm LH}(d) \triangleq \arccos\left( \frac{ R_{\rm L}^{2}+R_{\rm F}^{2}-d^{2} }{ 2R_{\rm L}R_{\rm F} } \right).
\end{align*}
This is the angular radius of the satellite cap lying within distance $d$ of the serving HAP. Here, $\zeta$ denotes the minimum geocentric separation between an orbital great circle and the radial direction of $\mathbf Y_0$. For an intersecting orbit, the probability that one uniformly positioned satellite lies in the cap is
\begin{align}
    p_{\rm cap}^{\rm LH}(d,\zeta) \!=\! \frac{1}{\pi} \arccos \!\left( \frac{\cos\xi_{\rm LH}(d)}{\cos\zeta} \!\right), \,\, 0\leq\zeta\leq\xi_{\rm LH}(d).
    \label{eq:p_cap_LH}
\end{align}

\begin{lemma}
\label{lem:DLH_ccdf}
For an existing serving HAP under the finite orbit-based satellite model, the CCDF of $D_{\rm LH}$, for finite $d$, is
\begin{align}
    \mathbb P(D_{\rm LH}>d) =
    \begin{cases}
        1, & d<D_{\min}^{\rm LH},\\[0.4em]
        \big[V_{\rm orbit}^{\rm LH}(d)\big]^N, & D_{\min}^{\rm LH}\leq d\leq\mathcal D_{\rm LH},\\[0.4em]
        \big[V_{\rm orbit}^{\rm LH}(\mathcal D_{\rm LH})\big]^N, & d>\mathcal D_{\rm LH},
    \end{cases}
    \label{eq:DLH_ccdf}
\end{align}
where
\begin{align}
    V_{\rm orbit}^{\rm LH}(d) &= 1-\sin\xi_{\rm LH}(d) \nonumber\\ 
    &\quad+ \int_0^{\xi_{\rm LH}(d)} \left[ 1-p_{\rm cap}^{\rm LH}(d,\zeta) \right]^M \cos\zeta\,\mathrm d\zeta.
    \label{eq:orbit_void_LH}
\end{align}
\end{lemma}

\begin{IEEEproof}
See Appendix~\ref{app:lemma3}.    
\end{IEEEproof}

For $D_{\min}^{\rm LH}<d<\mathcal D_{\rm LH}$, the finite-component feeder-distance density is
\begin{align}
    f_{D_{\rm LH}}(d) = -\frac{\mathrm d}{\mathrm d d} \left[ V_{\rm orbit}^{\rm LH}(d) \right]^N.
    \label{eq:pdf_DLH}
\end{align}
The probability that the existing serving HAP has no visible feeder satellite is $\mathbb P(D_{\rm LH}=\infty) = \big[ V_{\rm orbit}^{\rm LH}(\mathcal D_{\rm LH}) \big]^N.$ Consequently, $\int_{D_{\min}^{\rm LH}}^{\mathcal D_{\rm LH}} f_{D_{\rm LH}}(d)\,\mathrm d d = 1- \big[ V_{\rm orbit}^{\rm LH}(\mathcal D_{\rm LH}) \big]^N.$

\section{Conditional Success Probability}
\label{sec:conditional_reliability}
The spatial statistics derived in Section~\ref{sec:spatial_coverage} characterize the serving geometries of the direct and relay-assisted architectures. We now condition on these geometries to characterize the reliability experienced by the typical user under a fixed spatial realization. Unlike coverage probability, which averages over the spatial point processes, the \ac{CSP} treats the serving and interfering node locations as fixed and averages only over the channel and medium-access randomness, as applicable. We first derive the \acp{CSP} of the direct \ac{L2G} link and the two relay hops. These expressions form the basis of the generalized-moment analysis developed in the subsequent section.

\subsection{Direct \ac{L2G} \ac{CSP}}
\label{subsec:L2G_conditional_success}
Condition on the finite orbit-based satellite process $\Psi_{\rm L}$. The serving satellite $\mathbf X_0$, the serving distance $D_{\rm LG}$, and the visible interferer set $\Psi_{\rm L}^{\rm I}$ are then fixed. The \ac{CSP} of the direct \ac{L2G} transmission is
\begin{align}
    &P_{s,{\rm L2G}} \left( \tau_{\rm LG}\mid\Psi_{\rm L} \right) \triangleq \mathbb P \left( \mathcal C_{\rm L2G} \mid \Psi_{\rm L} \right) \nonumber\\ 
    &= \mathbb P \left( \mathrm{SINR}_{\rm L2G} > \tau_{\rm LG} \mid \Psi_{\rm L}
    \right).
    \label{eq:Ps_L2G_definition}
\end{align}
For a finite serving distance, substituting \eqref{eq:SINR_L2G} gives
\begin{align}
    &P_{s,{\rm L2G}} \left( \tau_{\rm LG}\mid\Psi_{\rm L} \right) \nonumber\\ 
    &= \mathbb E\Bigg[ \mathbf 1 \Bigg\{ H_{0,{\rm L}} > \frac{ \tau_{\rm LG} D_{\rm LG}^{\alpha_{\rm L}} }{ P_{\rm t,L}^{\rm(RF)} g_{\rm L} } \left( I_{\rm L} + \sigma_{\rm L}^{2} \right) \Bigg\} \bigg| \Psi_{\rm L} \Bigg],
    \label{eq:Ps_L2G_indicator}
\end{align}
where the expectation is taken over the desired and interfering-link fading gains conditioned on the satellite geometry. Since the desired and interfering fading gains are mutually independent unit-mean exponential random variables,
\begin{align}
    &P_{s,{\rm L2G}} \left( \tau_{\rm LG}\mid\Psi_{\rm L} \right) = \exp\left( -\frac{ \tau_{\rm LG} D_{\rm LG}^{\alpha_{\rm L}} \sigma_{\rm L}^{2} }{ P_{\rm t,L}^{\rm(RF)} g_{\rm L} } \right) \nonumber\\ 
    &\qquad\times \prod_{\mathbf X\in\Psi_{\rm L}^{\rm I}} \frac{1}{ 1+ \tau_{\rm LG} D_{\rm LG}^{\alpha_{\rm L}} \|\mathbf X-\mathbf n\|^{-\alpha_{\rm L}} }.
    \label{eq:Ps_L2G_explicit}
\end{align}
The common transmit-power and antenna-gain factors cancel from each interfering-link term. The exponential term in \eqref{eq:Ps_L2G_explicit} captures the effect of receiver noise, whereas each factor in the product accounts for one visible co-channel satellite. Hence, for a fixed realization of $\Psi_{\rm L}$, the conditional direct-link reliability is determined by the serving distance and the relative distances of the visible interferers.

\subsection{Conditional \ac{H2G} Success Probability under Slotted ALOHA}
\label{subsec:H2G_conditional_success}
The always-active \ac{H2G} model characterizes the coverage obtained when all visible \acp{HAP} simultaneously reuse the considered time-frequency resource. In practice, however, the transmissions of the \ac{HAP} access tier are regulated so that only a subset of the potential co-channel transmitters is active in a slot. This activity control is relevant to the \ac{H2G} tier because it operates over a shared \ac{RF} resource and is modeled as interference limited. Increasing the transmission activity provides more frequent access opportunities, but also increases the aggregate interference experienced by the typical user. To capture this access-interference trade-off without imposing a specific centralized scheduling or packet-level contention-resolution mechanism, we adopt slotted ALOHA as a tractable probabilistic activity model. In each slot, every \ac{HAP} independently accesses the considered resource with probability $p_{\rm A}\in(0,1]$. The parameter $p_{\rm A}$ therefore controls the mean number of simultaneously active \acp{HAP} and subsequently enables the analysis of successful transmissions and local delay.

The serving \ac{HAP} is selected from the unthinned spatial process, and its nearest-visible association remains fixed across transmission attempts. The \ac{CSP} is evaluated given that the serving \ac{HAP} transmits, whereas the activities of the potential interfering \acp{HAP} are averaged within this probability. Consequently, $p_{\rm A}$ affects the \ac{CSP} through the interference field, while the serving-\ac{HAP} access probability is accounted for separately in the slot-level successful-transmission and delay metrics.

For each $\mathbf Y\in\Phi_{\rm H}$, let $A_{\mathbf Y}\in\{0,1\}$ denote its activity indicator in a generic slot, with $A_{\mathbf Y}\overset{\rm i.i.d.}{\sim}\mathrm{Bernoulli}(p_{\rm A})$. These indicators are independent of the spatial processes, \ac{RF} fading gains, and optical turbulence. For an existing serving \ac{HAP}, $A_0\triangleq A_{\mathbf Y_0}$, with active visible interferers forming
\begin{align}
    \Phi_{\rm H}^{\rm A} &\triangleq \left\{ \mathbf Y\in\Phi_{\rm H}^{\rm I}: A_{\mathbf Y}=1 \right\},
    \label{eq:active_HAP_interferer_set_MD}
\end{align}
where $\Phi_{\rm H}^{\rm I}$ is defined in \eqref{eq:HAP_interferer_set}. Given that the serving \ac{HAP} transmits, the access-link success event is
\begin{align}
    \mathcal C_{\rm H2G}^{\rm A} &\triangleq \left\{ \frac{ H_{0,{\rm H}}D_{\rm HG}^{-\alpha_{\rm H}} }{ \displaystyle \sum_{\mathbf Y\in\Phi_{\rm H}^{\rm A}} H_{\mathbf Y} \|\mathbf Y-\mathbf n\|^{-\alpha_{\rm H}} } > \tau_{\rm HG} \right\}.
    \label{eq:H2G_success_ALOHA_MD}
\end{align}
The common transmit-power and antenna-gain factors cancel as in \eqref{eq:SIR_H2G_system}. When the serving \ac{HAP} exists, and no interferer is active, the \ac{SIR} is infinite. Condition on a realization of the static \ac{HAP} process $\Phi_{\rm H}$. The serving location $\mathbf Y_0$, serving distance $D_{\rm HG}$, and potential interferer set $\Phi_{\rm H}^{\rm I}$ are then fixed. The conditional \ac{H2G} success probability is
\begin{align}
    &P_{s,{\rm H2G}} \left( \tau_{\rm HG} \middle| \Phi_{\rm H} \right) = \mathbb P \left( \mathcal C_{\rm H2G}^{\rm A} \middle| \Phi_{\rm H},A_0=1 \right) \nonumber \\ 
    &= \mathbb E\Bigg[ \mathbf 1 \Bigg\{ H_{0,{\rm H}} > \tau_{\rm HG} D_{\rm HG}^{\alpha_{\rm H}} \nonumber \\
    &\qquad \times\sum_{\mathbf Y\in\Phi_{\rm H}^{\rm I}} A_{\mathbf Y}H_{\mathbf Y} \|\mathbf Y-\mathbf n\|^{-\alpha_{\rm H}} \Bigg\} \bigg| \Phi_{\rm H},A_0=1 \Bigg] \nonumber\\ 
    &\overset{(a)}{=} \mathbb E\Bigg[ \exp\Bigg( -\tau_{\rm HG} D_{\rm HG}^{\alpha_{\rm H}} \sum_{\mathbf Y\in\Phi_{\rm H}^{\rm I}} A_{\mathbf Y}H_{\mathbf Y} \|\mathbf Y-\mathbf n\|^{-\alpha_{\rm H}} \Bigg) \bigg| \Phi_{\rm H} \Bigg] \nonumber\\ 
    &\overset{(b)}{=} \prod_{\mathbf Y\in\Phi_{\rm H}^{\rm I}} \mathbb E_{A_{\mathbf Y},H_{\mathbf Y}} \Bigg[ \exp\Big( -\tau_{\rm HG} D_{\rm HG}^{\alpha_{\rm H}} A_{\mathbf Y}H_{\mathbf Y} \|\mathbf Y-\mathbf n\|^{-\alpha_{\rm H}} \Big) \Bigg] \nonumber\\
    &= \prod_{\mathbf Y\in\Phi_{\rm H}^{\rm I}} \left[ 1-p_{\rm A} + \frac{ p_{\rm A} }{ 1+ \tau_{\rm HG} D_{\rm HG}^{\alpha_{\rm H}} \|\mathbf Y-\mathbf n\|^{-\alpha_{\rm H}} } \right].
    \label{eq:Ps_H2G_MD}
\end{align}
Step~(a) follows from $H_{0,{\rm H}}\sim\mathrm{Exp}(1)$. Step~(b) follows from the independence of the activity indicators and fading gains across the potential interfering links. Conditioning on $A_0=1$ does not alter the distributions of the interfering activity indicators or fading gains because they are independent of the serving-\ac{HAP} activity. The final equality uses $H_{\mathbf Y}\sim\mathrm{Exp}(1)$. The empty product in \eqref{eq:Ps_H2G_MD} is interpreted as one when a serving \ac{HAP} exists but no visible interferer is present. The dependence of $P_{s,{\rm H2G}}$ on $p_{\rm A}$ is suppressed in its notation. Since this probability is conditioned on $A_0=1$, no additional serving-activity factor appears in \eqref{eq:Ps_H2G_MD}; the serving access probability is accounted for separately when defining slot-level successful-transmission and delay metrics. For $p_{\rm A}=1$, all potential visible interferers are active, and \eqref{eq:Ps_H2G_MD} reduces to the \ac{CSP} of the always-active \ac{H2G} model. No random-access protocol is imposed on the \ac{L2H} feeder link, which remains a scheduled, point-to-point, and noise-limited optical connection.

\subsection{Conditional \ac{L2H} Success Probability}
\label{subsec:L2H_conditional_success}
We next characterize the conditional reliability of the optical feeder link. Recall from \eqref{eq:GG_components_system_model} that the normalized irradiance gain is $H_{\rm t}=U_{\rm t}V_{\rm t}$, where $U_{\rm t}$ and $V_{\rm t}$ are independent unit-mean Gamma random variables with shape parameters $\alpha_{\rm G}$ and $\beta_{\rm G}$, respectively. The resulting Gamma-Gamma CCDF is
\begin{align}
    &\bar F_{H_{\rm t}}(h) \triangleq \mathbb P(H_{\rm t}>h) \nonumber\\ 
    &= 1- \frac{1}{ \Gamma(\alpha_{\rm G}) \Gamma(\beta_{\rm G}) } G_{1,3}^{2,1} \left( \alpha_{\rm G}\beta_{\rm G}h \,\middle|\, \begin{array}{c} 1\\ \alpha_{\rm G},\beta_{\rm G},0 \end{array} \right),
    \label{eq:GG_ccdf_L2H}
\end{align}
for $ h>0$, where $G_{p,q}^{m,n}(\cdot)$ denotes the Meijer-$G$ function. We now condition on the \ac{LEO} realization $\Psi_{\rm L}$ and the location $\mathbf Y_0$ of the serving \ac{HAP}. The feeder satellite, the feeder distance $D_{\rm LH}$, and the corresponding deterministic average \ac{SNR} are then fixed. For a finite feeder distance, the instantaneous electrical \ac{SNR} in \eqref{eq:SNR_L2H} is $\mathrm{SNR}_{\rm L2H} = \bar\gamma_{\rm LH}(D_{\rm LH})H_{\rm t}.$ Therefore, the conditional \ac{L2H} success probability is
\begin{align}
    &P_{s,{\rm L2H}} \left( \tau_{\rm LH} \middle| \Psi_{\rm L},\mathbf Y_0 \right) = \mathbb P\left( \mathrm{SNR}_{\rm L2H}>\tau_{\rm LH} \middle| \Psi_{\rm L},\mathbf Y_0 \right) \nonumber\\ 
    &\quad= \mathbb P\left( H_{\rm t}> \frac{\tau_{\rm LH}}{\bar\gamma_{\rm LH}(D_{\rm LH})} \middle| \Psi_{\rm L},\mathbf Y_0 \right) \nonumber\\ 
    &\quad= \bar F_{H_{\rm t}} \left( \frac{\tau_{\rm LH}}{\bar\gamma_{\rm LH}(D_{\rm LH})} \right),
    \label{eq:Ps_L2H_MD}
\end{align}
where $\bar F_{H_{\rm t}}$ is given in \eqref{eq:GG_ccdf_L2H}.
Conditioning on $\mathbf Y_0$ specifies the receiver location relative to which the nearest visible feeder satellite is selected. Since all \acp{HAP} lie at the common radial distance $R_{\rm F}$, and since the satellite process is independent of the \ac{HAP} tier and isotropic, the distribution of the feeder geometry does not depend on the angular location of $\mathbf Y_0$.

\subsection{Conditional End-to-End Relay Success Probability}
\label{subsec:relay_conditional_success}

Let $\mathcal G \triangleq \left( \Psi_{\rm L},\Phi_{\rm H} \right)$ denote the static spatial geometry of the relay-assisted architecture, and let $\boldsymbol{\tau} \triangleq \left( \tau_{\rm LH},\tau_{\rm HG} \right)$ denote the corresponding link-threshold vector. Given that the serving \ac{HAP} transmits, successful decode-and-forward delivery requires both the optical feeder link and the \ac{RF} access link to satisfy their respective thresholds. The end-to-end relay success event is therefore $\mathcal C_{\rm r}^{\rm A} \triangleq \mathcal C_{\rm L2H} \cap \mathcal C_{\rm H2G}^{\rm A}.$

Conditioned on $\mathcal G$, the serving \ac{HAP}, its feeder satellite, the serving distances $D_{\rm LH}$ and $D_{\rm HG}$, and the potential \ac{H2G} interferer set are fixed. The Gamma-Gamma turbulence on the \ac{L2H} link is independent of the Rayleigh fading and ALOHA activity on the \ac{H2G} link. Consequently, the two hop success events are conditionally independent given $\mathcal G$ and $A_0=1$. The conditional end-to-end relay success probability is therefore
\begin{align}
    &P_s \left( \boldsymbol{\tau} \middle| \mathcal G \right) \triangleq \mathbb P \left( \mathcal C_{\rm r}^{\rm A} \middle| \mathcal G,A_0=1 \right) \nonumber\\ 
    &= \mathbb P \left( \mathcal C_{\rm L2H} \middle| \mathcal G \right) \mathbb P \left( \mathcal C_{\rm H2G}^{\rm A} \middle| \mathcal G,A_0=1 \right) \nonumber\\ 
    &= P_{s,{\rm L2H}} \left( \tau_{\rm LH} \middle| \Psi_{\rm L},\mathbf Y_0 \right) P_{s,{\rm H2G}} \left( \tau_{\rm HG} \middle| \Phi_{\rm H} \right).
    \label{eq:Ps_factorization_MD}
\end{align}
Substituting the conditional hop-success probabilities in \eqref{eq:Ps_L2H_MD} and \eqref{eq:Ps_H2G_MD} gives
\begin{align}
    &P_s \left( \boldsymbol{\tau} \middle| \mathcal G \right) = \bar F_{H_{\rm t}} \left( \frac{\tau_{\rm LH}}{\bar\gamma_{\rm LH}(D_{\rm LH})} \right) \nonumber\\ 
    &\quad\times \prod_{\mathbf Y\in\Phi_{\rm H}^{\rm I}} \left[ 1-p_{\rm A} + \frac{ p_{\rm A} }{ 1+\tau_{\rm HG}D_{\rm HG}^{\alpha_{\rm H}} \|\mathbf Y-\mathbf n\|^{-\alpha_{\rm H}} } \right].
    \label{eq:Ps_relay_explicit_MD}
\end{align}
The first factor in \eqref{eq:Ps_relay_explicit_MD} represents the conditional reliability of the noise-limited optical feeder link, whereas the product represents the conditional reliability of the interference-limited \ac{H2G} access link under slotted ALOHA. For $p_{\rm A}=1$, the expression reduces to the \ac{CSP} of the always-active relay architecture.

\section{Meta Distribution and Moment-Based Performance Analysis}
\label{sec:meta_distribution}
The \acp{CSP} derived in Section~\ref{sec:conditional_reliability} are random with respect to the underlying spatial geometry. Their spatial averages yield the corresponding coverage probabilities but do not characterize how reliability varies across realizations of the satellite and \ac{HAP} point processes. Two network configurations may therefore have the same coverage probability while providing substantially different conditional reliability to individual users.

To capture this spatial variation, we characterize the \ac{MD} of the \ac{CSP}. The analysis is based on its generalized moments, which provide a common framework for evaluating the principal performance measures considered in this work.

\subsection{\ac{MD} of Conditional Reliability}
\label{subsec:md_definition}
For a reliability target $u\in[0,1]$, the \ac{MD} is the complementary distribution of the \ac{CSP} over the corresponding spatial ensemble. It quantifies the fraction of spatial realizations for which the conditional reliability of the typical user exceeds $u$.
\begin{definition}
\label{def:meta_distribution}
The \ac{MD} of the direct \ac{L2G} \ac{CSP} is
\begin{align}
    \bar F_{\rm L2G} (u,\tau_{\rm LG}) &\triangleq \mathbb P_{\Psi_{\rm L}} \left( P_{s,{\rm L2G}} (\tau_{\rm LG}\mid\Psi_{\rm L}) > u \right).
    \label{eq:md_L2G_definition}
\end{align}
For an existing serving \ac{HAP}, the \ac{MD} of the conditional \ac{L2H} success probability is
\begin{align}
    \bar F_{\rm L2H} (u,\tau_{\rm LH}) &\triangleq \mathbb P_{\Psi_{\rm L}} \left( P_{s,{\rm L2H}} (\tau_{\rm LH}\mid\Psi_{\rm L},\mathbf Y_0) > u \right).
    \label{eq:md_L2H_definition}
\end{align}
The \ac{MD} of the conditional \ac{H2G} success probability under slotted ALOHA is
\begin{align}
    \bar F_{\rm H2G} (u,\tau_{\rm HG};p_{\rm A}) &\triangleq \mathbb P_{\Phi_{\rm H}} \left( P_{s,{\rm H2G}} (\tau_{\rm HG}\mid\Phi_{\rm H}) > u \right).
    \label{eq:md_H2G_definition}
\end{align}
Finally, the end-to-end relay \ac{MD} is
\begin{align}
    \bar F_{\rm r} \left( u,\boldsymbol{\tau};p_{\rm A} \right) &\triangleq \mathbb P_{\mathcal G} \left( P_s (\boldsymbol{\tau}\mid\mathcal G) > u \right).
    \label{eq:md_definition}
\end{align}
\end{definition}
Thus, $\bar F_{\rm L2G}(u,\tau_{\rm LG})$ represents the fraction of satellite geometries for which the direct-link conditional reliability exceeds $u$. The quantities $\bar F_{\rm L2H}(u,\tau_{\rm LH})$ and $\bar F_{\rm H2G}(u,\tau_{\rm HG};p_{\rm A})$ provide the corresponding hop-wise reliability distributions. In particular, $\bar F_{\rm r}(u,\boldsymbol{\tau};p_{\rm A})$ gives the fraction of relay-network realizations for which the conditional end-to-end success probability exceeds the required reliability level. To evaluate these distributions, let $F_{P_{s,q}}$ denote the CDF of the \ac{CSP} associated with $q\in \big\{ {\rm L2G}, {\rm L2H}, {\rm H2G}, {\rm r} \big\}.$ For $b\in\mathbb C$, define its generalized $b$th moment as
\begin{align}
    M_{b,q} &\triangleq \int_{(0,1]} t^b \,\mathrm dF_{P_{s,q}}(t),
    \label{eq:generic_moment_definition}
\end{align}
where $t^b \triangleq \exp\left( b\log t \right)$, $t>0$. The moment is understood whenever the integral in \eqref{eq:generic_moment_definition} is finite. For $\operatorname{Re}(b)>0$, it coincides with the ordinary spatial moment of the corresponding \ac{CSP}. The generalized moments yield coverage probability for $b=1$, the \ac{MD} through imaginary orders $b=jt$, and mean local delay through the negative first order $b=-1$. Once the imaginary-order moments have been obtained, the \ac{MD} can be recovered using the Gil-Pelaez inversion theorem \cite{gil1951note}. For a generic link or architecture $q$ and $0<u<1$,
\begin{align}
    \bar F_q(u) &= \frac{1}{2} + \frac{1}{\pi} \int_0^\infty \frac{ \operatorname{Im} \left[ \exp(-jt\log u) M_{jt,q} \right] }{t} \,\mathrm dt,
    \label{eq:generic_meta_Gil_Pelaez}
\end{align}
where the threshold and access-probability arguments are suppressed for compactness. The following subsections derive the generalized moments required in \eqref{eq:generic_meta_Gil_Pelaez} for the direct \ac{L2G} link, the two relay hops, and the end-to-end relay architecture.

\subsection{Generalized Moment of the Direct \ac{L2G} Link}
\label{subsec:L2G_moments}

We first specialize the generalized-moment definition in \eqref{eq:generic_moment_definition} to the conditional direct-link success probability in \eqref{eq:Ps_L2G_explicit}. The derivation must separately account for the residual satellites on the serving orbit and the satellites on the remaining $N-1$ orbital planes, since nearest-visible association imposes a distance-dependent exclusion region on each orbit.

For an orbit whose minimum geocentric separation from the typical user is $\zeta$, let $\omega\in[-\pi,\pi]$ denote the orbital coordinate measured from the point on that orbit closest to the user. The corresponding satellite-to-user distance is
\begin{align}
    r_{\rm L}(\zeta,\omega) &= \sqrt{ R_{\rm L}^{2}+R_{\rm e}^{2} -2R_{\rm L}R_{\rm e}\cos\zeta\cos\omega }.
    \label{eq:rL_orbit}
\end{align}
Using the angular cap radius $\xi(x)$ introduced in Lemma~\ref{lem:DL_ccdf}, define the half-width of the distance-$x$ exclusion arc as
\begin{align}
    \omega_x(\zeta) & \triangleq 
    \begin{cases}
    \arccos\left(\frac{\cos\xi(x)}{\cos\zeta}\right), & 0 \leq \zeta \leq \xi(x),\\[0.6em]
    0, & \xi(x) < \zeta \leq \pi/2.
    \end{cases}
    \label{eq:omega_x_LG}
\end{align}
The visible-arc half-width is $\omega_{\rm v}(\zeta) \triangleq \omega_{\mathcal D_{\rm LG}}(\zeta).$ For $x\in[D_{\min}^{\rm LG},\mathcal D_{\rm LG}]$, the monotonicity of the distance cap gives $\omega_x(\zeta)\leq\omega_{\rm v}(\zeta)$. Conditioned on the serving distance being $x$, satellite positions in $[-\omega_x(\zeta),\omega_x(\zeta)]$ are excluded by nearest-visible association, whereas positions outside $[-\omega_{\rm v}(\zeta),\omega_{\rm v}(\zeta)]$ are not visible to the user. The probability that all $M$ satellites on an orbit lie outside the distance-$x$ exclusion arc is
\begin{align}
    q_{\rm L}(\zeta,x) &\triangleq \left( 1-\frac{\omega_x(\zeta)}{\pi} \right)^M.
    \label{eq:qL_void}
\end{align}
Accordingly, the single-orbit void probability in \eqref{eq:V_orbit_L} admits the equivalent representation
\begin{align}
    V_{\rm orbit}(x) &= \int_0^{\pi/2} q_{\rm L}(\zeta,x)\cos\zeta \,\mathrm d\zeta.
    \label{eq:Vorbit_cov}
\end{align}
Indeed, for $\zeta>\xi(x)$, the orbit does not intersect the distance-$x$ cap, so $\omega_x(\zeta)=0$ and $q_{\rm L}(\zeta,x)=1$. Conditioned on lying outside the exclusion arc, a residual satellite is uniformly distributed over the admissible portion of its orbit. For a finite serving distance $x$, define its generalized-moment factor as
\begin{align} 
    &\mathcal Q_{b,{\rm L}}(x,\zeta) \triangleq \frac{1}{\pi-\omega_x(\zeta)} \Bigg[ \pi-\omega_{\rm v}(\zeta) \nonumber\\ 
    &\quad+ \int_{\omega_x(\zeta)}^{\omega_{\rm v}(\zeta)} \left( 1+\tau_{\rm LG}x^{\alpha_{\rm L}} r_{\rm L}(\zeta,\omega)^{-\alpha_{\rm L}} \right)^{-b} \mathrm d\omega \Bigg]. 
    \label{eq:QL_conditional} 
\end{align}
The first term in the numerator accounts for admissible satellite positions lying outside the visibility arc. Such positions generate no interference and therefore contribute a multiplicative factor of one to the \ac{CSP}. For a compact representation, define
\begin{align}
    &\mathcal B_{b,{\rm L}}(x,\zeta) \triangleq 1- \frac{\omega_{\rm v}(\zeta)}{\pi} \nonumber\\ 
    &\qquad+ \frac{1}{\pi} \int_{\omega_x(\zeta)}^{\omega_{\rm v}(\zeta)} \left( 1+ \tau_{\rm LG} x^{\alpha_{\rm L}} r_{\rm L}(\zeta,\omega)^{-\alpha_{\rm L}} \right)^{-b} \mathrm d\omega.
    \label{eq:Bb_L_definition}
\end{align}
Equations~\eqref{eq:QL_conditional} and \eqref{eq:Bb_L_definition} satisfy
\begin{align}
    \mathcal B_{b,{\rm L}}(x,\zeta) &= \left( 1-\frac{\omega_x(\zeta)}{\pi} \right) \mathcal Q_{b,{\rm L}}(x,\zeta).
    \label{eq:Qb_Bb_L_relation}
\end{align}
Thus, $\mathcal Q_{b,{\rm L}}$ is conditioned on the orbital exclusion event, whereas $\mathcal B_{b,{\rm L}}$ combines the exclusion probability and the corresponding single-satellite moment factor.

\begin{theorem}
\label{thm:L2G_moments}
Under nearest-visible association, independent Rayleigh fading, and the finite orbit-based \ac{LEO} model, the generalized moment of the conditional direct-link success probability is
\begin{align}
    &M_{b,{\rm L2G}}(\tau_{\rm LG}) = \frac{ NM }{ \pi R_{\rm L}R_{\rm e} } \int_{D_{\min}^{\rm LG}}^{\mathcal D_{\rm LG}} x \exp\left( -\frac{ b\tau_{\rm LG} x^{\alpha_{\rm L}} \sigma_{\rm L}^{2} }{ P_{\rm t,L}^{\rm(RF)} g_{\rm L} } \right) \nonumber\\ 
    &\quad\times \left[ \int_0^{\pi/2} \mathcal B_{b,{\rm L}} \left( x,\zeta_x(\gamma) \right)^{M-1} \,\mathrm d\gamma \right] \nonumber\\ 
    &\quad\times \left[ \int_0^{\pi/2} \mathcal B_{b,{\rm L}} (x,\zeta)^M \cos\zeta \,\mathrm d\zeta \right]^{N-1} \mathrm dx,
    \label{eq:Mb_L2G_compact}
\end{align}
where
\begin{align}
    \zeta_x(\gamma)&\triangleq\arcsin\left(\sin\xi(x)\cos\gamma\right),\qquad0\leq\gamma\leq\frac{\pi}{2}.
    \label{eq:zeta_x_gamma}
\end{align}
The result holds for every $b\in\mathbb C$ for which the generalized moment is finite.
\end{theorem}
\begin{IEEEproof}
See Appendix~\ref{app:thm1}.    
\end{IEEEproof}

\subsection{Generalized Moment of the \ac{L2H} Feeder Link}
\label{subsec:L2H_moments}
The \ac{CSP} in \eqref{eq:Ps_L2H_MD} depends on the \ac{LEO} geometry only through the feeder distance $D_{\rm LH}$. Consequently, its generalized moment is obtained by averaging the $b$th power of the \ac{CSP} over the finite feeder-distance distribution.
\begin{lemma}
\label{lem:L2H_moments}
Under nearest-visible-\ac{LEO} association at an existing serving \ac{HAP}, heterodyne detection, and Gamma-Gamma turbulence, the generalized moment of the conditional \ac{L2H} success probability is
\begin{align}
    &M_{b,{\rm L2H}} (\tau_{\rm LH}) = \int_{D_{\min}^{\rm LH}}^{\mathcal D_{\rm LH}} \left[ \bar F_{H_{\rm t}} \left( \frac{ \tau_{\rm LH} }{ \bar\gamma_{\rm LH}(d) } \right) \right]^b f_{D_{\rm LH}}(d) \,\mathrm d d \nonumber\\ 
    &= \int_{D_{\min}^{\rm LH}}^{\mathcal D_{\rm LH}} \left[ 1 \!-\! \frac{1}{ \Gamma(\alpha_{\rm G}) \Gamma(\beta_{\rm G}) } G_{1,3}^{2,1}\! \left( \frac{ \alpha_{\rm G} \beta_{\rm G} \tau_{\rm LH} }{ \bar\gamma_{\rm LH}(d) } \middle|\!\! \begin{array}{c} 1\\ \alpha_{\rm G}, \beta_{\rm G}, 0 \end{array} \right) \right]^b \nonumber\\ 
    &\quad\times \left[ -\frac{\mathrm d}{\mathrm d d} \left( V_{\rm orbit}^{\rm LH}(d) \right)^N \right] \mathrm d d,
    \label{eq:Mb_L2H_expanded}
\end{align}
for every $b\in\mathbb C$ for which the integral is finite.
\end{lemma}
\begin{IEEEproof}
See Appendix~\ref{app:lemma4}.
\end{IEEEproof}

% \begin{IEEEproof}
% Conditioned on the serving geometry, the remaining
% $n_{\rm H}-1$ platforms on the serving ring are independent and
% uniformly distributed over the admissible ring arc. Their joint
% moment contribution is therefore
% $\mathcal Q_{b,{\rm H}}
% (x,\varphi;p_{\rm A})^{n_{\rm H}-1}$.

% For a non-serving ring anchored at angle $\vartheta$, conditioning on
% the absence of a platform within distance $x$ gives the ring-wise
% factor
% $\mathcal Q_{b,{\rm H}}
% (x,\vartheta;p_{\rm A})^{n_{\rm H}}$. Applying the probability
% generating functional of the patrol-anchor \ac{PPP} yields the
% exponential term in \eqref{eq:Mb_H2G_final}. Averaging over the joint
% serving-distance and serving-anchor density in
% \eqref{eq:joint_pdf_DHG_phi_void} completes the proof.
% \end{IEEEproof}

\subsection{Generalized Moment of the \ac{H2G} Access Link}
\label{subsec:H2G_moments}

We next derive the generalized moments of the conditional \ac{H2G} success probability in \eqref{eq:Ps_H2G_MD}. As in the \ac{L2G} analysis, we distinguish the contribution of the platforms sharing the serving patrol ring from that of the platforms associated with the remaining anchors. Unlike the finite orbit-based satellite constellation, however, the number of non-serving patrol rings is random and is governed by the patrol-anchor \ac{PPP}.

We use the user-to-platform distance $d(\varphi,\alpha)$ from \eqref{eq:d_phi_alpha_link_model}, the exclusion half-angle $\alpha_0(x,\varphi)$ from \eqref{eq:alpha0_HG}, and the visible half-angle $\alpha_{\rm v}(\varphi)$ from \eqref{eq:alpha_v_HG}. The probability that a patrol ring with anchor angle $\varphi$ contains no platform within distance $x$ of the typical user is already given in \eqref{eq:void_visible_ring_joint}. Conditioned on lying outside the exclusion arc, a residual platform is uniformly distributed over the admissible portion of its patrol ring. For a finite serving distance $x$ and $\alpha_0(x,\varphi)<\pi$, define its generalized-moment factor as
\begin{align}
    &\mathcal Q_{b,{\rm H}}(x,\varphi;p_{\rm A}) \triangleq \frac{1}{\pi-\alpha_0(x,\varphi)} \Bigg[ \pi-\alpha_{\rm v}(\varphi) \nonumber\\ 
    &\!\!+\!\! \int_{\alpha_0(x,\varphi)}^{\alpha_{\rm v}(\varphi)} \!\!\left( 1 \!-\! p_{\rm A} \!+\! \frac{p_{\rm A}}{ 1 \!+\! \tau_{\rm HG}x^{\alpha_{\rm H}} d(\varphi,\alpha)^{-\alpha_{\rm H}} } \!\right)^b\!\! \mathrm d\alpha \!\Bigg].
    \label{eq:Qb_H_definition}
\end{align}
The first term in the numerator accounts for admissible platform locations outside the visibility arc, which contribute no interference. When $\alpha_0(x,\varphi)=\pi$, the ring-wise exclusion event has zero probability. We set $\mathcal Q_{b,{\rm H}}(x,\varphi;p_{\rm A})=1$ on this region by convention, since the corresponding exclusion probability and serving-density weight vanish almost everywhere. For a compact representation, define
\begin{align}
    &\mathcal B_{b,{\rm H}}(x,\varphi;p_{\rm A}) \triangleq 1-\frac{\alpha_{\rm v}(\varphi)}{\pi} \nonumber\\ 
    &\quad+ \frac{1}{\pi} \int_{\alpha_0(x,\varphi)}^{\alpha_{\rm v}(\varphi)} \left( 1-p_{\rm A} + \frac{p_{\rm A}}{ 1+\tau_{\rm HG}x^{\alpha_{\rm H}} d(\varphi,\alpha)^{-\alpha_{\rm H}} } \right)^b \mathrm d\alpha.
    \label{eq:Bb_H_definition}
\end{align}
Equations~\eqref{eq:Qb_H_definition} and \eqref{eq:Bb_H_definition} satisfy
\begin{align}
    \mathcal B_{b,{\rm H}}(x,\varphi;p_{\rm A}) &= \left(1-\frac{\alpha_0(x,\varphi)}{\pi}\right) \mathcal Q_{b,{\rm H}}(x,\varphi;p_{\rm A}).
    \label{eq:Qb_Bb_relation}
\end{align}
This identity also holds when $\alpha_0(x,\varphi)=\pi$, since $\alpha_{\rm v}(\varphi)=\pi$ in this case and hence $\mathcal B_{b,{\rm H}}(x,\varphi;p_{\rm A})=0$. Thus, $\mathcal Q_{b,{\rm H}}$ is conditioned on the single-platform exclusion event, whereas $\mathcal B_{b,{\rm H}}$ incorporates both the exclusion probability and the corresponding moment factor.

\begin{theorem}
\label{thm:H2G_moments}
Under the \ac{SCR-BCP} model, nearest-visible association, independent Rayleigh fading, and slotted ALOHA on the \ac{H2G} tier, the generalized moment of the conditional access-link success probability is
\begin{align}
    &M_{b,{\rm H2G}}(\tau_{\rm HG};p_{\rm A}) = \frac{2n_{\rm H}\lambda_{\rm u}R_{\rm H}^{2}}{aR_{\rm e}} \int_{D_{\min}^{\rm HG}}^{\mathcal D_{\rm HG}} x \nonumber\\ 
    &\quad\times \left[ \int_{\substack{ 0<\varphi<\pi:\\ 0<\Psi(\varphi,x)<2 }} \frac{ \mathcal B_{b,{\rm H}} (x,\varphi;p_{\rm A})^{n_{\rm H}-1} }{ \sqrt{\Psi(\varphi,x)[2-\Psi(\varphi,x)]} } \,\mathrm d\varphi \right] \nonumber\\ 
    &\times \exp\left( -2\pi\lambda_{\rm u}R_{\rm H}^{2} \int_0^\pi \left[ 1- \mathcal B_{b,{\rm H}} (x,\vartheta;p_{\rm A})^{n_{\rm H}} \right] \sin\vartheta\,\mathrm d\vartheta \right) \mathrm dx,
    \label{eq:Mb_H2G_compact}
\end{align}
where $\Psi(\varphi,x)$ and
$\mathcal B_{b,{\rm H}}(x,\varphi;p_{\rm A})$ are given in
\eqref{eq:Psi_HG_cov} and \eqref{eq:Bb_H_definition}, respectively.
The result holds for every $b\in\mathbb C$ for which the generalized
moment is finite.
\end{theorem}
\begin{IEEEproof}
See Appendix~\ref{app:thm2}.
\end{IEEEproof}

Equation~\eqref{eq:Mb_H2G_compact} provides the access-link moments for arbitrary transmission probability $p_{\rm A}$. Setting $b=1$ yields the spatially averaged \ac{H2G} success probability under slotted ALOHA, while additionally setting $p_{\rm A}=1$ recovers the coverage probability of the always-active access link. The imaginary-order moments determine the \ac{H2G} \ac{MD} through \eqref{eq:generic_meta_Gil_Pelaez}, whereas the negative first moment is used in the subsequent relay-delay analysis.

\subsection{End-to-End Relay Moment}
\label{subsec:relay_moment_factorization}
The conditional end-to-end relay success probability in \eqref{eq:Ps_factorization_MD} factorizes into its \ac{L2H} and \ac{H2G} components for a fixed spatial realization. We show that, under the independence of the two spatial tiers and the isotropy of the \ac{LEO} process, this factorization holds after averaging over the spatial geometry.
\begin{lemma}
\label{lem:moment_factorization}
Under the considered relay architecture, the generalized moment of the conditional end-to-end success probability is
\begin{align}
    M_{b,{\rm r}}(\boldsymbol{\tau};p_{\rm A}) &= M_{b,{\rm L2H}}(\tau_{\rm LH}) M_{b,{\rm H2G}}(\tau_{\rm HG};p_{\rm A}),
    \label{eq:Mb_factorized}
\end{align}
where $M_{b,{\rm L2H}}(\tau_{\rm LH})$ and $M_{b,{\rm H2G}}(\tau_{\rm HG};p_{\rm A})$ are given in Lemma~\ref{lem:L2H_moments} and Theorem~\ref{thm:H2G_moments}, respectively. The result holds for every $b\in\mathbb C$ for which the corresponding generalized moments are absolutely finite.
\end{lemma}
\begin{IEEEproof}
See Appendix~\ref{app:lemma5}.    
\end{IEEEproof}
The factorization in \eqref{eq:Mb_factorized} enables the end-to-end relay moments to be evaluated separately for the optical feeder and the \ac{RF} access link. In particular, the dependence on the transmission probability $p_{\rm A}$ is confined to the \ac{H2G} moment.

\subsection{Coverage Probabilities as First Moments}
\label{subsec:coverage_first_moment}
The generalized moments derived in the preceding subsections provide the coverage probabilities of the direct and relay-assisted architectures as special cases. In particular, the first moment of the \ac{CSP} gives its coverage probability. For the \ac{H2G} link, setting $p_{\rm A}=1$ recovers the always-active model.
\begin{corollary}
\label{cor:compact_L2G_coverage}
The coverage probability of the direct \ac{L2G} architecture is
\begin{align}
    P_{{\rm c},{\rm L2G}}(\tau_{\rm LG}) &\triangleq \mathbb P(\mathcal C_{\rm L2G}) = M_{1,{\rm L2G}}(\tau_{\rm LG}).
    \label{eq:Pc_L2G}
\end{align}
Define
\begin{align}
    &\mathcal B_{\rm L}(x,\zeta) = \mathcal B_{1,{\rm L}}(x,\zeta) \nonumber\\
    &= 1-\frac{\omega_{\rm v}(\zeta)}{\pi} + \frac{1}{\pi} \int_{\omega_x(\zeta)}^{\omega_{\rm v}(\zeta)} \frac{\mathrm d\omega}{ 1+\tau_{\rm LG}x^{\alpha_{\rm L}} r_{\rm L}(\zeta,\omega)^{-\alpha_{\rm L}} }.
    \label{eq:B_L_def}
\end{align}
Then the direct \ac{L2G} coverage probability admits the compact
representation
\begin{align}
    &P_{{\rm c},{\rm L2G}}(\tau_{\rm LG}) = \frac{NM}{\pi R_{\rm L}R_{\rm e}} \int_{D_{\min}^{\rm LG}}^{\mathcal D_{\rm LG}} x \exp\left( -\frac{ \tau_{\rm LG}x^{\alpha_{\rm L}}\sigma_{\rm L}^{2} }{ P_{\rm t,L}^{\rm(RF)}g_{\rm L} } \right) \nonumber\\ 
    &\quad\times \left[ \int_0^{\pi/2} \mathcal B_{\rm L}(x,\zeta_x(\gamma))^{M-1} \,\mathrm d\gamma \right] \nonumber\\ 
    &\quad\times \left[ \int_0^{\pi/2} \mathcal B_{\rm L}(x,\zeta)^M \cos\zeta\,\mathrm d\zeta \right]^{N-1} \mathrm dx,
    \label{eq:Pc_L2G_compact_gamma}
\end{align}
where $\zeta_x(\gamma)$ is given in \eqref{eq:zeta_x_gamma}.
\end{corollary}
The result follows by setting $b=1$ in Theorem~\ref{thm:L2G_moments}. In particular, \eqref{eq:Bb_L_definition} reduces to \eqref{eq:B_L_def}, and \eqref{eq:Mb_L2G_compact} yields \eqref{eq:Pc_L2G_compact_gamma}. 
% The corresponding fully expanded expression is given in \eqref{eq:Pc_L2G_compact_gamma_expanded}.
% \begin{figure*}[!t]
% \normalsize
% \begin{align}
%     &P_{{\rm c},{\rm L2G}}(\tau_{\rm LG}) \!=\! \frac{NM}{\pi R_{\rm L}R_{\rm e}} \!\int_{D_{\min}^{\rm LG}}^{\mathcal D_{\rm LG}}\!\! x\exp\!\left(\! -\frac{ \tau_{\rm LG}x^{\alpha_{\rm L}}\sigma_{\rm L}^{2} }{ P_{\rm t,L}^{\rm(RF)}g_{\rm L} } \right)\!\!\! \left[\! \int_0^{\pi/2} \!\!\left(\!\! 1 \!-\! \frac{\omega_{\rm v}(\zeta_x(\gamma))}{\pi} \!+\! \frac{1}{\pi} \int_{\omega_x(\zeta_x(\gamma))} ^{\omega_{\rm v}(\zeta_x(\gamma))}\!\! \frac{\mathrm d\omega}{ 1+\tau_{\rm LG}x^{\alpha_{\rm L}} r_{\rm L}(\zeta_x(\gamma),\omega)^{-\alpha_{\rm L}} } \right)^{M-1}\!\!\!\! \mathrm d\gamma\! \right] \nonumber\\ 
%     &\qquad\times \Bigg[ \int_0^{\pi/2} \Bigg( 1-\frac{\omega_{\rm v}(\zeta)}{\pi} + \frac{1}{\pi} \int_{\omega_x(\zeta)}^{\omega_{\rm v}(\zeta)} \frac{\mathrm d\omega}{ 1+\tau_{\rm LG}x^{\alpha_{\rm L}} r_{\rm L}(\zeta,\omega)^{-\alpha_{\rm L}} } \Bigg)^M \cos\zeta \,\mathrm d\zeta \Bigg]^{N-1} \mathrm dx.
%     \label{eq:Pc_L2G_compact_gamma_expanded}
% \end{align}
% \hrulefill
% \end{figure*}
\begin{corollary}
\label{cor:relay_coverage_from_moments}
The end-to-end coverage probability of the decode-and-forward relay-assisted architecture under the always-active \ac{H2G} model is
\begin{align}
    P_{{\rm c},{\rm r}}(\tau_{\rm LH},\tau_{\rm HG}) &\triangleq \mathbb P(\mathcal C_{\rm r}) = M_{1,{\rm r}}(\boldsymbol{\tau};1) \nonumber\\ 
    &= M_{1,{\rm L2H}}(\tau_{\rm LH}) M_{1,{\rm H2G}}(\tau_{\rm HG};1) \nonumber\\ 
    &= P_{{\rm c},{\rm L2H}}(\tau_{\rm LH}) P_{{\rm c},{\rm H2G}}(\tau_{\rm HG}).
    \label{eq:Pc_relay_product}
\end{align}
The \ac{L2H} feeder coverage probability using the fixed optical coefficient $C_{\rm LH}$ is
\begin{align}
    &P_{{\rm c},{\rm L2H}}(\tau_{\rm LH}) = M_{1,{\rm L2H}}(\tau_{\rm LH}) = \int_{D_{\min}^{\rm LH}}^{\mathcal D_{\rm LH}} \Bigg[ 1-\frac{1}{ \Gamma(\alpha_{\rm G})\Gamma(\beta_{\rm G}) } \nonumber \\
    &\quad\times G_{1,3}^{2,1} \left( \frac{ \alpha_{\rm G}\beta_{\rm G}\tau_{\rm LH} d^2\exp(\beta_{\rm vis}d) }{ C_{\rm LH} } \,\middle|\, \begin{array}{c} 1\\ \alpha_{\rm G},\beta_{\rm G},0 \end{array} \right) \Bigg] \nonumber\\ 
    &\qquad\times \left[ -\frac{\mathrm d}{\mathrm d d} \left(V_{\rm orbit}^{\rm LH}(d)\right)^N \right] \mathrm d d.
    \label{eq:Pc_L2H_expanded}
\end{align}
For the \ac{H2G} link, define
\begin{align}
    &\mathcal B_{\rm H}(x,\varphi) \triangleq \mathcal B_{1,{\rm H}}(x,\varphi;1) \nonumber\\ 
    &= 1-\frac{\alpha_{\rm v}(\varphi)}{\pi} + \frac{1}{\pi} \int_{\alpha_0(x,\varphi)}^{\alpha_{\rm v}(\varphi)} \frac{\mathrm d\alpha}{ 1+\tau_{\rm HG}x^{\alpha_{\rm H}} d(\varphi,\alpha)^{-\alpha_{\rm H}} }.
    \label{eq:B_H_def}
\end{align}
The corresponding coverage probability is
\begin{align}
    &P_{{\rm c},{\rm H2G}}(\tau_{\rm HG}) = M_{1,{\rm H2G}}(\tau_{\rm HG};1) = \frac{2n_{\rm H}\lambda_{\rm u}R_{\rm H}^{2}}{aR_{\rm e}} \nonumber \\
    &\int_{D_{\min}^{\rm HG}}^{\mathcal D_{\rm HG}} x \left[ \int_{\substack{ 0<\varphi<\pi:\\ 0<\Psi(\varphi,x)<2 }} \frac{ \mathcal B_{\rm H}(x,\varphi)^{n_{\rm H}-1} }{ \sqrt{\Psi(\varphi,x)[2-\Psi(\varphi,x)]} } \,\mathrm d\varphi \right] \nonumber\\ 
    &\quad\times \exp\left( -2\pi\lambda_{\rm u}R_{\rm H}^{2} \int_0^\pi \left[ 1-\mathcal B_{\rm H}(x,\vartheta)^{n_{\rm H}} \right] \sin\vartheta\,\mathrm d\vartheta \right) \mathrm dx.
    \label{eq:Pc_H2G_compact}
\end{align}
\end{corollary}
The feeder coverage probability follows by setting $b=1$ in Lemma~\ref{lem:L2H_moments}, whereas the access-link coverage probability follows by setting $b=1$ and $p_{\rm A}=1$ in Theorem~\ref{thm:H2G_moments}. The end-to-end coverage factorization in \eqref{eq:Pc_relay_product} follows from Lemma~\ref{lem:moment_factorization} under the same specialization. Substituting \eqref{eq:Pc_L2H_expanded} and \eqref{eq:Pc_H2G_compact} into \eqref{eq:Pc_relay_product} gives the complete end-to-end coverage expression.

\subsection{Successful Relay Transmission Density and Mean Local Delay}
\label{subsec:md_delay}
\subsubsection{Successful Relay Transmission Density} While coverage probability characterizes the reliability of an individual transmission, it does not account for the number of transmissions that the network can simultaneously support. In particular, a denser deployment may yield a lower coverage probability owing to increased co-channel interference, yet support a larger number of successful transmissions per unit area. To capture this trade-off between spatial reuse and link reliability, we introduce the successful relay transmission density.

Under \ac{SCR-BCP}, the mean number of \acp{HAP} per unit area of the anchor shell is $\lambda_{\rm u}n_{\rm H}$. Since each platform independently accesses the channel with probability $p_{\rm A}$, the mean density of transmission attempts per slot is $\lambda_{\rm u}n_{\rm H}p_{\rm A}$. Accordingly, we define the successful relay transmission density as
\begin{align}
    &\mathcal S(\boldsymbol{\tau};p_{\rm A}) \triangleq \lambda_{\rm u}n_{\rm H}p_{\rm A} M_{1,{\rm r}}(\boldsymbol{\tau};p_{\rm A}) \nonumber\\ 
    &= \lambda_{\rm u}n_{\rm H}p_{\rm A} M_{1,{\rm L2H}}(\tau_{\rm LH}) M_{1,{\rm H2G}}(\tau_{\rm HG};p_{\rm A}),
    \label{eq:successful_transmission_density}
\end{align}
where the second equality follows from Lemma~\ref{lem:moment_factorization}. Here, $M_{1,{\rm r}}(\boldsymbol{\tau};p_{\rm A})$ represents the spatially averaged success probability of a representative attempted end-to-end relay transmission. Under the assumption that this probability represents the attempted links across the \ac{HAP} fleet, $\mathcal S$ quantifies the mean number of successful relay transmissions per unit anchor-shell area per slot. Increasing $\lambda_{\rm u}$, $n_{\rm H}$, or $p_{\rm A}$ provides more transmission opportunities but may reduce the success probability through increased \ac{H2G} interference. Consequently, the configuration that maximizes coverage probability need not maximize the successful relay transmission density. This metric provides a complementary measure of network performance from the perspective of spatial transmission efficiency.

\subsubsection{Mean Local Delay} While the successful relay transmission density characterizes the spatial transmission efficiency of the network, it does not capture the time required by a user to achieve a successful end-to-end delivery. In particular, a network may support a large number of simultaneous successful transmissions while some users experience repeated transmission failures owing to unfavorable serving geometries or strong co-channel interference. To complement the network-level transmission density with a user-level measure of temporal reliability, we characterize the mean local delay.

Consider repeated end-to-end relay transmissions over a fixed spatial realization $\mathcal G$, with the channel-access indicators, \ac{RF} fading gains, and optical turbulence independently resampled across slots. In each slot, the serving \ac{HAP} accesses the channel with probability $p_{\rm A}$. Conditioned on channel access, the relay transmission succeeds with probability $P_s(\boldsymbol{\tau}\mid\mathcal G)$. Consequently, the probability of a successful end-to-end transmission in a given slot is $p_{\rm A}P_s(\boldsymbol{\tau}\mid\mathcal G)$. Let $D$ denote the number of ALOHA slots required for the first successful end-to-end relay delivery, including the slots in which the serving \ac{HAP} does not access the channel. For a fixed spatial realization admitting both serving links, $D$ follows a geometric distribution with probability mass function
\begin{align}
    \mathbb P(D=k\mid\mathcal G) &= \left[ 1-p_{\rm A}P_s(\boldsymbol{\tau}\mid\mathcal G) \right]^{k-1} \nonumber\\ 
    &\quad\times p_{\rm A}P_s(\boldsymbol{\tau}\mid\mathcal G), \quad k=1,2,\ldots.
    \label{eq:local_delay_geometric_pmf}
\end{align}
The corresponding conditional mean local delay is therefore $\mathbb E[D\mid\mathcal G] = \frac{1}{ p_{\rm A}P_s(\boldsymbol{\tau}\mid\mathcal G) }.$ Consistently with the generalized-moment definition in \eqref{eq:generic_moment_definition}, we evaluate the spatial local-delay metric over the finite serving geometries as
\begin{align}
    \mathcal D(\boldsymbol{\tau};p_{\rm A}) &\triangleq \mathbb E_{\mathcal G}\left[ \mathbb E[D\mid\mathcal G]; D_{\rm HG}<\infty,D_{\rm LH}<\infty \right] \nonumber\\ 
    &= \frac{1}{p_{\rm A}} M_{-1,{\rm r}}(\boldsymbol{\tau};p_{\rm A}) \nonumber\\ 
    &= \frac{1}{p_{\rm A}} M_{-1,{\rm L2H}}(\tau_{\rm LH}) M_{-1,{\rm H2G}}(\tau_{\rm HG};p_{\rm A}),
    \label{eq:mean_local_delay}
\end{align}
The transmission probability $p_{\rm A}$ affects the local delay through two competing mechanisms. Reducing $p_{\rm A}$ alleviates co-channel interference but increases the waiting time between successive transmission attempts. Conversely, increasing $p_{\rm A}$ provides more frequent transmission opportunities but may reduce the \ac{CSP} owing to increased \ac{H2G} interference. The appropriate transmission probability must therefore balance the frequency of channel access against the reliability of each attempted transmission. In particular, the transmission probability that maximizes the successful relay transmission density need not minimize the mean local delay.

\subsubsection{Optimal ALOHA Transmission Probability} The successful relay transmission density and mean local delay provide two complementary perspectives on the design of slotted ALOHA. Increasing the transmission probability creates additional transmission opportunities but also intensifies co-channel interference. The optimal activity level therefore depends on whether the objective is to maximize spatial transmission efficiency or minimize user-level delay.

We first consider the transmission probability that maximizes the successful relay transmission density defined in \eqref{eq:successful_transmission_density}:
\begin{align}
    p_{\rm A,s}^{\star} &= \underset{0<p_{\rm A}\leq1}{\arg\max} \quad \mathcal S(\boldsymbol{\tau};p_{\rm A}).
    \label{eq:ALOHA_optimization}
\end{align}
This criterion maximizes the mean number of successful end-to-end relay transmissions per unit area per slot. Alternatively, the delay-oriented criterion minimizes the mean local delay as:
\begin{align}
    p_{{\rm A},{\rm d}}^{\star} &= \underset{0<p_{\rm A}\leq1}{\arg\min} \quad \mathcal D(\boldsymbol{\tau};p_{\rm A}).
    \label{eq:ALOHA_optimization_delay}
\end{align}
This objective balances the waiting time between channel-access attempts against the likelihood of repeated transmission failures. The two criteria need not yield the same operating point. Successful-transmission density depends on the first moment and favors aggregate spatial performance, whereas mean local delay depends on the negative first moment and is consequently more sensitive to geometries with low \acp{CSP}.

\begin{figure*}[t]
\centering
\subfloat[]
{\includegraphics[width = 0.23\textwidth]{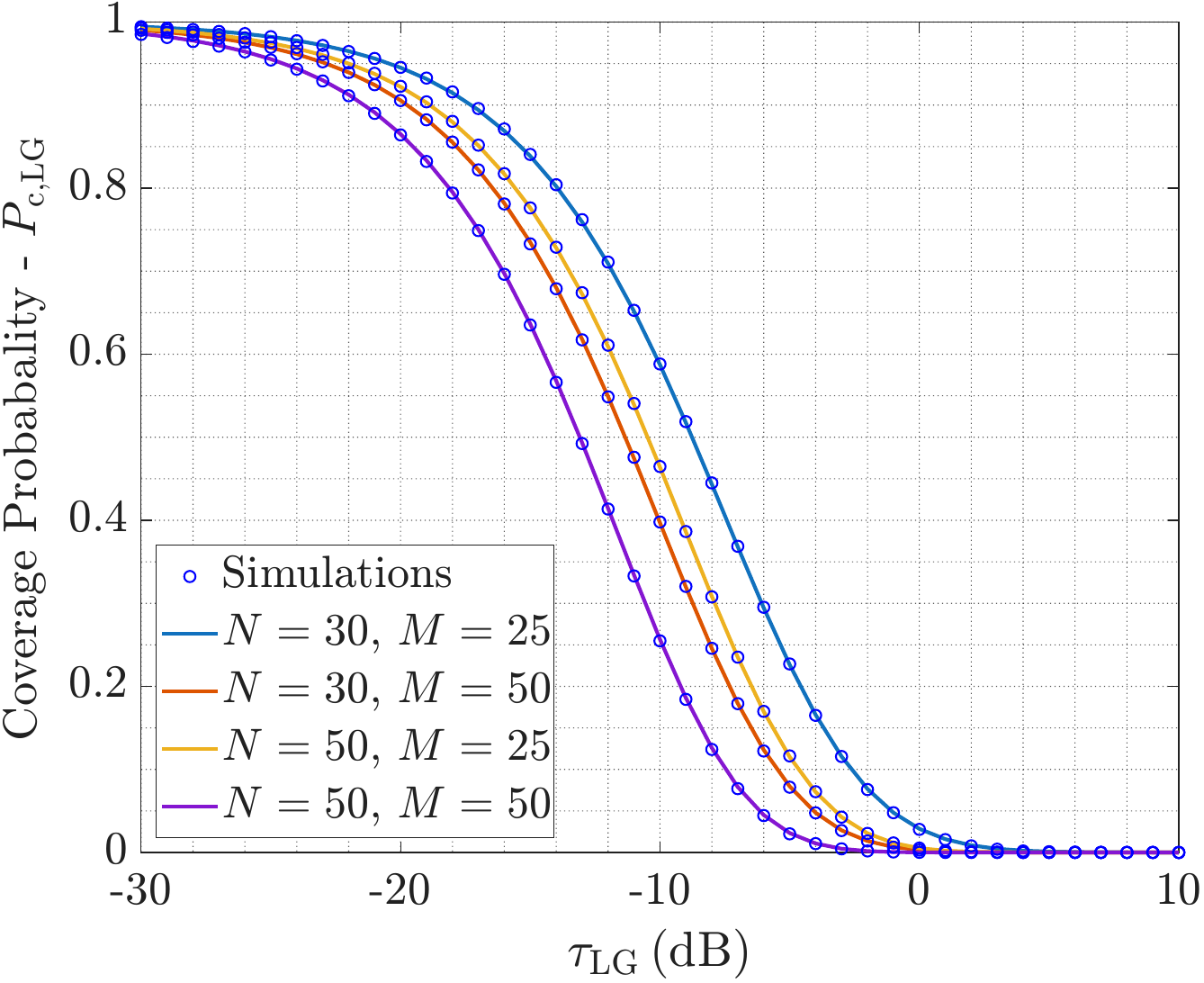}
\label{fig:l2g_validation}}
\hfil
\subfloat[]
{\includegraphics[width = 0.23\textwidth]{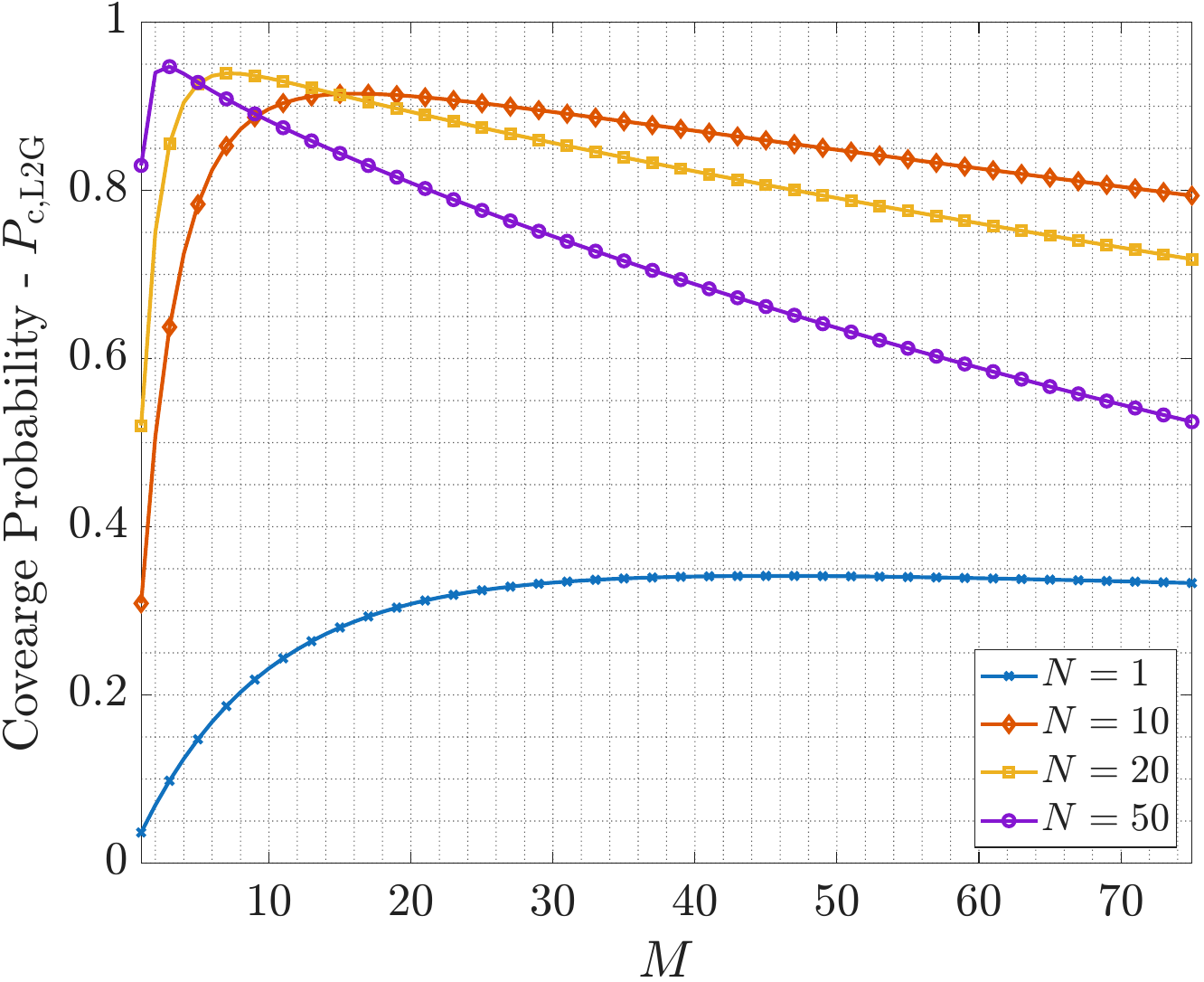}
\label{fig:l2g_vs_M}}
\hfil
\subfloat[]
{\includegraphics[width = 0.23\textwidth]{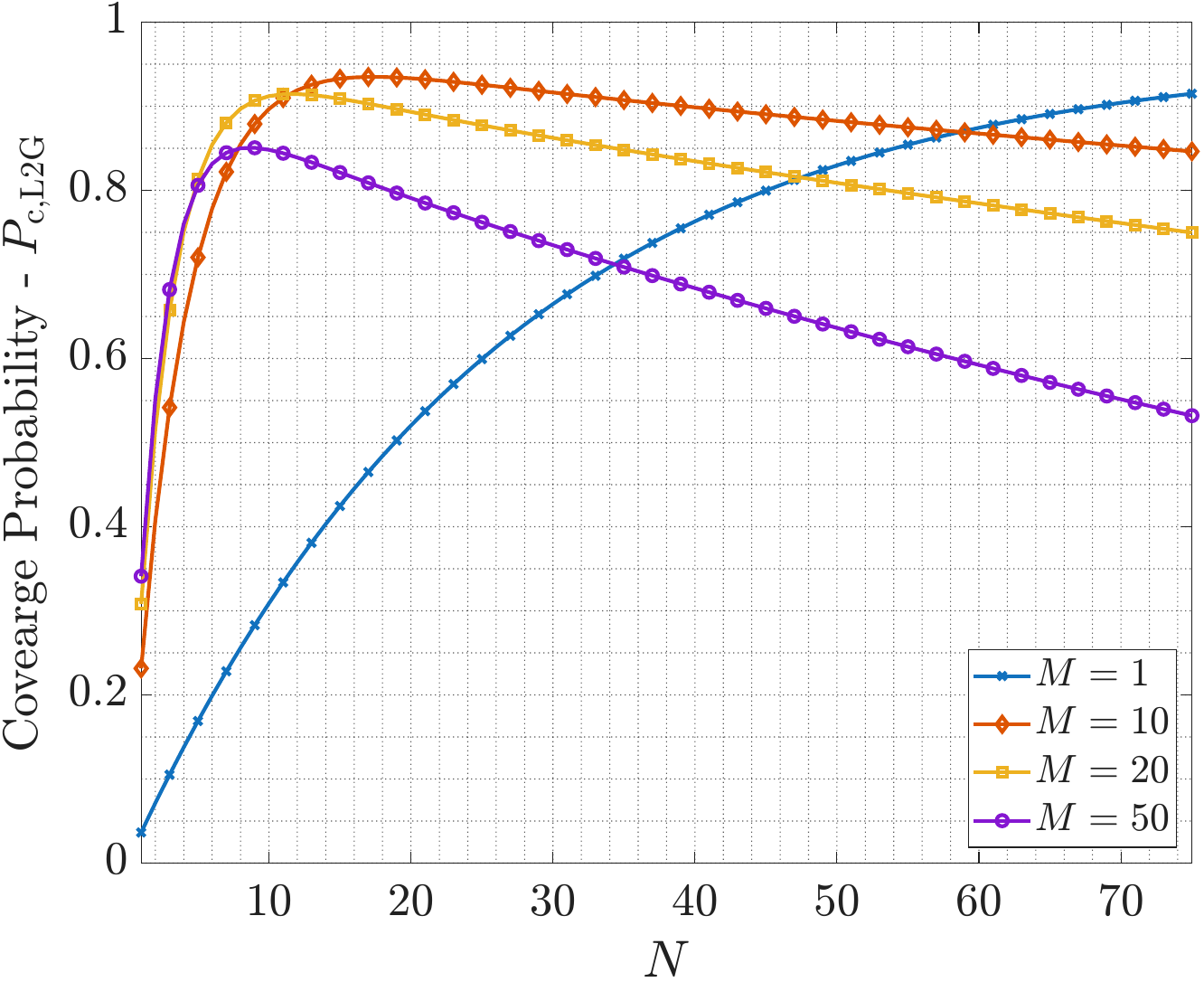}
\label{fig:l2g_vs_N}}
\hfil
\subfloat[]
{\includegraphics[width = 0.23\textwidth]{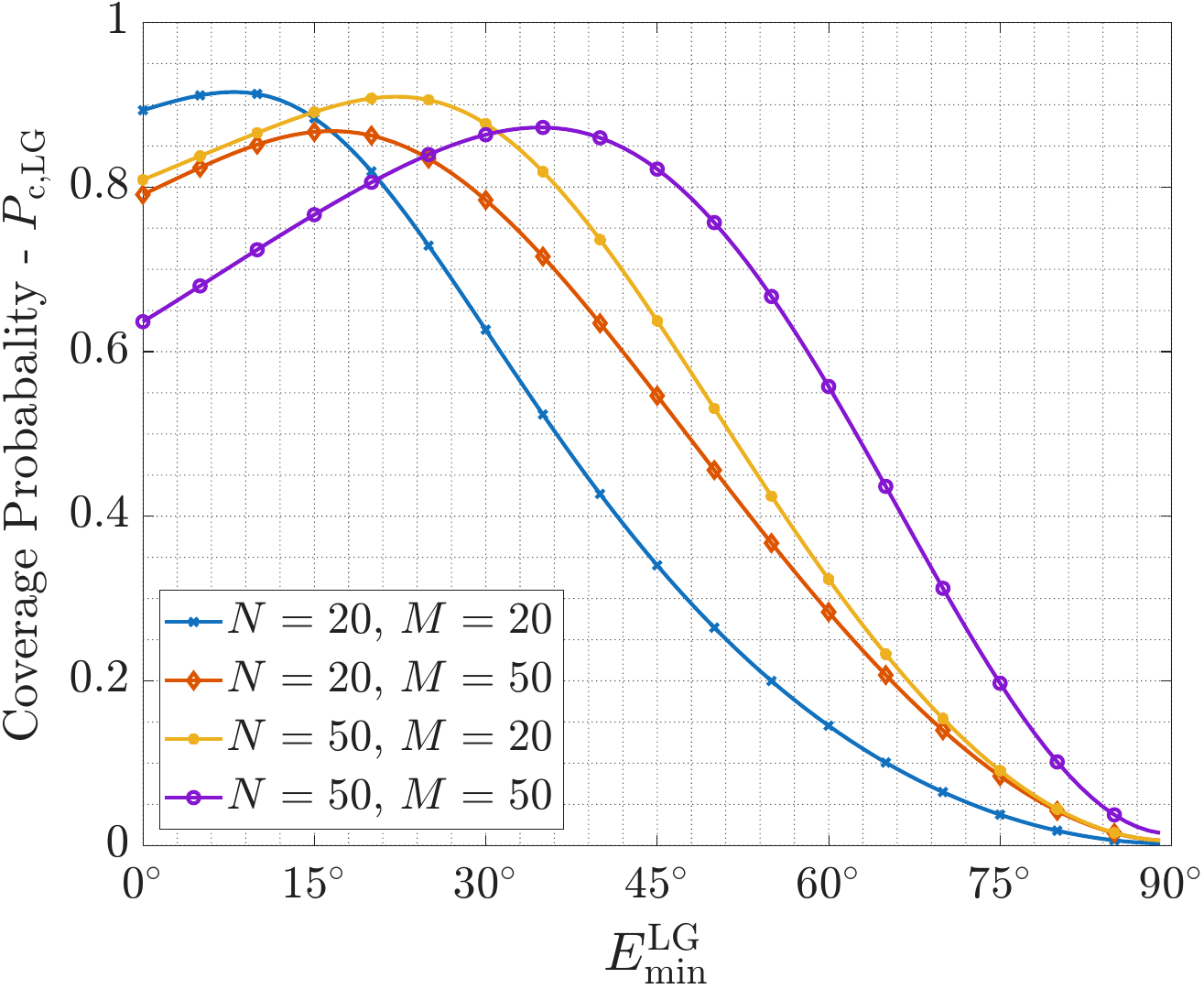}
\label{fig:coverage_vs_emin_LG}}
\caption{Direct \ac{L2G} coverage: (a) analytical and Monte Carlo results; (b) effect of the number of satellites per orbital plane, $M$; (c) effect of the number of orbital planes, $N$; and (d) effect of the minimum elevation angle, $E_{\min}^{\rm LG}$.}
\label{fig:r_b_1}
\end{figure*}

\section{Numerical Results}
\label{sec:numerical_results}
This section validates the analysis and examines how constellation structure, patrol geometry, visibility, and channel access shape the performance of the direct and relay-assisted architectures. Unless otherwise stated, $R_{\rm e}=6371$~km, $h_{\rm L}=500$~km, $N=30$, $M=25$, and $E_{\min}^{\rm LG}=E_{\min}^{\rm LH}=E_{\min}^{\rm HG}=0^\circ$. The link thresholds are $\tau_{\rm LG}=-15$~dB and $\tau_{\rm LH}=\tau_{\rm HG}=-10$~dB. For the \ac{HAP} tier, $\lambda_{\rm u}=10^{-5}$~km$^{-2}$, $h_{\rm H}=20$~km, and $a=1$~km; $n_{\rm H}=1$ and $10$ represent the single and multi-platform cases unless the fleet size is varied. The \ac{RF} path-loss exponents are $\alpha_{\rm L}=\alpha_{\rm H}=2$. For the \ac{L2G} link, $P_{\rm t,L}^{\rm(RF)}=40$~dBm, $g_{\rm L}=15$~dBi, and $\sigma_{\rm L}^{2}=-105$~dBm. The \ac{H2G} link is interference limited, and its common desired- and interfering-link gain is normalized to unity. For the \ac{L2H} feeder link, $(\alpha_{\rm G},\beta_{\rm G})=(4,2)$, $\beta_{\rm vis}=0$, and $C_{\rm LH}\approx1.5\times10^7$~km$^2$ in \eqref{eq:gamma_bar_L2H}\footnote{For the ideal shot-noise-limited heterodyne receiver, $\kappa_{\rm LH}=(\eta_q\lambda_{\rm opt})/(c\,h_{\rm P}B_{\rm opt})$, where $h_{\rm P}$ is Planck's constant and $c$ is the speed of light. We use $\lambda_{\rm opt}=1550$~nm, $P_{\rm t,L}^{\rm(opt)}=0.1$~W, $\eta_{\rm tx}=\eta_{\rm rx}=\eta_q=0.8$, $A_{\rm col}=\pi(0.1~\mathrm m)^2$, $\theta_{\rm div}=10^{-3}$~rad, $\mathcal A_{\rm p}=0.9$, and $B_{\rm opt}=1$~GHz.}. The coefficient $C_{\rm LH}$ is held fixed when the patrol radius or altitude is varied, so the conditional average \ac{SNR} changes through $D_{\rm LH}$. Relay-coverage results use $p_{\rm A}=1$; the ALOHA results subsequently vary $p_{\rm A}$.

\subsection{Coverage Probability of the Direct \ac{L2G} Link}
\subsubsection{Direct \ac{LEO}-to-Ground Coverage Validation} Figure~\ref{fig:l2g_validation} compares Corollary~\ref{cor:compact_L2G_coverage} with Monte Carlo simulations for four orbital configurations. The analytical curves closely match the simulation results over the entire range of $\tau_{\rm LG}$. Coverage decreases with the target threshold, while the ordering of the configurations already indicates that performance is governed by constellation structure rather than satellite population alone.

\subsubsection{Impact of \ac{LEO} Constellation Dimensions}
\label{subsubsec:leo_dimensions}
Figures~\ref{fig:l2g_vs_M} and~\ref{fig:l2g_vs_N} reveal the same availability-interference trade-off along the two constellation dimensions. Increasing either $M$ or $N$ initially improves visible-satellite availability and serving-link geometry. Once this gain saturates, the additional visible satellites primarily strengthen co-channel interference, producing an interior coverage maximum. The coverage-maximizing value of one dimension therefore decreases as the other grows. An exception occurs for $M=1$, for which increasing $N$ remains beneficial over the evaluated range because orbital diversity is still the dominant effect. These results show that $N$ and $M$ should be jointly selected; the total satellite population alone does not determine direct-link coverage.

\subsubsection{Impact of the Minimum Elevation Angle}
\label{subsubsec:emin_LG}
Figure~\ref{fig:coverage_vs_emin_LG} shows the direct \ac{L2G} coverage probability as a function of $E_{\min}^{\rm LG}$ for different $(N,M)$ configurations. All four curves exhibit an interior maximum. Since the nearest satellite also has the highest elevation, increasing the mask leaves the serving satellite unchanged as long as at least one satellite remains visible. The initial improvement in coverage is therefore due to the exclusion of distant co-channel interferers. Beyond the optimum, the loss in serving-satellite availability outweighs this reduction in interference. The optimum depends on how satellites are distributed among the orbital planes. For example, the configurations $(N,M)=(20,50)$ and $(50,20)$ both contain $1000$ satellites, yet their maximum coverage probabilities are approximately $0.868$ at $17^\circ$ and $0.910$ at $22^\circ$, respectively. Hence, the elevation mask and constellation dimensions should be configured jointly.
\begin{figure*}[t]
\centering
\subfloat[]
{\includegraphics[width = 0.23\textwidth]{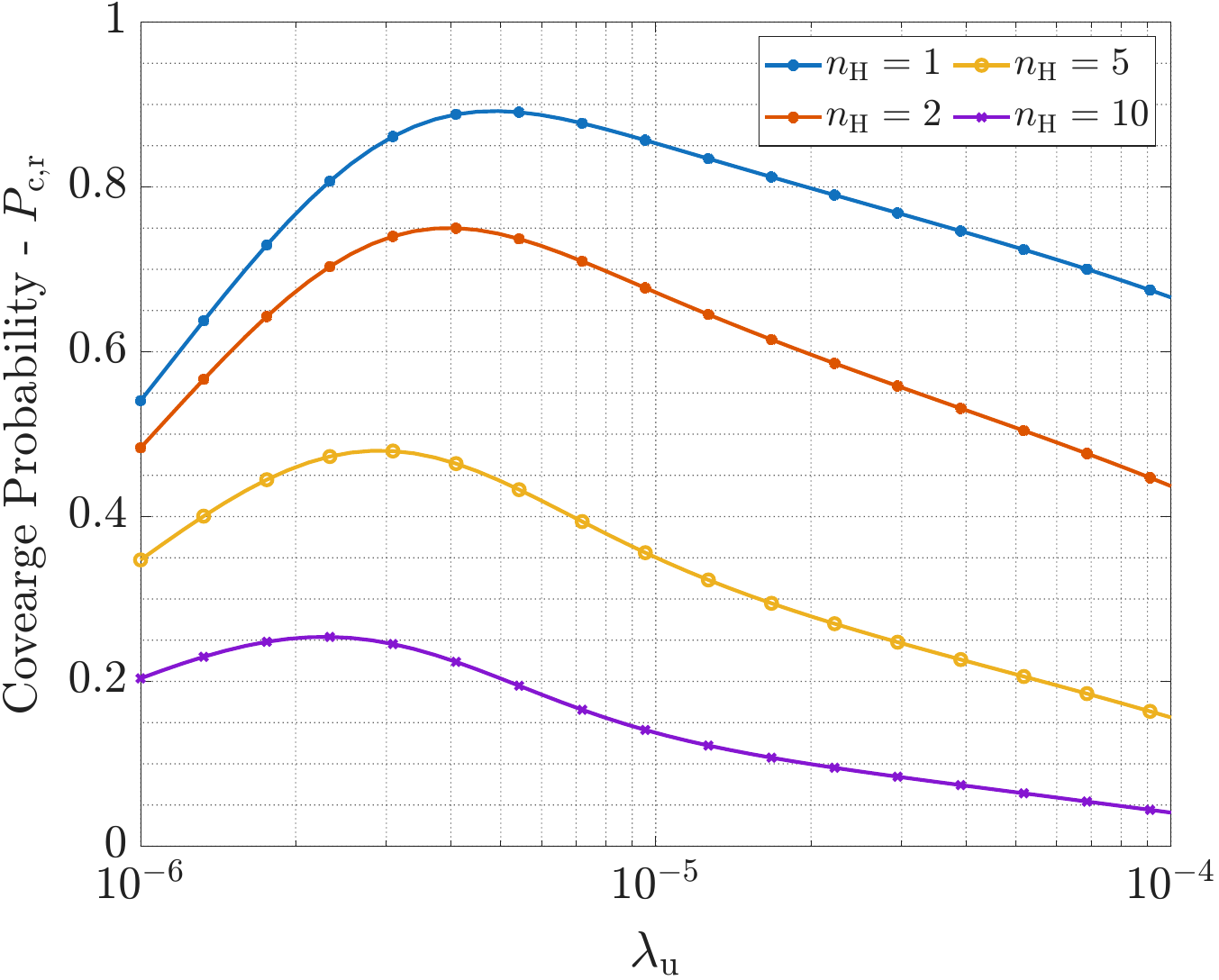}
\label{fig:Pc_lambda_u}}
\hfil
\subfloat[]
{\includegraphics[width = 0.23\textwidth]{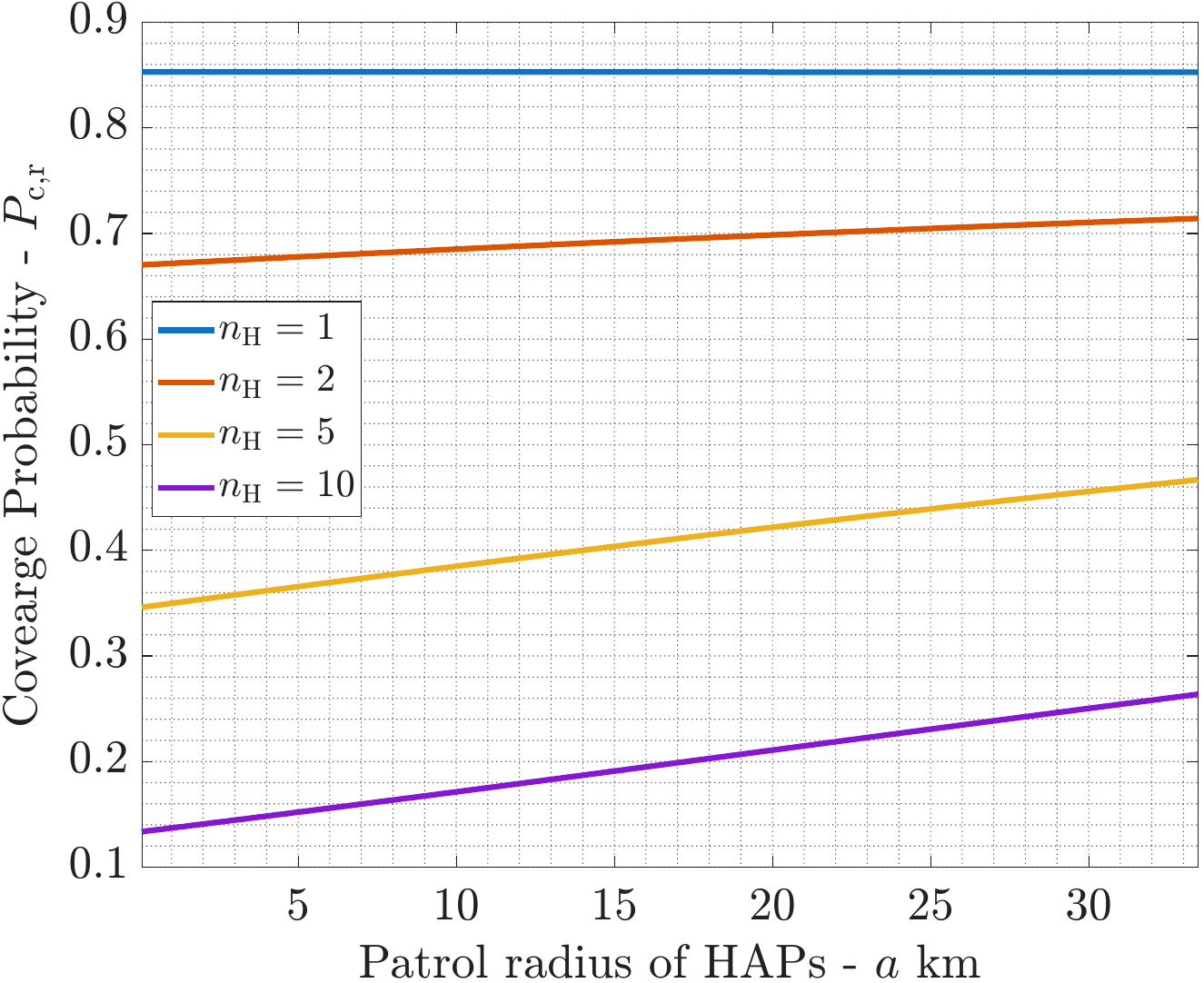}
\label{fig:relay_vs_patrol_radius}}
\hfil
\subfloat[]
{\includegraphics[width = 0.23\textwidth]{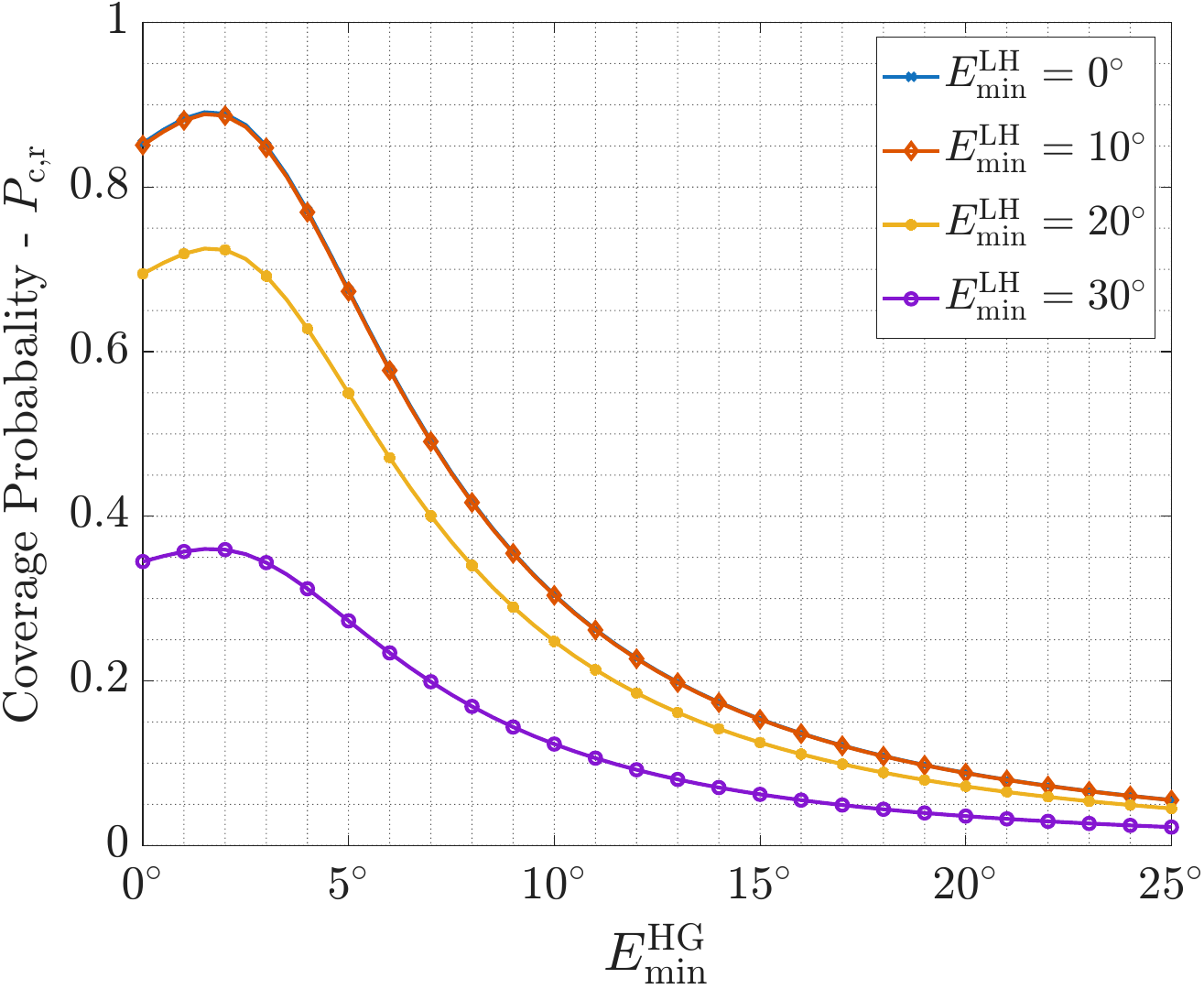}
\label{fig:cov_vs_emin_leo}}
\hfil
\subfloat[]
{\includegraphics[width = 0.23\textwidth]{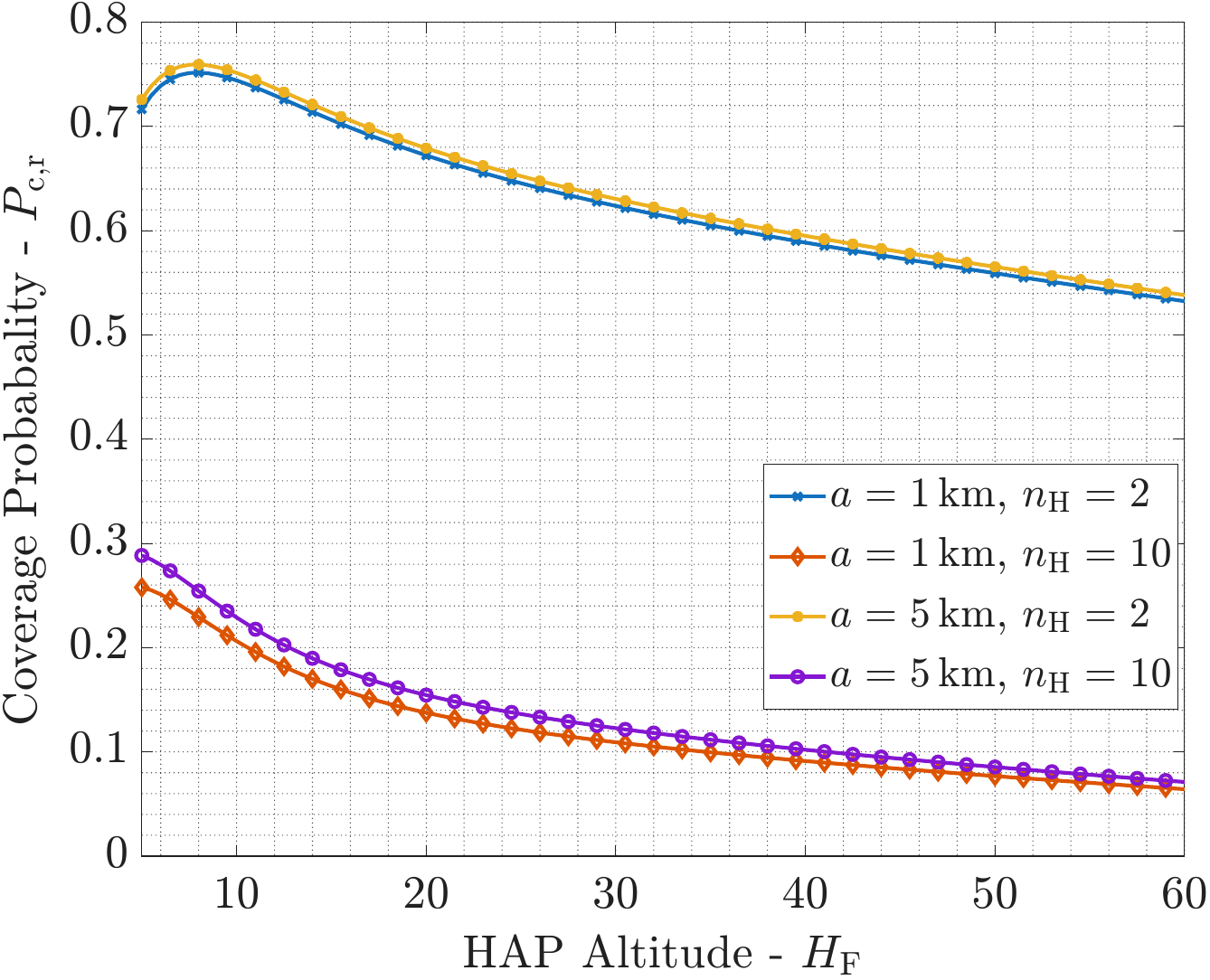}
\label{fig:cov_vs_haps_altitude}}
\caption{End-to-end relay coverage versus (a) patrol-anchor density $\lambda_{\rm u}$ and (b) patrol radius $a$ for different $n_{\rm H}$, (c) $E_{\min}^{\rm HG}$ for different $E_{\min}^{\rm LH}$, and (d) actual \ac{HAP} altitude $H_{\rm F}$ for different $(a,n_{\rm H})$.}
\label{fig:r_b_2}
\end{figure*}

\subsection{Coverage Probability of the LEO-HAP Relay Architecture}
\subsubsection{Impact of Patrol-Anchor Density}
\label{subsubsec:lambda_u}
Figure~\ref{fig:Pc_lambda_u} shows that relay coverage is unimodal in $\lambda_{\rm u}$. At low density, additional patrol regions improve the probability and proximity of a visible serving \ac{HAP}; at high density, the increase in other-ring interference becomes dominant. Because each new anchor introduces $n_{\rm H}$ platforms, larger fleets strengthen the interference growth and shift both the coverage-maximizing density and the attainable maximum downward. Thus, anchor density and per-ring population cannot be dimensioned independently.

\subsubsection{Impact of Patrol Radius}
\label{subsubsec:patrol_radius}
Figure~\ref{fig:relay_vs_patrol_radius} isolates the role of same-ring geometry. For $n_{\rm H}=1$, coverage is nearly invariant to $a$: there is no same-ring interference, the platform direction remains isotropic, and the induced change in $H_{\rm F}$ is below $0.1$~km over the sweep. With multiple platforms, a larger patrol radius spreads the platforms around their anchor and weakens same-ring interference. The resulting benefit is modest for $n_{\rm H}=2$ but pronounced for $n_{\rm H}=10$, whose coverage nearly doubles over the evaluated range. Nevertheless, the wider patrol only partly offsets the interference generated by a large per-ring fleet.
\begin{figure*}[t]
\centering
\subfloat[]
{\includegraphics[width = 0.23\textwidth]{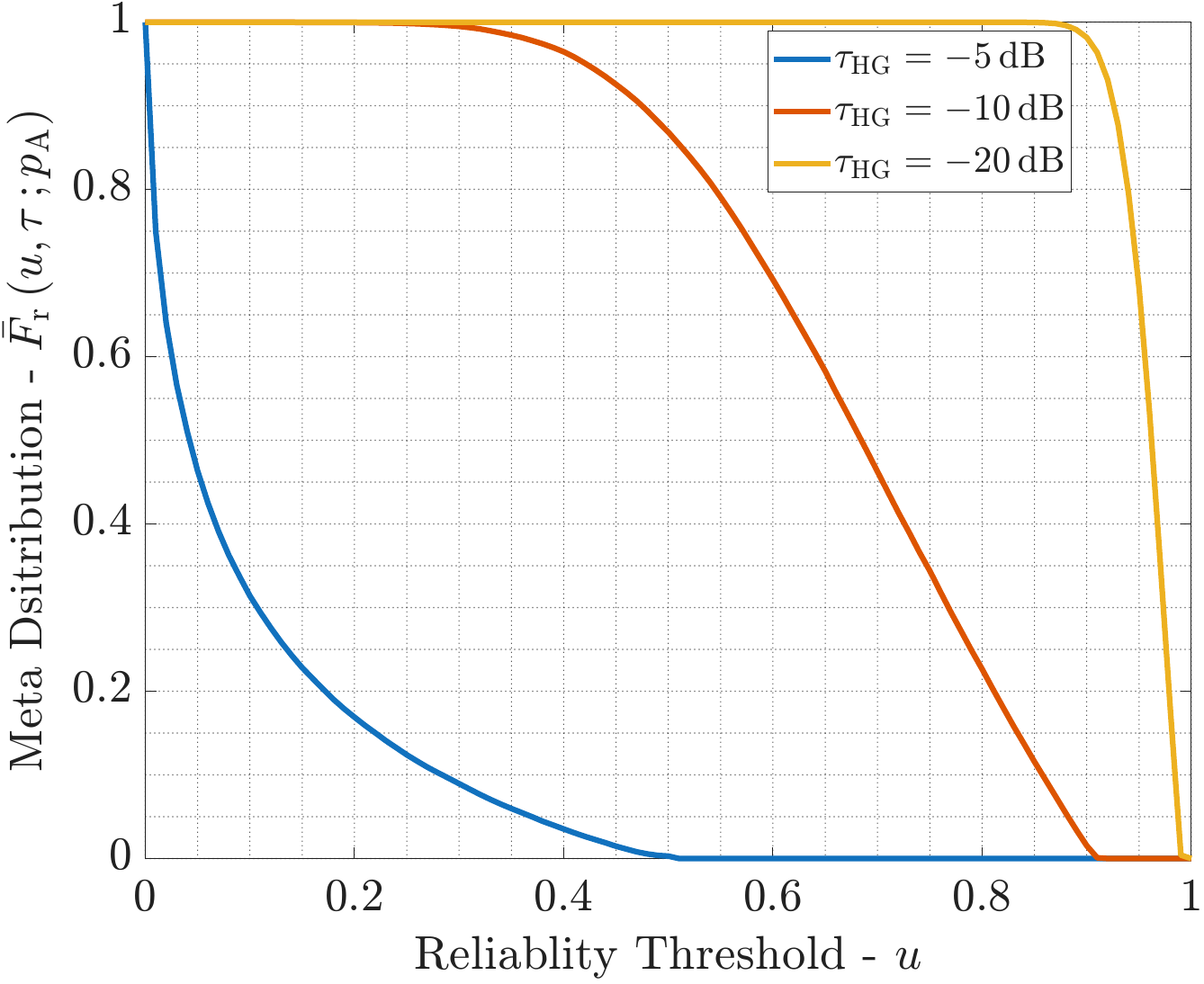}
\label{fig:MD_vs_x}}
\hfil
\subfloat[]
{\includegraphics[width = 0.23\textwidth]{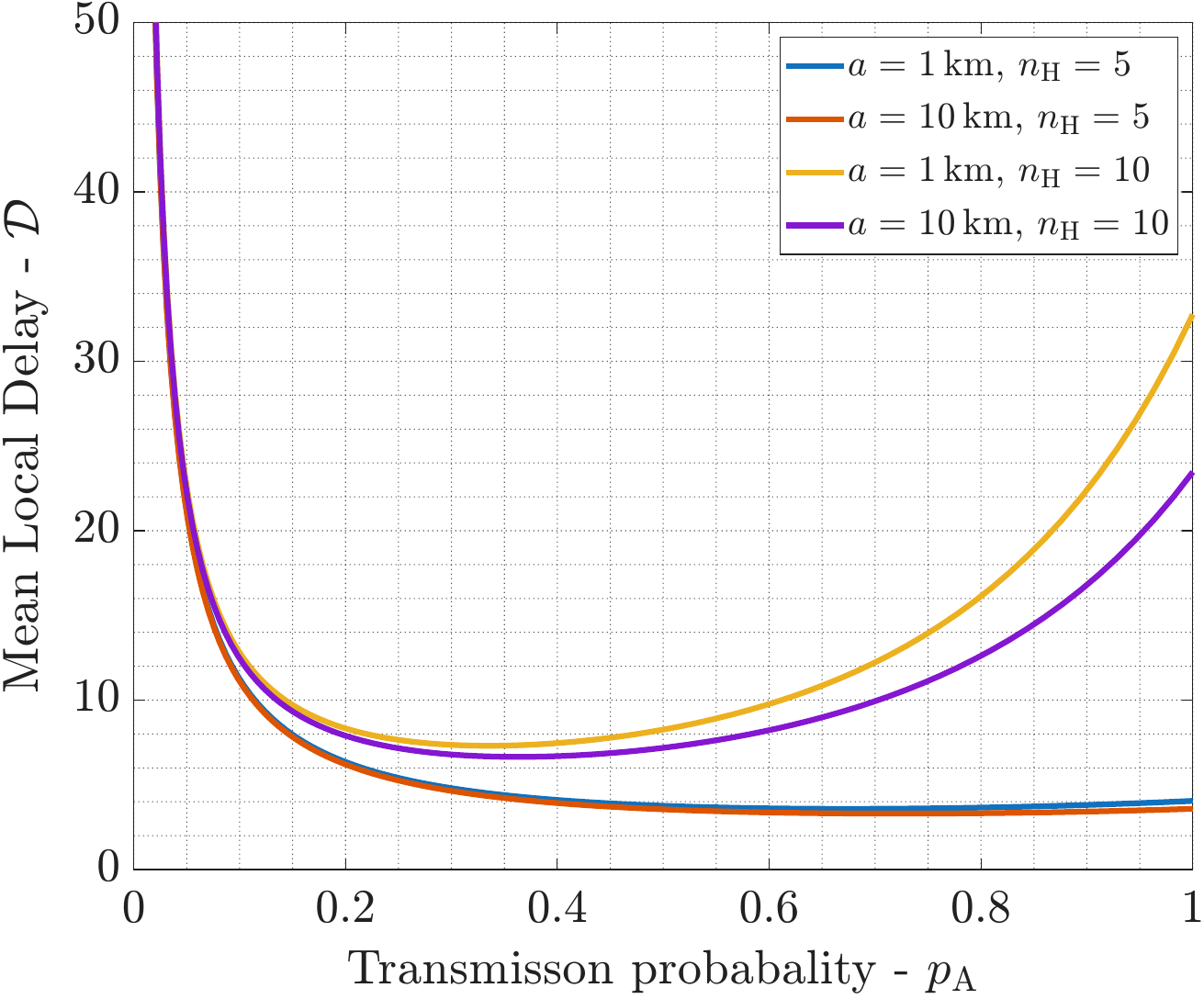}
\label{fig:result_delay_set}}
\hfil
\subfloat[]
{\includegraphics[width = 0.23\textwidth]{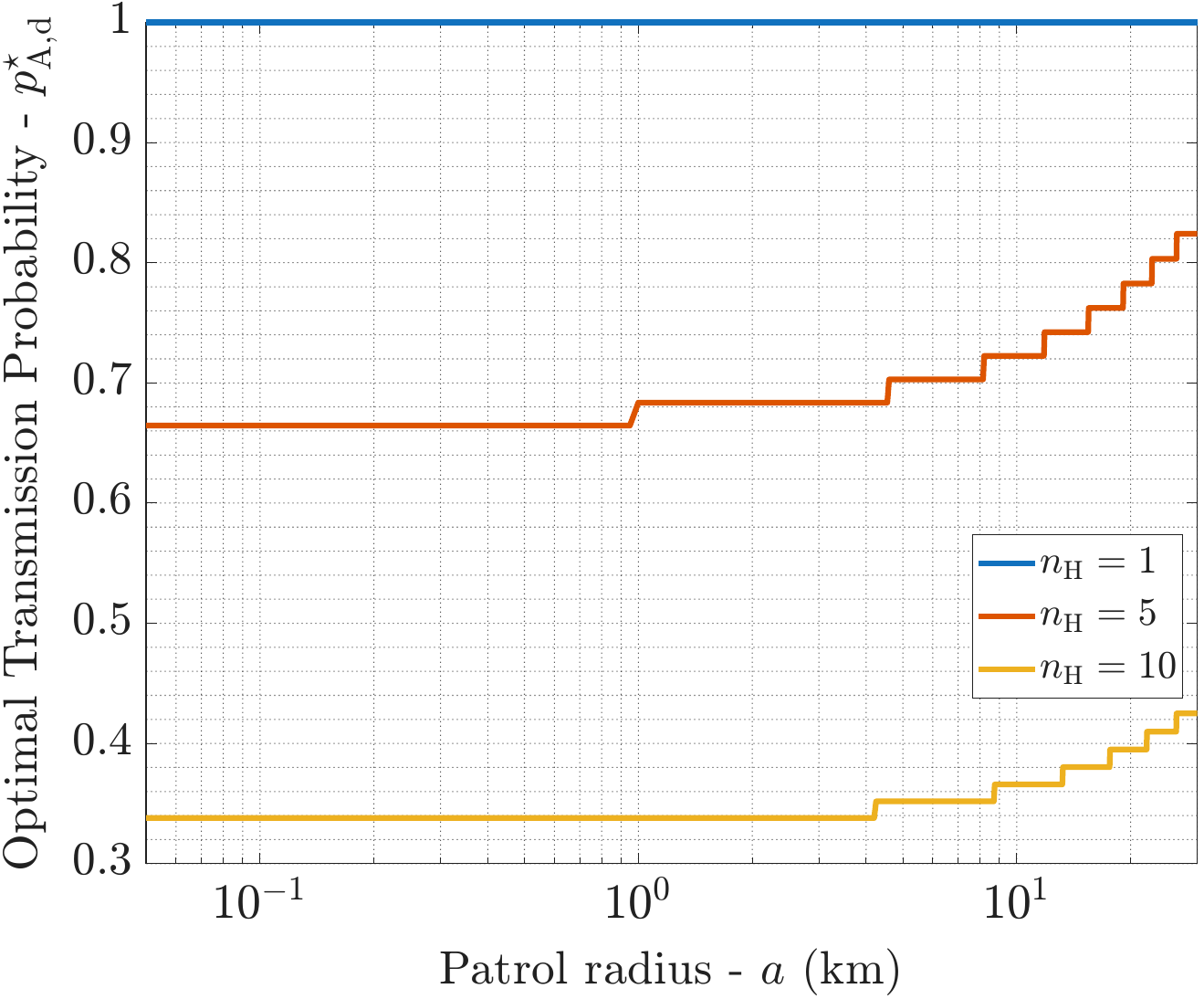}
\label{fig:optimal_p_vs_a}}
\hfil
\subfloat[]
{\includegraphics[width = 0.23\textwidth]{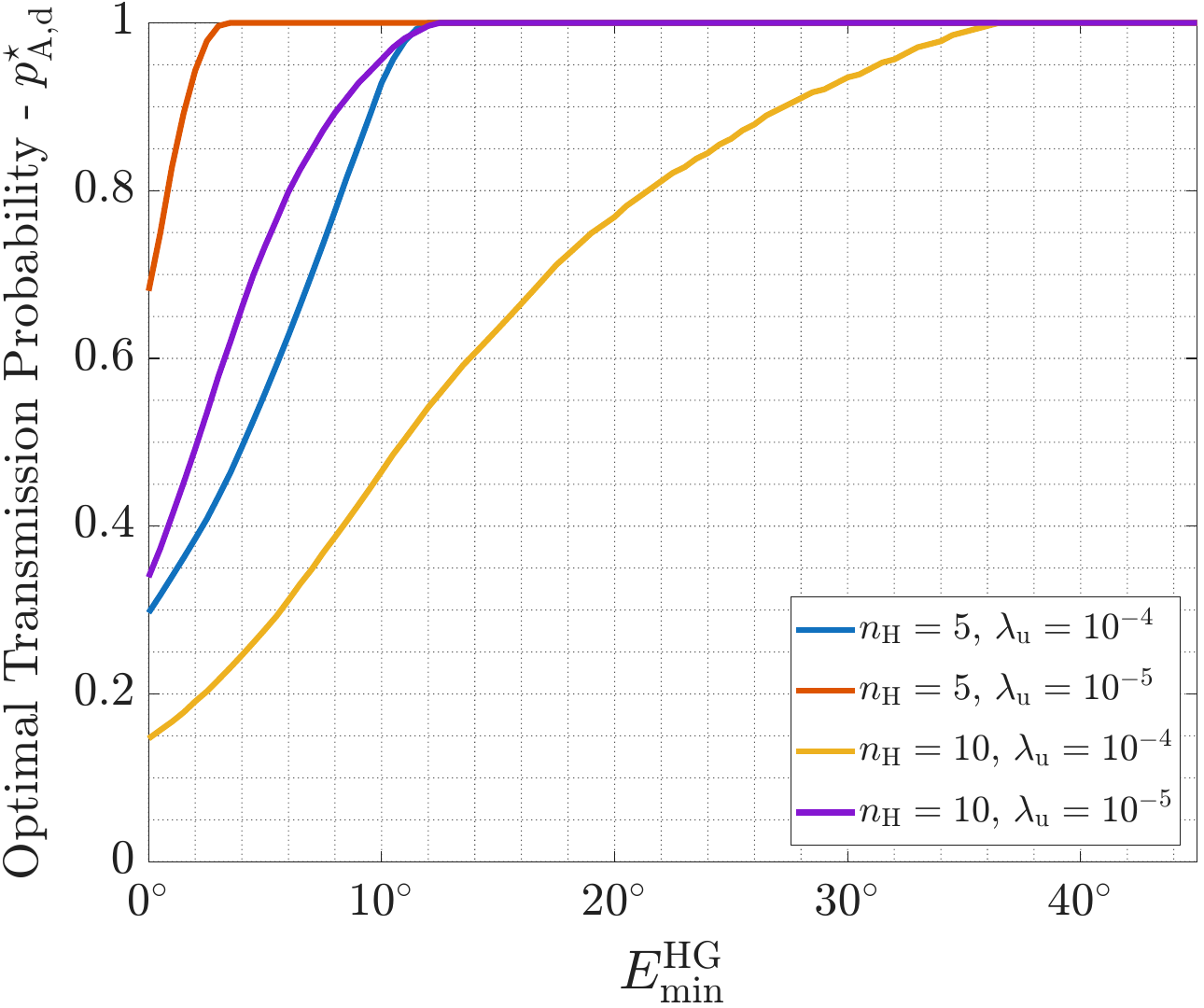}
\label{fig:popt_vs_EminH}}
\caption{\ac{MD} and delay-oriented results: (a) end-to-end relay \ac{MD} for different $\tau_{\rm HG}$ at $p_{\rm A}=1$; (b) $\mathcal D$ versus $p_{\rm A}$ for $n_{\rm H}\in\{5,10\}$ and $a\in\{1,10\}$~km, with the vertical axis limited to $50$ slots; and $p_{{\rm A},{\rm d}}^\star$ versus (c) patrol radius and (d) $E_{\min}^{\rm HG}$.}
\label{fig:r_b_3}
\end{figure*}

\subsubsection{Impact of the \ac{H2G} and \ac{L2H} Elevation Masks}
\label{subsubsec:relay_elevation}
The two relay hops respond differently to their elevation masks, as shown in Fig.~\ref{fig:cov_vs_emin_leo}. Increasing $E_{\min}^{\rm HG}$ initially removes distant \ac{H2G} interferers while preserving the serving platform, but eventually reduces \ac{HAP} availability; hence, all curves attain an interior maximum near $1.5^\circ$. By contrast, increasing $E_{\min}^{\rm LH}$ only reduces feeder availability because the optical link is noise limited and receives no interference-removal benefit. The factorization in \eqref{eq:Pc_relay_product} implies that changing $E_{\min}^{\rm LH}$ scales the relay coverage without changing the maximizing \ac{H2G} mask, explaining the common optimum across the four curves.

\subsubsection{Impact of \ac{HAP} Altitude}
Figure~\ref{fig:cov_vs_haps_altitude} reflects the combined altitude dependence of the two relay hops. A higher platform enlarges the \ac{H2G} visibility region but also increases the serving distance and the number of visible interferers. It simultaneously shortens an eligible \ac{L2H} link at a fixed geocentric separation while contracting the feeder visibility region. For $n_{\rm H}=2$, these effects yield a shallow low-altitude optimum; for $n_{\rm H}=10$, the interference and distance penalties dominate throughout the sweep. The wider patrol remains beneficial for both fleet sizes through the same-ring interference reduction identified in Section~\ref{subsubsec:patrol_radius}.

\subsubsection{Impact of Gamma-Gamma Turbulence Parameters}
\begin{figure}[t]
\centering
\subfloat[]
{\includegraphics[width = 0.23\textwidth]{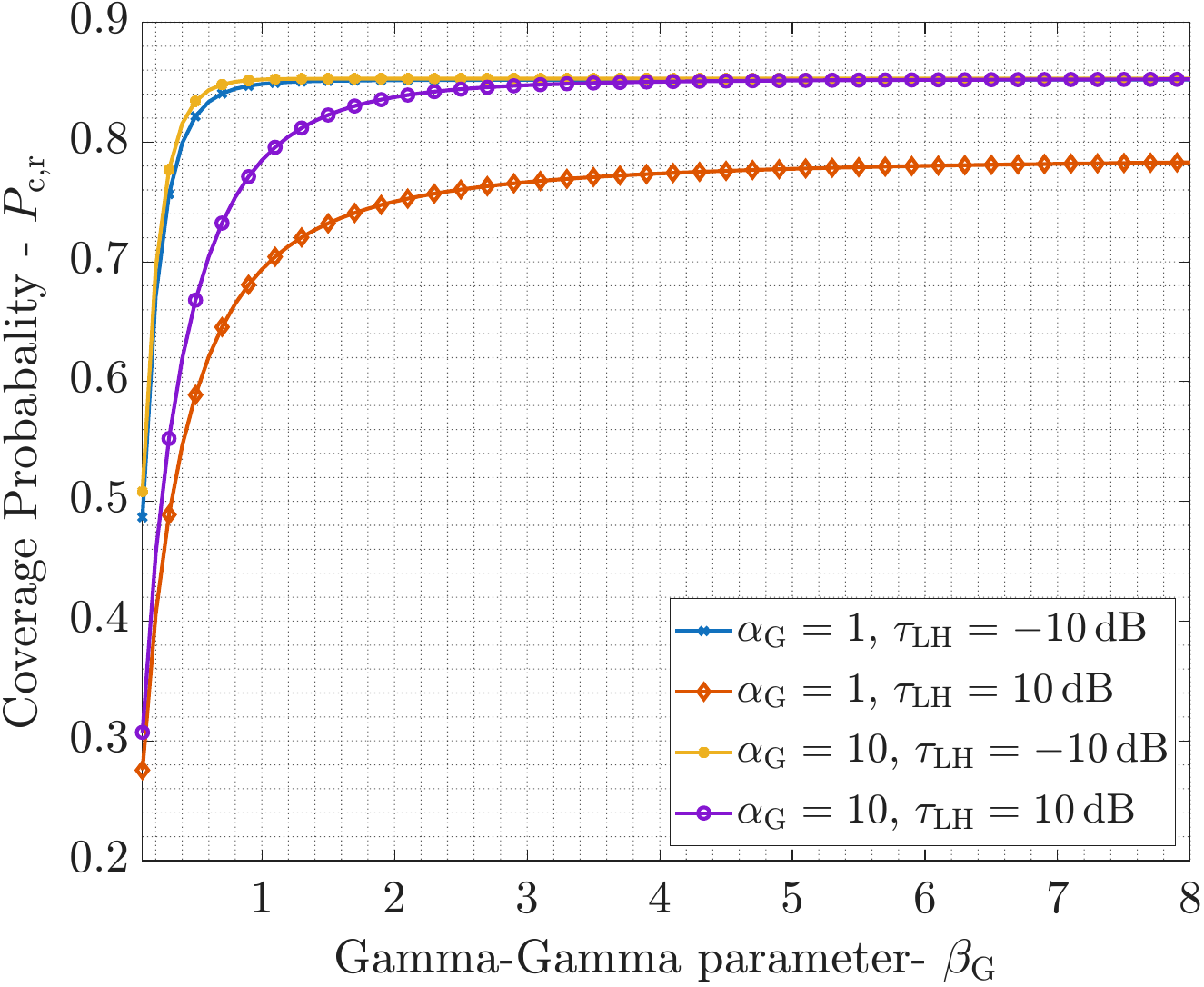}
\label{fig:cov_vs_beta_G}}
\hfil
\subfloat[]
{\includegraphics[width = 0.23\textwidth]{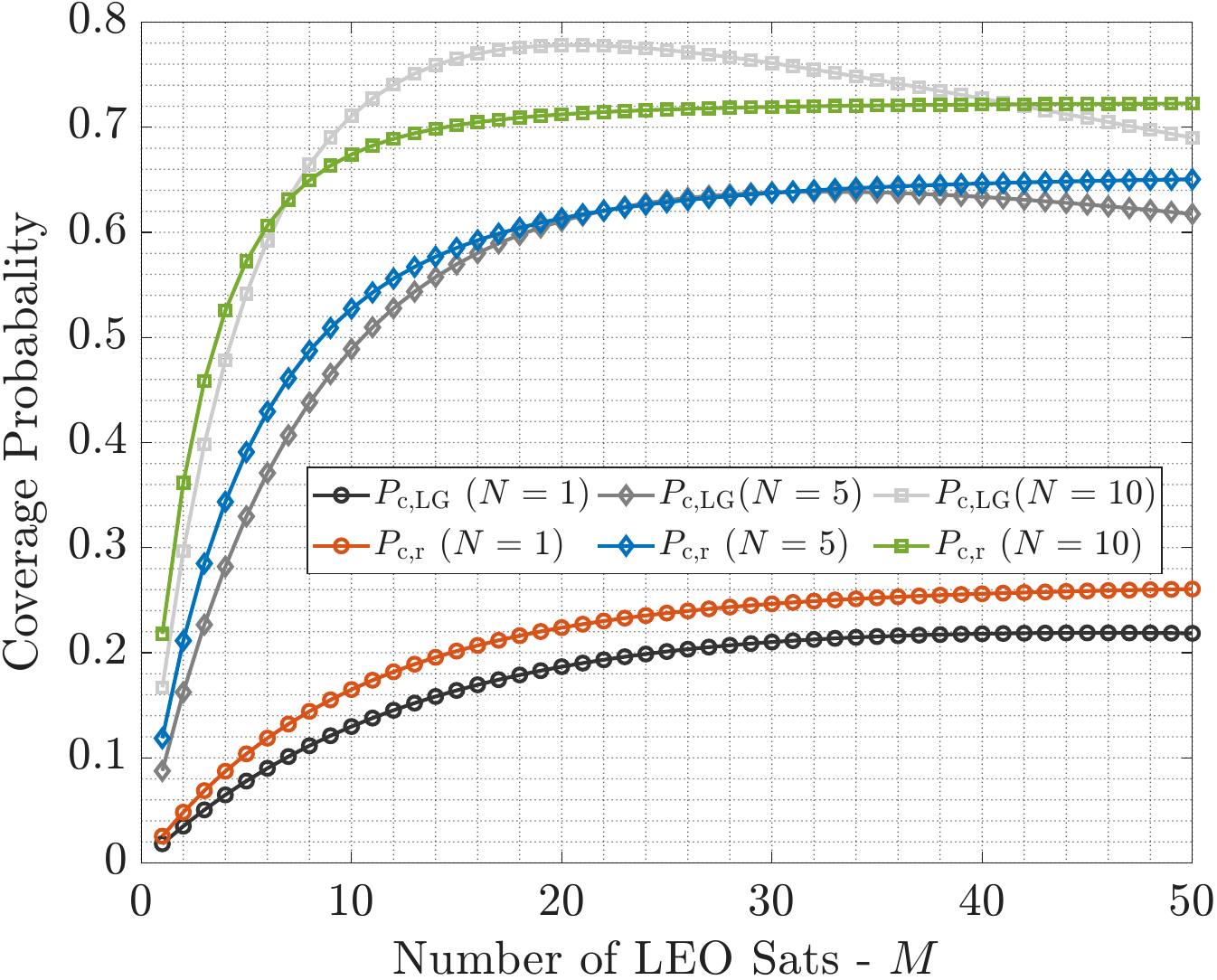}
\label{fig:direct_vs_relay_M}}
\caption{(a) Relay coverage versus $\beta_{\rm G}$ for different $(\alpha_{\rm G},\tau_{\rm LH})$. (b) Direct and relay-assisted coverage versus $M$ for $N\in\{1,5,10\}$.}
\label{fig:r_b_4}
\end{figure}

Figure~\ref{fig:cov_vs_beta_G} shows that relay coverage increases with $\beta_{\rm G}$ and approaches a limiting value as the small-scale irradiance fluctuations weaken. From $H_{\rm t}=U_{\rm t}V_{\rm t}$, increasing $\beta_{\rm G}$ concentrates $V_{\rm t}$ around unity, while the residual large-scale fluctuations remain governed by $\alpha_{\rm G}$. Consequently, the effect of $\alpha_{\rm G}$ becomes negligible at the relaxed feeder threshold but remains visible when $\tau_{\rm LH}=10$~dB, for which the success event is more sensitive to the upper tail of the turbulence gain.

\subsection{Direct \ac{LEO} Versus Relay-Assisted Coverage}
\label{subsec:direct_relay_comparison}

Figure~\ref{fig:direct_vs_relay_M} compares the two architectures as $M$ varies for $N\in\{1,5,10\}$. The direct-link mask $E_{\min}^{\rm LG}=7.75^\circ$ retains approximately half the satellite-cap area visible at $0^\circ$, while $E_{\min}^{\rm HG}=E_{\min}^{\rm LH}=0^\circ$. To impose the same spectral-efficiency requirement, decode-and-forward relaying uses two equal-duration phases, giving $\tau_{\rm LH}=\tau_{\rm HG}=(1+\tau_{\rm LG})^2-1$ in linear units; $\tau_{\rm LG}=-10$~dB therefore corresponds to $-6.78$~dB on each relay hop.

% The comparison exposes three operating regimes. With sparse orbital structure, relaying compensates for limited direct visibility; thus, it dominates for $N=1$. At intermediate constellation dimensions, direct transmission benefits from adequate serving-satellite availability without the two-hop reliability requirement, and it outperforms relaying over $23\leq M\leq30$ for $N=5$ and $7\leq M\leq41$ for $N=10$. At larger $M$, direct-link interference continues to grow, whereas the noise-limited feeder link benefits from satellite availability without additional optical interference; relay coverage therefore approaches an access-link-limited saturation level and regains the advantage. Architecture selection must consequently account for both the allocation of satellites across planes and the distinct interference mechanisms of the two routes.
For $N=1$, the relay architecture consistently outperforms direct transmission throughout the considered range of $M$. For $N=5$, the two architectures achieve comparable coverage at intermediate satellite populations, with direct transmission marginally outperforming relaying for $23\leq M\leq30$. The crossover behavior reflects the contrasting interference regimes of the two architectures. On the direct \ac{L2G} link, increasing $M$ initially improves availability and proximity, but co-channel interference eventually drives coverage downward. On the relay path, by contrast, the noise-limited \ac{FSO} feeder link benefits monotonically from higher satellite density without incurring additional interference, so relay coverage rises monotonically toward a saturation ceiling set by the \ac{H2G} hop and two-hop availability. Accordingly, relaying is advantageous in two distinct regimes: sparse constellations ($N=1$, or small $M$) where direct visibility is scarce, and dense constellations where direct \ac{L2G} interference dominates. Conversely, direct transmission can outperform relaying over an intermediate window most notably for $N=10$, where it peaks near $0.778$ at $M=21$ because direct availability is adequate, aggregate \ac{L2G} interference remains moderate, and the single-hop link avoids the two-hop reliability penalty.

\subsection{\ac{MD} and Slotted ALOHA}
\label{subsec:numerical_md_access}

\subsubsection{\ac{MD} of the Relay-Assisted Network}
Figure~\ref{fig:MD_vs_x} presents $\bar F_{\rm r}(u,\boldsymbol{\tau};p_{\rm A})$, the fraction of spatial realizations whose conditional end-to-end reliability exceeds $u$, for $\tau_{\rm HG}\in\{-5,-10,-20\}$~dB. Decreasing $\tau_{\rm HG}$ increases every \ac{H2G} factor in \eqref{eq:Ps_relay_explicit_MD} while leaving the feeder contribution unchanged, and therefore shifts the entire \ac{MD} upward. The rapid decay at $-5$~dB indicates that moderate reliability is attained only by favorable geometries, whereas the mass at high reliability grows substantially at $-20$~dB. The remaining decline near $u=1$ reflects spatial heterogeneity in the serving distances, interference field, and feeder-link reliability, which is not visible from average coverage alone.

\subsubsection{Mean Local Delay}
Figure~\ref{fig:result_delay_set} shows the local-delay metric $\mathcal D = p_{\rm A}^{-1}M_{-1,{\rm r}}$ versus $p_{\rm A}$ for $n_{\rm H}\in\{5,10\}$ and $a\in\{1,10\}$~km. All curves exhibit a non-monotonic behavior, reflecting the competing effects of transmission opportunities and co-channel interference. As $p_{\rm A}\to0$, the delay becomes unbounded owing to increasingly infrequent transmission opportunities. Conversely, at large $p_{\rm A}$, the increasing interference from simultaneously active \acp{HAP} reduces the \ac{CSP}, thereby increasing $M_{-1,{\rm r}}$. These competing effects give rise to an intermediate delay-minimizing transmission probability. The shift of $p_{{\rm A},{\rm d}}^\star$ across curves follows directly from the spatial mechanisms in Sections~\ref{subsubsec:lambda_u} and~\ref{subsubsec:patrol_radius}: larger fleets heighten the sensitivity of $M_{-1,{\rm r}}$ to channel activity and force lower $p_{{\rm A},{\rm d}}^\star$, whereas wider patrol rings relax same-ring interference, simultaneously lowering the minimum delay and supporting more aggressive access.

\subsubsection{Effect of Patrol Radius on the Delay-Optimal \ac{HAP} Transmission Probability}
Figure~\ref{fig:optimal_p_vs_a} makes the preceding geometric effect explicit. With $n_{\rm H}=1$, full activity remains delay optimal because no same-ring interferer is present. For $n_{\rm H}\in\{5,10\}$, compact rings place multiple interferers at distances comparable to the serving \ac{HAP}, necessitating conservative access; widening $a$ disperses these interferers and raises $p_{{\rm A},{\rm d}}^\star$ monotonically in discrete grid steps. Notably, doubling the fleet from five to ten platforms approximately halves $p_{{\rm A},{\rm d}}^\star$ at every radius, revealing that both multi-platform deployments minimize local delay at a nearly identical mean number of simultaneously active \acp{HAP} per ring, $n_{\rm H}p_{{\rm A},{\rm d}}^\star$, which increases with $a$.

\subsubsection{Effect of the \ac{H2G} Elevation Mask on the Delay-Optimal Transmission Probability}
Figure~\ref{fig:popt_vs_EminH} evaluates $p_{{\rm A},{\rm d}}^\star$ against $E_{\min}^{\rm HG}$ for different anchor densities and fleet sizes. Consistent with Section~\ref{subsubsec:relay_elevation}, raising $E_{\min}^{\rm HG}$ prunes low-elevation interfering \acp{HAP}; conditioned on the serving \ac{HAP} remaining visible, this lowers the interference cost of simultaneous activity and increases $p_{{\rm A},{\rm d}}^\star$. Conversely, higher $\lambda_{\rm u}$ and larger $n_{\rm H}$ intensify other-ring and same-ring interference, decreasing $p_{{\rm A},{\rm d}}^\star$ and widening the mask interval over which probabilistic access outperforms full activity. For example, full activity first becomes delay-optimal at $E_{\min}^{\rm HG}\approx 3.5^\circ$ and $12^\circ$ for $n_{\rm H}=5$ at $\lambda_{\rm u}=10^{-5}$ and $10^{-4}$~km$^{-2}$, respectively, rising to approximately $12.5^\circ$ and $36.5^\circ$ when $n_{\rm H}=10$.

\begin{figure*}[t]
\centering
\subfloat[]
{\includegraphics[width = 0.23\textwidth]{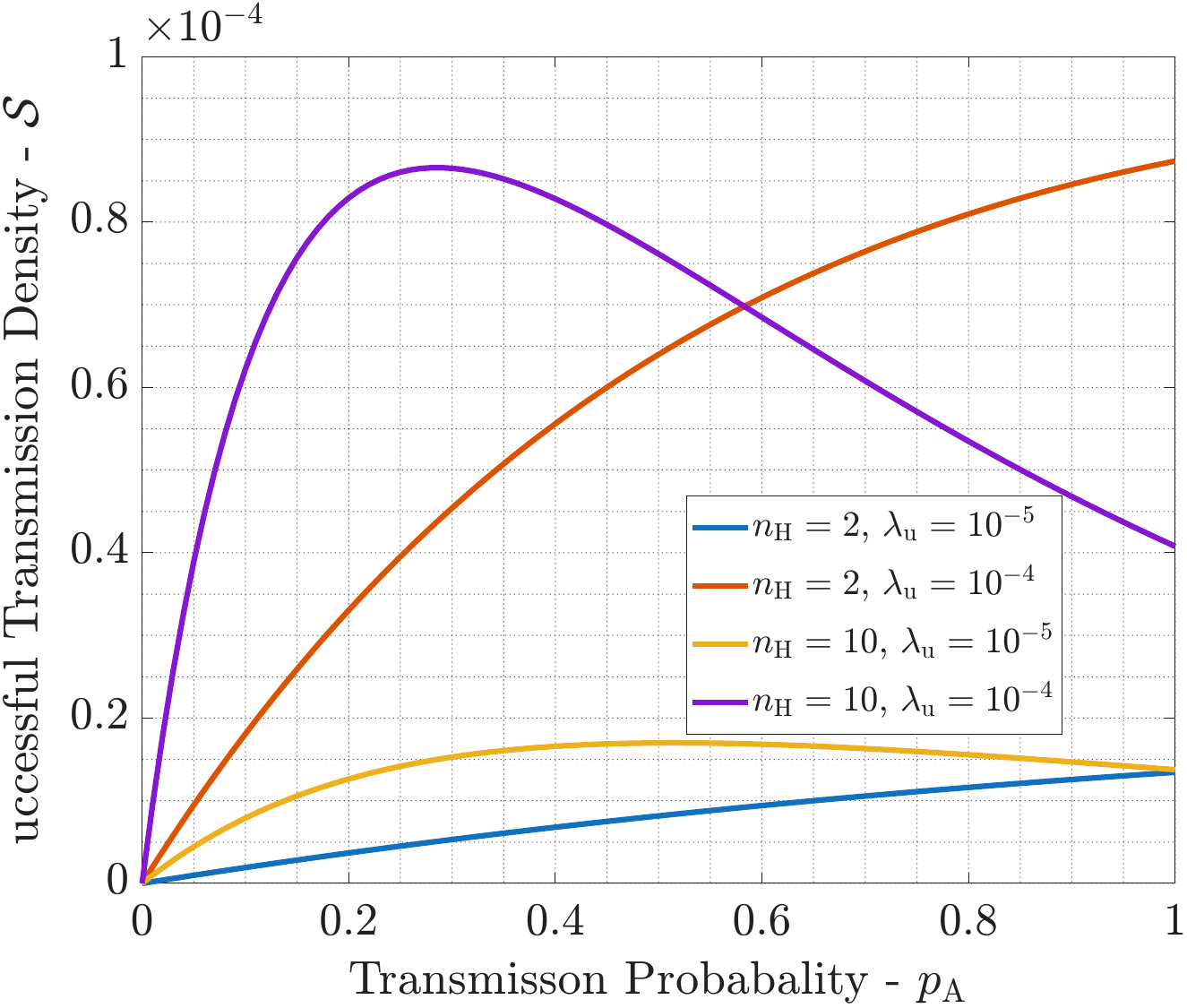}
\label{fig:density_successful_transmissions}}
\hfil
\subfloat[]
{\includegraphics[width = 0.23\textwidth]{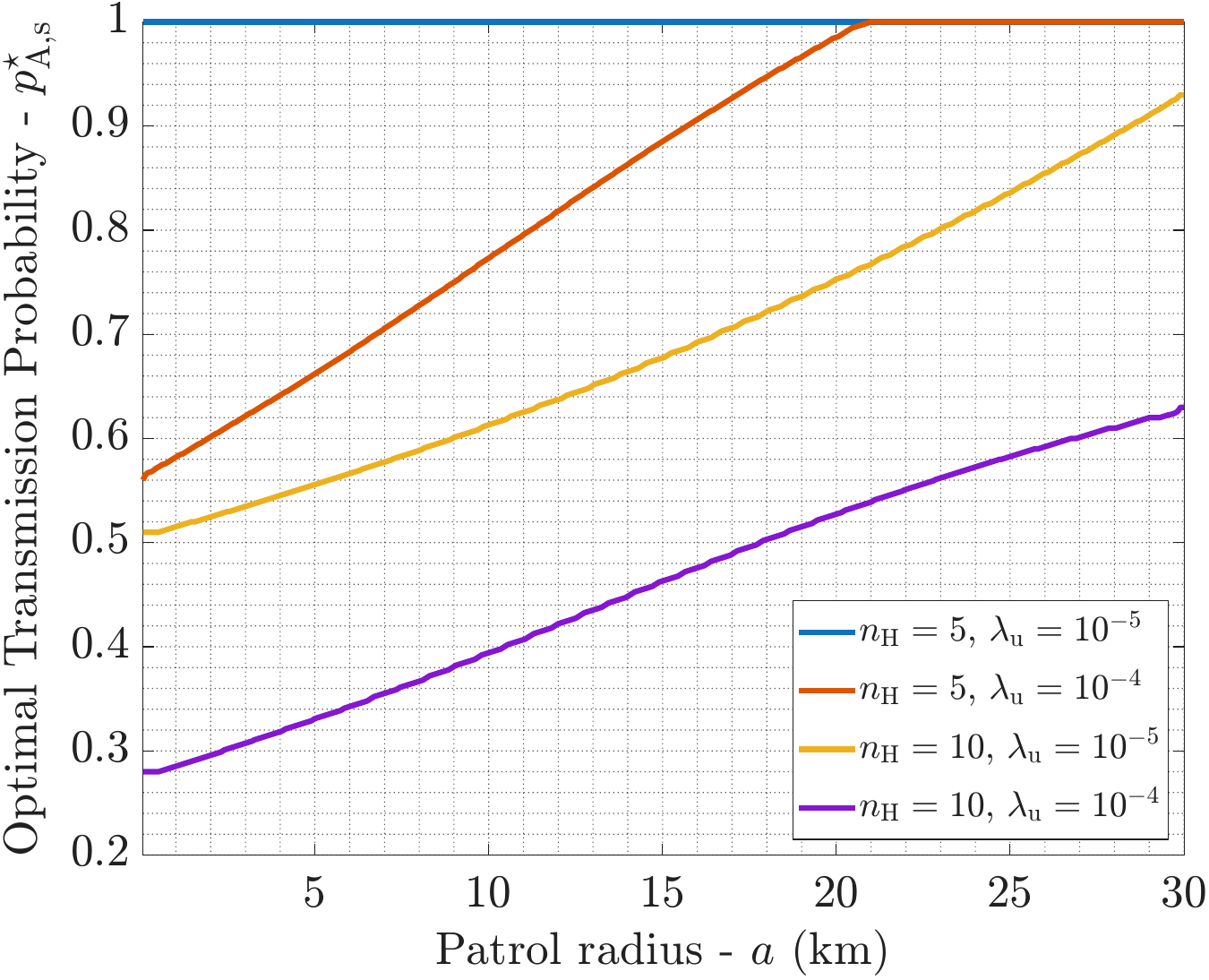}
\label{fig:popt_success_vs_a}}
\hfil
\subfloat[]
{\includegraphics[width = 0.23\textwidth]{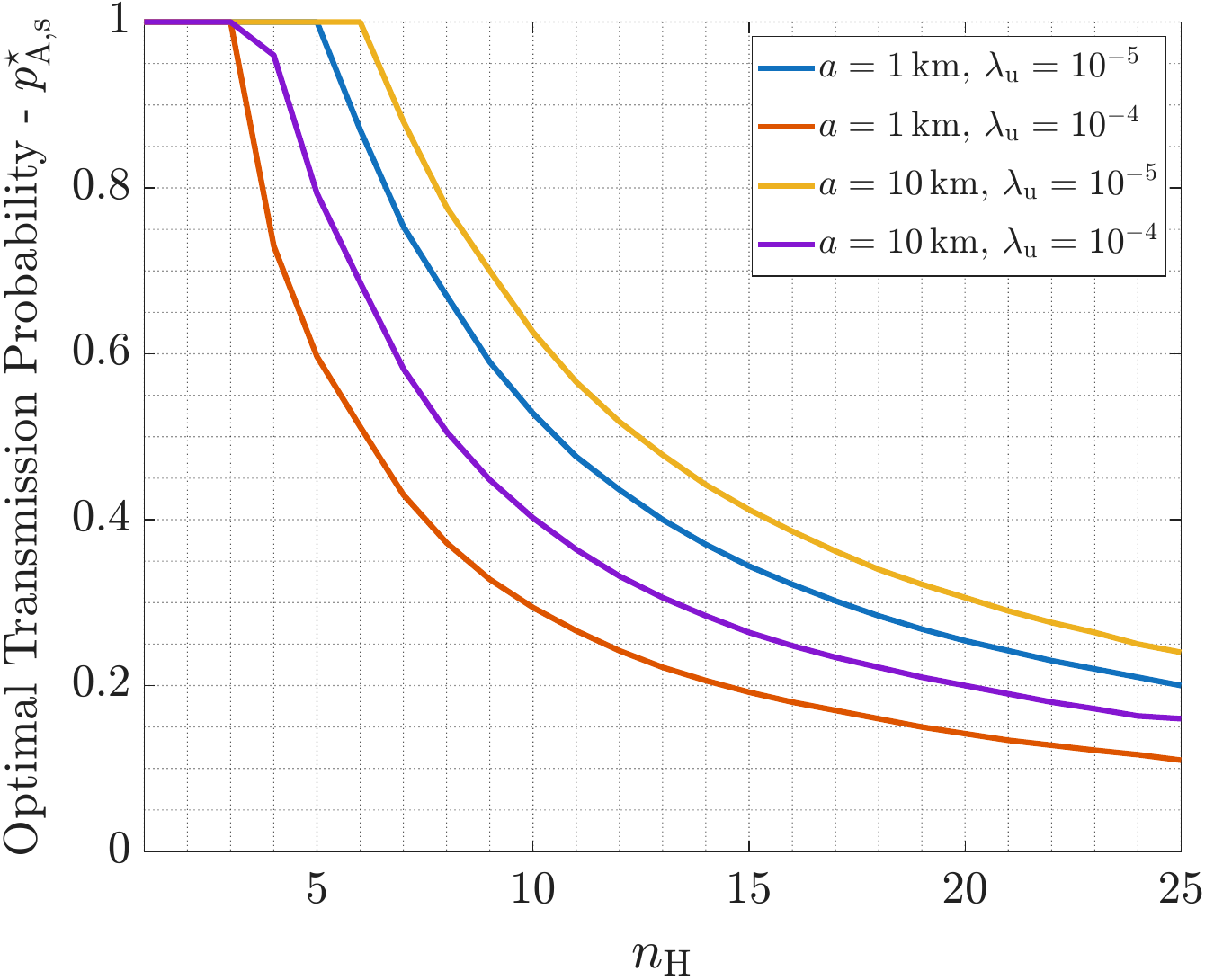}
\label{fig:optimal_p_vs_nH}}
\hfil
\subfloat[]
{\includegraphics[width = 0.23\textwidth]{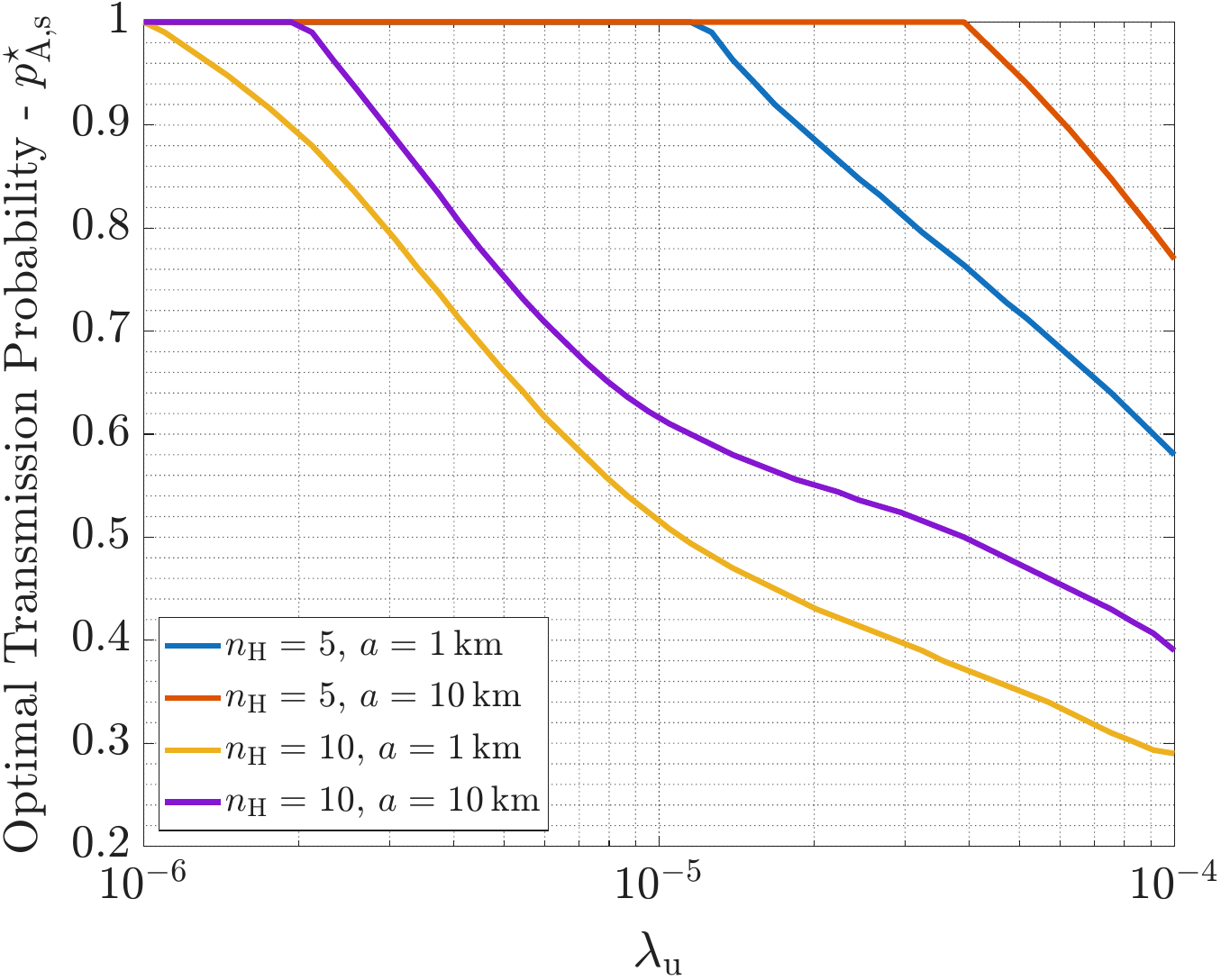}
\label{fig:optimal_p_vs_lambda_u}}
\caption{Successful-transmission-density results: (a) $\mathcal S$ versus $p_{\rm A}$ for different $(n_{\rm H},\lambda_{\rm u})$; and $p_{{\rm A},{\rm s}}^\star$ versus (b) $a$ for different $(n_{\rm H},\lambda_{\rm u})$, (c) $n_{\rm H}$ for different $(a,\lambda_{\rm u})$, and (d) $\lambda_{\rm u}$ for different $(n_{\rm H},a)$.}
\label{fig:r_b_7}
\end{figure*}

\subsubsection{Successful Relay Transmission Density}
Figure~\ref{fig:density_successful_transmissions} plots $\mathcal S = \lambda_{\rm u}n_{\rm H}p_{\rm A}M_{1,{\rm r}}$ versus $p_{\rm A}$ across different $(n_{\rm H},\lambda_{\rm u})$. For $n_{\rm H}=2$, the gain from additional transmission opportunities outweighs the interference throughout the considered range of $p_{\rm A}$, making full activity optimal at both anchor densities. For $n_{\rm H}=10$, stronger intra- and inter-ring interference (Section~\ref{subsubsec:lambda_u}) creates an interior maximum that shifts toward smaller $p_{\rm A}$ as $\lambda_{\rm u}$ increases. More importantly, the figure distinguishes spatial densification from per-ring fleet expansion. Increasing $\lambda_{\rm u}$ substantially raises the achievable $\mathcal S$ through greater spatial reuse despite lowering individual-link reliability. By contrast, expanding $n_{\rm H}$ within existing rings yields no comparable benefit in the denser deployment: at $\lambda_{\rm u}=10^{-4}$~km$^{-2}$, $n_{\rm H}=2$ and $n_{\rm H}=10$ achieve nearly identical maxima of $8.74\times 10^{-5}$ and $8.66\times 10^{-5}$~km$^{-2}$ per slot, respectively. This indicates that, for the considered denser deployment, increasing the fleet size primarily necessitates more controlled channel access rather than providing additional gains in spatial transmission efficiency

\subsubsection{Optimal Transmission Probability versus Patrol Radius}
Figure~\ref{fig:popt_success_vs_a} shows the density maximizing access probability $p_{{\rm A},{\rm s}}^\star$ as a function of $a$. Because the attempt density $\lambda_{\rm u}n_{\rm H}p_{\rm A}$ in \eqref{eq:successful_transmission_density} is independent of $a$, patrol radius affects $\mathcal S$ solely through the first moment $M_{1,{\rm r}}$. Consistent with Fig.~\ref{fig:optimal_p_vs_a}, doubling the fleet from five to ten platforms at the smallest radius and $\lambda_{\rm u}=10^{-4}$~km$^{-2}$ exactly halves $p_{{\rm A},{\rm s}}^\star$ from $0.56$ to $0.28$, preserving a common optimal rate of $2.8$ attempts per ring per slot ($2.8\times 10^{-4}$~km$^{-2}$ per slot). As $a$ increases, reduced same-ring interference permits higher activity, though the attainable access level remains bounded by other-ring interference.

\subsubsection{Optimal Transmission Probability versus Patrol-Ring Population}
Figure~\ref{fig:optimal_p_vs_nH} confirms this activity regulation over a wider range of fleet sizes. Full activity is optimal for small fleets, but $p_{{\rm A},{\rm s}}^\star$ decreases once same-ring interference becomes material. For $7\leq n_{\rm H}\leq25$, the product $n_{\rm H}p_{{\rm A},{\rm s}}^\star$ is approximately constant for each patrol radius and anchor density, implying an approximately inverse dependence of the optimizer on fleet size over the evaluated range. The supported activity level is not universal: it is close to five and six for $a=1$ and $10$~km at $\lambda_{\rm u}=10^{-5}$~km$^{-2}$, but falls to approximately three and four at $\lambda_{\rm u}=10^{-4}$~km$^{-2}$ because of stronger other-ring interference.

\subsubsection{Optimal Transmission Probability versus Patrol-Anchor Intensity}
Figure~\ref{fig:optimal_p_vs_lambda_u} illustrates $p_{{\rm A},{\rm s}}^\star$ versus $\lambda_{\rm u}$; curves for $n_{\rm H}=2$ are omitted because full activity remains optimal throughout. Although $\lambda_{\rm u}$ appears as an explicit prefactor in \eqref{eq:successful_transmission_density}, it cancels from the optimization in \eqref{eq:ALOHA_optimization}, so anchor density influences $p_{{\rm A},{\rm s}}^\star$ solely through the \ac{H2G} moment. As $\lambda_{\rm u}$ rises, the growing marginal interference penalty of concurrent transmissions progressively lowers $p_{{\rm A},{\rm s}}^\star$. In line with Sections~\ref{subsubsec:lambda_u} and~\ref{subsubsec:patrol_radius}, wider patrol rings extend the anchor-density range over which full activity remains optimal, whereas larger fleets force probabilistic backoff even in sparse anchor deployments.

\subsection{System Design Insights}
\label{subsec:system_design_insights}
The analytical and numerical results lead to the following design observations.

\textbf{1) Constellation design and architecture selection: } The numbers of orbital planes and satellites per plane should be selected jointly with the direct-link elevation mask. Even for a fixed total satellite population, changing the allocation across orbital planes affects both serving-satellite availability and interference. For example, redistributing $1000$ satellites from $20$ to $50$ planes increases the maximum direct coverage by approximately $4.2$ percentage points and shifts the corresponding optimal elevation mask by $5^\circ$ in Fig.~\ref{fig:coverage_vs_emin_LG}. The preferred transmission architecture also depends on the constellation dimensions. Figure~\ref{fig:direct_vs_relay_M} shows that relaying is beneficial when direct satellite visibility is limited or \ac{L2G} interference is strong, whereas direct transmission can provide higher coverage at intermediate constellation sizes.

\textbf{2) Anchor intensity, fleet size, and patrol radius: } Increasing the patrol-anchor intensity and increasing the number of platforms per ring have different effects. A higher anchor density introduces more patrol regions and can increase the number of successful transmissions per unit area, even when the reliability of an individual link decreases. In contrast, adding more platforms to the same patrol ring strengthens same-ring interference and does not necessarily increase the successful relay transmission density, as shown in Fig.~\ref{fig:density_successful_transmissions}. Larger fleets therefore benefit from wider patrol rings, which spread the platforms spatially, and from lower anchor densities when coverage is the main objective (Figs.~\ref{fig:Pc_lambda_u} and \ref{fig:relay_vs_patrol_radius}).

\textbf{3) Elevation masks of the relay links: } Under the adopted noise-limited feeder model, the lowest admissible $E_{\min}^{\rm LH}$ maximizes \ac{L2H} availability. The \ac{H2G} elevation mask has a different role: increasing $E_{\min}^{\rm HG}$ removes low-elevation interferers but also reduces the probability of finding a visible serving \ac{HAP}. Therefore, $E_{\min}^{\rm HG}$ and $p_{\rm A}$ should be selected jointly (Figs.~\ref{fig:cov_vs_emin_leo} and \ref{fig:popt_vs_EminH}). Their selection should account for both average coverage and the fraction of users satisfying the target reliability $u$, as characterized by $\bar F_{\rm r}(u,\boldsymbol{\tau};p_{\rm A})$.

\textbf{4) Channel access depends on the performance objective: } The factorization in \eqref{eq:Mb_factorized} allows both $p_{{\rm A},{\rm s}}^\star$ and $p_{{\rm A},{\rm d}}^\star$ to be determined from the \ac{H2G} moments alone, without using the optical feeder-link statistics. However, maximizing successful transmission density and minimizing user delay may require different access probabilities. For example, with $n_{\rm H}=5$ and $\lambda_{\rm u}=10^{-5}$~km$^{-2}$, full activity maximizes $\mathcal S$, whereas a lower access probability minimizes $\mathcal D$ (Figs.~\ref{fig:result_delay_set} and~\ref{fig:popt_success_vs_a}). The access probability should therefore reflect the primary service objective.

\textbf{5) Scaling channel access with fleet size: } A common transmission probability should not be used for all fleet sizes. Figure~\ref{fig:optimal_p_vs_nH} shows that $n_{\rm H}p_{{\rm A},{\rm s}}^\star$ remains approximately constant for larger fleets over the evaluated range. This suggests reducing $p_{\rm A}$ approximately in inverse proportion to $n_{\rm H}$ so that the mean number of simultaneously active platforms per ring remains controlled. The appropriate number of active platforms is deployment dependent: wider patrol rings support more frequent transmission, whereas higher anchor densities require more conservative access (Figs.~\ref{fig:popt_success_vs_a} and \ref{fig:optimal_p_vs_lambda_u}).

\section{Conclusion}
\label{sec:conclusion}
This paper develops a unified spherical \ac{SG} framework for direct \ac{LEO}-to-ground communication and hybrid \ac{FSO}/\ac{RF} \ac{LEO}-\ac{HAP}-ground relaying. The framework preserves the orbital-plane dependence of a finite satellite constellation and the anchor-patrol dependence of the \ac{SCR-BCP} aerial tier, with visibility constraints imposed on the actual node locations. We derive the nearest-visible serving-distance distributions and generalized moments of the \acp{CSP} for all constituent links, and establish that tier independence and satellite isotropy yield exact factorization of the end-to-end relay moments into their feeder- and access-link components. This moment-based formulation jointly characterizes coverage probability, \ac{MD}, successful relay transmission density, and local delay under slotted ALOHA, while allowing both density- and delay-optimal access probabilities for a fixed deployment to be determined solely from the \ac{H2G} statistics.

The analytical and numerical results demonstrate that neither satellite nor aerial densification uniformly improves reliability, because serving availability and aggregate interference jointly depend on constellation dimensions, elevation masks, and patrol geometry. Under restricted direct visibility, \ac{HAP}-assisted relaying is particularly advantageous in sparse and dense constellations, whereas direct transmission can remain preferable at intermediate populations. Furthermore, the analysis distinguishes spatial anchor densification from per-ring fleet expansion and shows that optimal slotted-ALOHA activity depends on both deployment geometry and the performance objective, with spatial transmission efficiency and local delay generally favoring different operating points. Future work may incorporate orbital and patrol motion to examine how temporal variations in visibility, association, and interference affect link reliability and retransmission delay.

\bibliography{refs}
\bibliographystyle{ieeetr}

\section{Proof of Lemma~\ref{lem:DL_ccdf}}
\label{app:lemma1}
\begin{IEEEproof}
By \eqref{eq:shell_distance}, a satellite lies within distance $d$ of the user if and only if its geocentric separation satisfies $\theta\leq\xi(d)$. For an orbit with minimum separation $\zeta$, use the centered angular coordinate $\omega\in[-\pi,\pi)$ measured from the point closest to the user. The orbital geometry gives $\cos\theta=\cos\zeta\cos\omega$. Hence, when $\zeta\leq\xi(d)$, the satellite lies in the distance-$d$ cap if and only if
\begin{align*}
    |\omega|\leq\arccos\left(\frac{\cos\xi(d)}{\cos\zeta}\right).
\end{align*}
Dividing the eligible arc length by the full orbital circumference gives \eqref{eq:p_cap_LG}. Under the orbital-normal parametrization in Section~\ref{sec:system_model}, the polar angle has density $f_{\Phi_\ell}(v)=\tfrac12\sin v$ on $[0,\pi)$. Since $\zeta=|\Phi_\ell-\pi/2|$, its density is
\begin{align*}
    f_\zeta(\zeta)&=f_{\Phi_\ell}\left(\frac{\pi}{2}-\zeta\right)+f_{\Phi_\ell}\left(\frac{\pi}{2}+\zeta\right)\\
    &=\cos\zeta,\qquad0\leq\zeta\leq\frac{\pi}{2}.
\end{align*}
An orbit does not intersect the cap with probability
\begin{align*}
    \mathbb P\big(\zeta>\xi(d)\big) = \int_{\xi(d)}^{\pi/2}\cos\zeta\,\mathrm d\zeta = 1-\sin\xi(d).
\end{align*}
For an intersecting orbit, independence of its $M$ satellite phases gives the conditional void probability $[1-p_{\rm cap}(d,\zeta)]^M$. Averaging over the orbit orientation yields \eqref{eq:V_orbit_L}. Independence of the $N$ orbit configurations then gives the middle branch of \eqref{eq:lem_ccdf_DL}.

For $d<D_{\min}^{\rm LG}$, the distance ball does not reach the satellite shell. For $d>\mathcal D_{\rm LG}$, increasing the distance threshold admits no additional eligible satellites because $\xi(\mathcal D_{\rm LG})=\theta_{\max}^{\rm LG}$. These observations establish the remaining branches.
\end{IEEEproof}

\section{Proof of Lemma~\ref{lem:DLH_ccdf}}
\label{app:lemma3}
\begin{IEEEproof}
Fix a realization of the HAP tier for which the serving location $\mathbf Y_0$ exists. Its selection depends only on the HAP configuration, and $\|\mathbf Y_0\|=R_{\rm F}$. Independence of the two spatial tiers leaves the satellite process unchanged under this conditioning. Its isotropy further implies that the feeder-distance law depends on $R_{\rm F}$ but not on the angular location of $\mathbf Y_0$.

The argument of Lemma~\ref{lem:DL_ccdf} therefore applies with receiver radius $R_{\rm e}$ replaced by $R_{\rm F}$ and cap radius $\xi(d)$ replaced by $\xi_{\rm LH}(d)$. In particular, the minimum orbit-separation angle retains density $f_\zeta(\zeta)=\cos\zeta$. Averaging the orbit-wise void probability gives \eqref{eq:orbit_void_LH}, and independence of the $N$ orbit configurations gives the middle branch of \eqref{eq:DLH_ccdf}. The remaining branches follow from $D_{\min}^{\rm LH}$ and the visibility cutoff $\mathcal D_{\rm LH}$.
\end{IEEEproof}

\section{Proof of Theorem~\ref{thm:L2G_moments}}
\label{app:thm1}
\begin{IEEEproof}
For notational convenience, define
\begin{align}
    s \triangleq \frac{ \tau_{\rm LG}x^{\alpha_{\rm L}} }{ P_{\rm t,L}^{\rm(RF)}g_{\rm L} }.
    \label{eq:sL_Mb_definition}
\end{align}
All complex powers below are evaluated using the real logarithm of their positive real bases. The proof proceeds by conditioning on the serving distance, decomposing the conditional moment across the serving and non-serving orbital planes, and then averaging over the serving geometry.

\textit{1) Conditional moment and decomposition across orbital planes:} For orbital plane $\ell$, let $Z_\ell$ denote the distance from the typical user to its nearest visible satellite on that plane, with $Z_\ell=\infty$ when the plane contains no visible satellite. The overall serving distance is $D_{\rm LG} = \min_{\ell=1,\ldots,N}Z_\ell.$ Since the satellite phases are continuously distributed, the serving orbit is unique with probability one whenever $D_{\rm LG}<\infty$. Condition on the finite serving distance $D_{\rm LG}=x$ and relabel the unique serving orbit as orbit~$0$. Every remaining orbit then satisfies $Z_\ell>x$, for $\ell=1,\ldots,N-1.$

Let $\Psi_{{\rm s},{\rm L}}^{\rm I}$ denote the visible residual satellites on the serving orbit, and let $\Psi_{{\rm o},{\rm L}}^{{\rm I},(\ell)}$ denote the visible satellites on non-serving orbit $\ell$. The visible interferer set admits the disjoint decomposition
\begin{align}
    \Psi_{\rm L}^{\rm I} = \Psi_{{\rm s},{\rm L}}^{\rm I} \mathbin{\dot\cup} \left( \mathop{\dot\bigcup}_{\ell=1}^{N-1} \Psi_{{\rm o},{\rm L}}^{{\rm I},(\ell)} \right).
    \label{eq:L2G_interferer_orbit_partition_Mb}
\end{align}
For a visible satellite at $\mathbf X$, define its contribution to the $b$th power of the \ac{CSP} as $v_{b,{\rm L}}(x,\mathbf X) \triangleq \left[ 1+ \tau_{\rm LG} x^{\alpha_{\rm L}} \|\mathbf X-\mathbf n\|^{-\alpha_{\rm L}} \right]^{-b}.$ Using \eqref{eq:Ps_L2G_explicit}, the $b$th power of the \ac{CSP} is
\begin{align}
    &P_{s,{\rm L2G}} \left( \tau_{\rm LG}\mid\Psi_{\rm L} \right)^b = \exp\left( -b s\sigma_{\rm L}^{2} \right) \prod_{\mathbf X\in\Psi_{\rm L}^{\rm I}} v_{b,{\rm L}}(x,\mathbf X).
    \label{eq:Ps_L2G_power_b}
\end{align}
Substituting the orbit partition in
\eqref{eq:L2G_interferer_orbit_partition_Mb} into the product gives
\begin{align*}
    \prod_{\mathbf X\in\Psi_{\rm L}^{\rm I}} v_{b,{\rm L}}(x,\mathbf X) = \underbrace{ \prod_{\mathbf X\in\Psi_{{\rm s},{\rm L}}^{\rm I}} v_{b,{\rm L}}(x,\mathbf X) }_{ \mathcal J_{{\rm s},b}(x)} \prod_{\ell=1}^{N-1} \underbrace{ \prod_{\mathbf X\in \Psi_{{\rm o},{\rm L}}^{{\rm I},(\ell)}} v_{b,{\rm L}}(x,\mathbf X) }_{ \mathcal J_{{\rm o},b}^{(\ell)}(x)}.
\end{align*}
Here, $\mathcal J_{{\rm s},b}(x)$ is the moment functional of the serving orbit, whereas $\mathcal J_{{\rm o},b}^{(\ell)}(x)$ is the moment functional of non-serving orbit $\ell$. The orbital planes and their satellite phases are mutually independent. Conditioned on $D_{\rm LG}=x$ and the identity of the serving orbit, the serving-orbit configuration is conditioned to realize the minimum at $x$, while each non-serving orbit is independently conditioned on $Z_\ell>x$. Therefore,
\begin{align}
    &\mathbb E\Bigg[ \prod_{\mathbf X\in\Psi_{\rm L}^{\rm I}} v_{b,{\rm L}}(x,\mathbf X) \bigg| D_{\rm LG}=x \Bigg] = \nonumber \\
    &\hspace*{2cm} \mathbb E\Bigg[ \mathcal J_{{\rm s},b}(x) \prod_{\ell=1}^{N-1} \mathcal J_{{\rm o},b}^{(\ell)}(x) \bigg| D_{\rm LG}=x \Bigg] \nonumber\\ 
    &= \mathbb E\left[ \mathcal J_{{\rm s},b}(x) \middle| D_{\rm LG}=x \right] \times \prod_{\ell=1}^{N-1} \mathbb E\left[ \mathcal J_{{\rm o},b}^{(\ell)}(x) \middle| Z_\ell>x \right].
    \label{eq:L2G_moment_orbit_factorization}
\end{align}
The non-serving orbits are exchangeable. Define
\begin{align}
    \mathcal T_{{\rm s},b}(x) &\triangleq \mathbb E\left[ \mathcal J_{{\rm s},b}(x) \middle| D_{\rm LG}=x \right], \label{eq:Ts_b_definition}\\ 
    \mathcal T_{{\rm o},b}(x) &\triangleq \mathbb E\left[ \mathcal J_{{\rm o},b}^{(1)}(x) \middle| Z_1>x \right].
    \label{eq:To_b_definition}
\end{align}
Equation~\eqref{eq:L2G_moment_orbit_factorization} consequently becomes
\begin{align*}
    \mathbb E\Bigg[ \prod_{\mathbf X\in\Psi_{\rm L}^{\rm I}} v_{b,{\rm L}}(x,\mathbf X) \bigg| D_{\rm LG}=x \Bigg] = \mathcal T_{{\rm s},b}(x) \mathcal T_{{\rm o},b}(x)^{N-1}.
    % \label{eq:L2G_total_moment_factor}
\end{align*}
Hence,
\begin{align}
    &\mathbb E\left[ P_{s,{\rm L2G}} (\tau_{\rm LG}\mid\Psi_{\rm L})^b \middle| D_{\rm LG}=x \right] \nonumber\\ 
    &\qquad = \exp\left( -b s\sigma_{\rm L}^{2} \right) \mathcal T_{{\rm s},b}(x) \mathcal T_{{\rm o},b}(x)^{N-1}.
    \label{eq:conditional_Mb_L2G_orbits}
\end{align}
Averaging over the finite serving-distance density gives
\begin{align}
    &M_{b,{\rm L2G}}(\tau_{\rm LG}) = \int_{D_{\min}^{\rm LG}}^{\mathcal D_{\rm LG}} \exp\left( -b s\sigma_{\rm L}^{2} \right) \nonumber\\ 
    &\qquad\times \mathcal T_{{\rm s},b}(x) \mathcal T_{{\rm o},b}(x)^{N-1} f_{D_{\rm LG}}(x) \,\mathrm dx.
    \label{eq:Mb_L2G_orbit_decomposition}
\end{align}
It remains to evaluate the two orbit-wise moment functionals.

\textit{2) Orientation distribution of the serving orbit:} Recall from \eqref{eq:qL_void} that $q_{\rm L}(\zeta,x)$ is the probability that an orbit with closest-approach angle $\zeta$ contains no satellite within distance $x$ of the typical user. Averaging this conditional void probability over the isotropic orbit orientation gives the single-orbit void probability $V_{\rm orbit}(x)$ in \eqref{eq:Vorbit_cov}. Since the $N$ orbital planes are independent, the CCDF of the nearest visible satellite distance is $\mathbb P(D_{\rm LG}>x) = V_{\rm orbit}(x)^N.$ Differentiating gives the finite serving-distance density
\begin{align}
    f_{D_{\rm LG}}(x) &= -\frac{\mathrm d}{\mathrm dx} V_{\rm orbit}(x)^N \nonumber\\ 
    &= N V_{\rm orbit}(x)^{N-1} \left[ -V_{\rm orbit}'(x) \right].
    \label{eq:pdf_DLG_for_Mb}
\end{align}
For a particular orbit, the joint infinitesimal probability that its closest-approach angle lies in $[\zeta,\zeta+\mathrm d\zeta]$ and its nearest-satellite distance lies in $[x,x+\mathrm dx]$ is $\left[ -\frac{\partial}{\partial x} q_{\rm L}(\zeta,x) \right] \cos\zeta \,\mathrm d\zeta\,\mathrm dx.$ There are $N$ exchangeable choices for the serving orbit, and every other orbit must have no satellite within distance $x$. Let $\zeta_{\rm s}$ denote the minimum geocentric separation between the serving orbit and the radial direction of the typical user. Therefore,
\begin{align}
    &f_{D_{\rm LG},\zeta_{\rm s}}(x,\zeta) = N \left[ -\frac{\partial}{\partial x} q_{\rm L}(\zeta,x) \right] \cos\zeta V_{\rm orbit}(x)^{N-1}.
    \label{eq:joint_DLG_zeta_serv_Mb}
\end{align}
Dividing \eqref{eq:joint_DLG_zeta_serv_Mb} by \eqref{eq:pdf_DLG_for_Mb} gives
\begin{align}
    f_{\zeta_{\rm s}\mid D_{\rm LG}} (\zeta\mid x) &= \frac{ \left[ -\partial_xq_{\rm L}(\zeta,x) \right] \cos\zeta }{ -V_{\rm orbit}'(x) }, \,\, 0\leq\zeta<\xi(x).
    \label{eq:f_zeta_serv_L2G_Mb}
\end{align}
For $\zeta>\xi(x)$, the orbit does not intersect the distance-$x$ cap and $\partial_xq_{\rm L}(\zeta,x)=0$ almost everywhere.

\textit{3) Moment functional of the serving orbit:} Condition on $(D_{\rm LG},\zeta_{\rm s}) = (x,\zeta).$ One of the $M$ satellites on the serving orbit realizes the serving distance $x$. The remaining $M-1$ satellite phases lie outside the exclusion arc
\begin{align}
    \mathcal A_x(\zeta) \triangleq [-\pi,-\omega_x(\zeta)] \cup [\omega_x(\zeta),\pi].
    \label{eq:admissible_orbit_arc_Mb}
\end{align}
Conditioned on this exclusion event, the residual phases are independent and uniformly distributed over $\mathcal A_x(\zeta)$. Since $r_{\rm L}(\zeta,\omega) = r_{\rm L}(\zeta,-\omega),$ the two components of $\mathcal A_x(\zeta)$ can be folded onto $[\omega_x(\zeta),\pi]$. If $\widetilde\Omega=|\Omega|$ denotes the folded phase of a generic residual satellite, then $f_{\widetilde\Omega} (\omega\mid x,\zeta) = \frac{1}{ \pi-\omega_x(\zeta) }$, for $\omega_x(\zeta)\leq\omega\leq\pi.$ For a visible residual satellite at phase $\omega$, define $\ell_{b,{\rm L}} (x;\zeta,\omega) \triangleq \left[ 1+ \tau_{\rm LG} x^{\alpha_{\rm L}} r_{\rm L}(\zeta,\omega)^{-\alpha_{\rm L}} \right]^{-b}.$ A residual satellite with $\omega>\omega_{\rm v}(\zeta)$ lies outside the visibility arc and therefore contributes the factor one. Hence, the complete factor of a generic residual satellite is
\begin{align*}
    g_{b,{\rm L}} (x;\zeta,\omega) &\triangleq \ell_{b,{\rm L}} (x;\zeta,\omega) \mathbf 1 \left\{ \omega\leq\omega_{\rm v}(\zeta) \right\} + \mathbf 1 \left\{ \omega>\omega_{\rm v}(\zeta) \right\}.
\end{align*}
Averaging over its folded phase gives
\begin{align}
    &\mathbb E\left[ g_{b,{\rm L}} (x;\zeta,\widetilde\Omega) \middle| D_{\rm LG}=x,\zeta_{\rm s}=\zeta \right] = \nonumber \\
    &\hspace*{1cm} \int_{\omega_x(\zeta)}^\pi g_{b,{\rm L}} (x;\zeta,\omega) f_{\widetilde\Omega} (\omega\mid x,\zeta) \,\mathrm d\omega \nonumber\\ 
    &= \frac{1}{ \pi-\omega_x(\zeta) } \Bigg[ \int_{\omega_x(\zeta)}^{\omega_{\rm v}(\zeta)} \ell_{b,{\rm L}} (x;\zeta,\omega) \,\mathrm d\omega + \int_{\omega_{\rm v}(\zeta)}^\pi 1 \,\mathrm d\omega \Bigg] \nonumber\\ 
    &= \frac{1}{ \pi-\omega_x(\zeta) } \Bigg[ \pi-\omega_{\rm v}(\zeta) \nonumber \\
    &\hspace*{1cm}+ \int_{\omega_x(\zeta)}^{\omega_{\rm v}(\zeta)} \left( 1+ \tau_{\rm LG} x^{\alpha_{\rm L}} r_{\rm L}(\zeta,\omega)^{-\alpha_{\rm L}} \right)^{-b} \mathrm d\omega \Bigg] \nonumber \\
    &= \mathcal Q_{b,{\rm L}}(x,\zeta).
    \label{eq:single_satellite_Qb_L2G}
\end{align}
Let $\widetilde\Omega_1,\ldots,\widetilde\Omega_{M-1}$ denote the folded phases of the residual serving-orbit satellites. Their conditional independence gives
\begin{align}
    &\mathbb E\left[ \mathcal J_{{\rm s},b}(x) \middle| D_{\rm LG}=x, \zeta_{\rm s}=\zeta \right] \nonumber\\ 
    &\qquad = \mathbb E\left[ \prod_{m=1}^{M-1} g_{b,{\rm L}} (x;\zeta,\widetilde\Omega_m) \middle| D_{\rm LG}=x, \zeta_{\rm s}=\zeta \right] \nonumber\\ 
    &\qquad = \prod_{m=1}^{M-1} \mathbb E\left[ g_{b,{\rm L}} (x;\zeta,\widetilde\Omega_m) \middle| D_{\rm LG}=x, \zeta_{\rm s}=\zeta \right] \nonumber\\ 
    &\qquad = \mathcal Q_{b,{\rm L}} (x,\zeta)^{M-1}.
    \label{eq:serving_orbit_conditional_factor_Mb}
\end{align}
Deconditioning over the serving-orbit orientation yields
\begin{align}
    \mathcal T_{{\rm s},b}(x) &= \int_0^{\xi(x)} \mathcal Q_{b,{\rm L}} (x,\zeta)^{M-1} f_{\zeta_{\rm s}\mid D_{\rm LG}} (\zeta\mid x) \,\mathrm d\zeta.
    \label{eq:serving_orbit_b_contribution}
\end{align}

\textit{4) Moment functional of a non-serving orbit:} Consider one generic non-serving orbit, and let $Z_{\rm L}$ denote its nearest visible satellite distance. Given $D_{\rm LG}=x$, the orbit satisfies $Z_{\rm L}>x$. By Bayes' rule, its conditional orientation density is
\begin{align}
    f_{\zeta\mid Z_{\rm L}>x} (\zeta\mid x) &= \frac{ \mathbb P(Z_{\rm L}>x\mid\zeta) f_\zeta(\zeta) }{ \mathbb P(Z_{\rm L}>x) } \nonumber\\ 
    &= \frac{ q_{\rm L}(\zeta,x) \cos\zeta }{ V_{\rm orbit}(x) }, \qquad 0\leq\zeta\leq\frac{\pi}{2}.
    \label{eq:nonserving_orientation_Mb}
\end{align}
Conditioned on $(Z_{\rm L}>x,\zeta)$, all $M$ satellite phases are independent and uniform over $\mathcal A_x(\zeta)$. Let $\widetilde\Omega_1,\ldots,\widetilde\Omega_M$ denote their folded phases. The moment functional of this non-serving orbit satisfies
\begin{align}
    &\mathbb E\left[ \mathcal J_{{\rm o},b}^{(1)}(x) \middle| Z_{\rm L}>x,\zeta \right] \nonumber\\ 
    &\qquad = \mathbb E\left[ \prod_{m=1}^{M} g_{b,{\rm L}} (x;\zeta,\widetilde\Omega_m) \middle| Z_{\rm L}>x,\zeta \right] \nonumber\\ 
    &\qquad = \prod_{m=1}^{M} \mathbb E\left[ g_{b,{\rm L}} (x;\zeta,\widetilde\Omega_m) \middle| Z_{\rm L}>x,\zeta \right] \nonumber\\ 
    &\qquad = \mathcal Q_{b,{\rm L}} (x,\zeta)^M.
    \label{eq:nonserving_orbit_conditional_factor_Mb}
\end{align}
Averaging over the conditional orientation density gives
\begin{align}
    \mathcal T_{{\rm o},b}(x) &= \int_0^{\pi/2} \mathcal Q_{b,{\rm L}} (x,\zeta)^M f_{\zeta\mid Z_{\rm L}>x} (\zeta\mid x) \,\mathrm d\zeta \nonumber\\ 
    &= \frac{ \displaystyle \int_0^{\pi/2} q_{\rm L}(\zeta,x) \mathcal Q_{b,{\rm L}} (x,\zeta)^M \cos\zeta \,\mathrm d\zeta }{ V_{\rm orbit}(x) }.
    \label{eq:single_nonserving_orbit_Mb}
\end{align}
Since the $N-1$ non-serving orbits are conditionally independent and exchangeable, their aggregate contribution is
\begin{align}
    \prod_{\ell=1}^{N-1} \mathbb E\left[ \mathcal J_{{\rm o},b}^{(\ell)}(x) \middle| Z_\ell>x \right] = \mathcal T_{{\rm o},b}(x)^{N-1}.
    \label{eq:all_nonserving_orbits_Mb}
\end{align}

\textit{5) Averaging over the serving distance:} Substituting the serving- and non-serving-orbit moment contributions into \eqref{eq:Mb_L2G_orbit_decomposition}, and then simplifying the resulting normalization factors, gives
\begin{align}
    &M_{b,{\rm L2G}}(\tau_{\rm LG}) \overset{(a)}{=} \int_{D_{\min}^{\rm LG}}^{\mathcal D_{\rm LG}} \exp\left( -b s\sigma_{\rm L}^{2} \right) \nonumber\\ 
    &\hspace*{1cm} \times \left[ \int_0^{\xi(x)} \mathcal Q_{b,{\rm L}} (x,\zeta)^{M-1} f_{\zeta_{\rm s}\mid D_{\rm LG}} (\zeta\mid x) \,\mathrm d\zeta \right] \nonumber\\ 
    &\quad\times \left[ \frac{ \displaystyle \int_0^{\pi/2} q_{\rm L}(\zeta,x) \mathcal Q_{b,{\rm L}} (x,\zeta)^M \cos\zeta \,\mathrm d\zeta }{ V_{\rm orbit}(x) } \right]^{N-1}\!\!\! f_{D_{\rm LG}}(x) \,\mathrm dx \nonumber \\
    &\overset{(b)}{=} \int_{D_{\min}^{\rm LG}}^{\mathcal D_{\rm LG}} \exp\left( -b s\sigma_{\rm L}^{2} \right) \nonumber\\ 
    &\hspace*{1cm} \times \left[ \frac{ \displaystyle \int_0^{\xi(x)} \mathcal Q_{b,{\rm L}} (x,\zeta)^{M-1} \left[ -\partial_xq_{\rm L}(\zeta,x) \right] \cos\zeta \,\mathrm d\zeta }{ -V_{\rm orbit}'(x) } \right] \nonumber\\ 
    &\quad\times \left[ \frac{ \displaystyle \int_0^{\pi/2} q_{\rm L}(\zeta,x) \mathcal Q_{b,{\rm L}} (x,\zeta)^M \cos\zeta \,\mathrm d\zeta }{ V_{\rm orbit}(x) } \right]^{N-1} \nonumber\\ &\quad\times N V_{\rm orbit}(x)^{N-1} \left[ -V_{\rm orbit}'(x) \right] \,\mathrm dx \nonumber \\
    &\overset{(c)}{=} N \int_{D_{\min}^{\rm LG}}^{\mathcal D_{\rm LG}} \exp\left( -b s\sigma_{\rm L}^{2} \right) \nonumber\\ 
    &\hspace*{1cm} \times \Bigg[ \int_0^{\xi(x)} \mathcal Q_{b,{\rm L}} (x,\zeta)^{M-1} \left[ -\partial_xq_{\rm L}(\zeta,x) \right] \cos\zeta \,\mathrm d\zeta \Bigg] \nonumber\\ 
    &\quad\times \Bigg[ \int_0^{\pi/2} q_{\rm L}(\zeta,x) \mathcal Q_{b,{\rm L}} (x,\zeta)^M \cos\zeta \,\mathrm d\zeta \Bigg]^{N-1} \mathrm dx.
    \label{eq:Mb_L2G_precompact}
\end{align}
Step~(a) substitutes the serving-orbit contribution in \eqref{eq:serving_orbit_b_contribution} and the single non-serving-orbit contribution in \eqref{eq:single_nonserving_orbit_Mb} into \eqref{eq:Mb_L2G_orbit_decomposition}. Step~(b) uses the conditional serving-orbit orientation density in \eqref{eq:f_zeta_serv_L2G_Mb} and the serving-distance density in \eqref{eq:pdf_DLG_for_Mb}. Step~(c) cancels the factors $-V_{\rm orbit}'(x)$ and $V_{\rm orbit}(x)^{N-1}$ against their corresponding normalization terms. Equation~\eqref{eq:Mb_L2G_precompact} is the complete generalized-moment expression before compactification.

\textit{6) Compact representation:} From \eqref{eq:Qb_Bb_L_relation},
\begin{align}
    q_{\rm L}(\zeta,x) \mathcal Q_{b,{\rm L}}(x,\zeta)^M &= \left( 1-\frac{\omega_x(\zeta)}{\pi} \right)^M \mathcal Q_{b,{\rm L}}(x,\zeta)^M \nonumber\\ 
    &= \mathcal B_{b,{\rm L}}(x,\zeta)^M.
    \label{eq:nonserving_cancellation_Mb_L2G}
\end{align}
Moreover,
\begin{align}
    -\frac{\partial}{\partial x} q_{\rm L}(\zeta,x) &= -\frac{\partial}{\partial x} \left( 1-\frac{\omega_x(\zeta)}{\pi} \right)^M \nonumber\\ 
    &= \frac{M}{\pi} \left( 1-\frac{\omega_x(\zeta)}{\pi} \right)^{M-1} \frac{\partial\omega_x(\zeta)}{\partial x}.
    \label{eq:qL_derivative_Mb}
\end{align}
Multiplying \eqref{eq:qL_derivative_Mb} by $\mathcal Q_{b,{\rm L}}(x,\zeta)^{M-1}$ and using \eqref{eq:Qb_Bb_L_relation} yields
\begin{align}
    &\mathcal Q_{b,{\rm L}}(x,\zeta)^{M-1} \left[ -\partial_xq_{\rm L}(\zeta,x) \right] = \frac{M}{\pi} \mathcal B_{b,{\rm L}}(x,\zeta)^{M-1} \frac{\partial\omega_x(\zeta)}{\partial x}.
    \label{eq:serving_cancellation_Mb_L2G}
\end{align}
Applying \eqref{eq:nonserving_cancellation_Mb_L2G} and \eqref{eq:serving_cancellation_Mb_L2G} to \eqref{eq:Mb_L2G_precompact} gives
\begin{align}
    &M_{b,{\rm L2G}}(\tau_{\rm LG}) = \frac{NM}{\pi} \int_{D_{\min}^{\rm LG}}^{\mathcal D_{\rm LG}} \exp\left( -b s\sigma_{\rm L}^{2} \right) \nonumber\\ 
    &\hspace*{1cm} \times \left[ \int_0^{\xi(x)} \mathcal B_{b,{\rm L}} (x,\zeta)^{M-1} \frac{\partial\omega_x(\zeta)}{\partial x} \cos\zeta \,\mathrm d\zeta \right] \nonumber\\ 
    &\hspace*{1cm}\times \left[ \int_0^{\pi/2} \mathcal B_{b,{\rm L}} (x,\zeta)^M \cos\zeta \,\mathrm d\zeta \right]^{N-1} \mathrm dx.
    \label{eq:Mb_L2G_compact_before_transform}
\end{align}
For $0\leq\zeta<\xi(x)$, differentiation of \eqref{eq:omega_x_LG} gives
\begin{align}
    \frac{\partial\omega_x(\zeta)}{\partial x} = \frac{x}{ R_{\rm L}R_{\rm e} \sqrt{ \cos^2\zeta-\cos^2\xi(x) } }.
    \label{eq:domega_dx_Mb_L2G}
\end{align}
The endpoint singularity at $\zeta=\xi(x)$ is integrable. Introduce the change of variables $\sin\zeta=\sin\xi(x)\cos\gamma,$ for $0\leq\gamma\leq\frac{\pi}{2}.$ Under this transformation,
\begin{align} 
    \zeta = \zeta_x(\gamma) &= \arcsin\left( \sin\xi(x)\cos\gamma \right), \label{eq:zeta_gamma_recall_Mb}\\ 
    \cos\zeta\,\mathrm d\zeta &= -\sin\xi(x)\sin\gamma\,\mathrm d\gamma, \label{eq:dzeta_gamma_Mb}\\ 
    \sqrt{ \cos^2\zeta-\cos^2\xi(x) } &= \sin\xi(x)\sin\gamma. \label{eq:sqrt_gamma_Mb} 
\end{align}
Consequently, using \eqref{eq:domega_dx_Mb_L2G},
\begin{align}
    \frac{\partial\omega_x(\zeta)}{\partial x} \cos\zeta\,\mathrm d\zeta &= \frac{x}{ R_{\rm L}R_{\rm e} \sqrt{ \cos^2\zeta-\cos^2\xi(x) } } \cos\zeta\,\mathrm d\zeta \nonumber\\ &= -\frac{x}{ R_{\rm L}R_{\rm e} } \,\mathrm d\gamma.
    \label{eq:jacobian_gamma_Mb_L2G}
\end{align}
Moreover, $\zeta=0$ corresponds to $\gamma=\pi/2$, whereas $\zeta=\xi(x)$ corresponds to $\gamma=0$. Substituting \eqref{eq:domega_dx_Mb_L2G}--\eqref{eq:jacobian_gamma_Mb_L2G} and reversing the transformed integration limits therefore gives
\begin{align}
    &\int_0^{\xi(x)} \mathcal B_{b,{\rm L}} (x,\zeta)^{M-1} \frac{\partial\omega_x(\zeta)}{\partial x} \cos\zeta \,\mathrm d\zeta \nonumber\\ 
    &\qquad = \frac{x}{ R_{\rm L}R_{\rm e} } \int_0^{\pi/2} \mathcal B_{b,{\rm L}} \left( x,\zeta_x(\gamma) \right)^{M-1} \,\mathrm d\gamma.
    \label{eq:serving_integral_gamma_Mb_L2G}
\end{align}
Finally, substituting \eqref{eq:serving_integral_gamma_Mb_L2G} into \eqref{eq:Mb_L2G_compact_before_transform} and using \eqref{eq:sL_Mb_definition} gives \eqref{eq:Mb_L2G_compact}.
\end{IEEEproof}

\section{Proof of Lemma~\ref{lem:L2H_moments}}
\label{app:lemma4}
\begin{IEEEproof}
Fix an existing serving \ac{HAP} at an arbitrary location $\mathbf Y_0=\mathbf y$ on the shell $\mathbb S_{R_{\rm F}}$. Since the \ac{LEO} process is independent of the \ac{HAP} tier and isotropic, the distribution of the nearest visible feeder distance depends on the radial distance $R_{\rm F}$, but not on the angular location of $\mathbf y$. We may therefore suppress $\mathbf y$ from the notation. From \eqref{eq:Ps_L2H_MD}, conditioned on a finite feeder distance $D_{\rm LH}=d$, the \ac{CSP} is
\begin{align}
    &P_{s,{\rm L2H}} \left( \tau_{\rm LH} \middle| D_{\rm LH}=d \right) = \bar F_{H_{\rm t}} \left( \frac{ \tau_{\rm LH} }{ \bar\gamma_{\rm LH}(d) } \right).
    \label{eq:Ps_L2H_conditioned_distance}
\end{align}
The feeder link is noise limited; hence, once $d$ is fixed, no additional information about the remaining satellite configuration is required to evaluate this probability. It follows that
\begin{align}
    P_{s,{\rm L2H}} \left( \tau_{\rm LH} \middle| D_{\rm LH}=d \right)^b = \left[ \bar F_{H_{\rm t}} \left( \frac{ \tau_{\rm LH} }{ \bar\gamma_{\rm LH}(d) } \right) \right]^b,
    \label{eq:Ps_L2H_power_b}
\end{align}
where the complex power is understood according to \eqref{eq:generic_moment_definition}. Applying the law of total expectation over the finite feeder-distance distribution gives
\begin{align}
    M_{b,{\rm L2H}} (\tau_{\rm LH}) &= \int_{D_{\min}^{\rm LH}}^{\mathcal D_{\rm LH}} \left[ \bar F_{H_{\rm t}} \left( \frac{ \tau_{\rm LH} }{ \bar\gamma_{\rm LH}(d) } \right) \right]^b f_{D_{\rm LH}}(d) \,\mathrm d d.
    \label{eq:Mb_L2H_CCDF_form}
\end{align}
This establishes the first equality in \eqref{eq:Mb_L2H_expanded}. Substituting \eqref{eq:pdf_DLH} and \eqref{eq:GG_ccdf_L2H} into \eqref{eq:Mb_L2H_CCDF_form} yields the second equality in \eqref{eq:Mb_L2H_expanded}.
\end{IEEEproof}

\section{Proof of Theorem~\ref{thm:H2G_moments}}
\label{app:thm2}
\begin{IEEEproof}
The proof proceeds by conditioning on the joint serving geometry, separating the moment contributions of the serving and non-serving patrol rings, and subsequently averaging over their spatial distributions. The resulting expression is then reduced to the compact form in \eqref{eq:Mb_H2G_compact}.

\textit{1) Conditional moment and decomposition across patrol rings:} Condition on the finite serving geometry $(D_{\rm HG},\varphi_{\rm s})=(x,\varphi)$, where $D_{\min}^{\rm HG}<x<\mathcal D_{\rm HG}$. From \eqref{eq:Ps_H2G_MD}, the $b$th power of the \ac{CSP} is
\begin{align}
    &P_{s,{\rm H2G}}(\tau_{\rm HG}\mid\Phi_{\rm H})^b \nonumber\\ 
    &\quad= \prod_{\mathbf Y\in\Phi_{\rm H}^{\rm I}} \left[ 1-p_{\rm A} + \frac{p_{\rm A}}{ 1+\tau_{\rm HG}x^{\alpha_{\rm H}} \|\mathbf Y-\mathbf n\|^{-\alpha_{\rm H}} } \right]^b.
    \label{eq:Ps_H2G_power_MD}
\end{align}
For notational convenience, define the contribution of a visible
interfering platform at $\mathbf Y$ as $v_{b,{\rm H}}(x,\mathbf Y;p_{\rm A}) = \left[ 1-p_{\rm A} + \frac{p_{\rm A}}{ 1+\tau_{\rm HG}x^{\alpha_{\rm H}} \|\mathbf Y-\mathbf n\|^{-\alpha_{\rm H}} } \right]^b.$ Let $\Phi_{{\rm s},{\rm H}}^{\rm I}$ denote the potential visible interferers on the serving patrol ring, and let $\Phi_{{\rm o},{\rm H}}^{\rm I}$ denote those associated with all non-serving patrol rings. The potential visible interferer set admits the disjoint decomposition $\Phi_{\rm H}^{\rm I} = \Phi_{{\rm s},{\rm H}}^{\rm I} \mathbin{\dot\cup} \Phi_{{\rm o},{\rm H}}^{\rm I}.$ Substituting this partition into \eqref{eq:Ps_H2G_power_MD} gives
\begin{align}
    &P_{s,{\rm H2G}}(\tau_{\rm HG}\mid\Phi_{\rm H})^b = \prod_{\mathbf Y\in\Phi_{\rm H}^{\rm I}} v_{b,{\rm H}}(x,\mathbf Y;p_{\rm A}) \nonumber\\
    &= \underbrace{ \prod_{\mathbf Y\in\Phi_{{\rm s},{\rm H}}^{\rm I}} v_{b,{\rm H}}(x,\mathbf Y;p_{\rm A}) }_{\mathcal J_{{\rm s},b}(x;p_{\rm A})}  \underbrace{ \prod_{\mathbf Y\in\Phi_{{\rm o},{\rm H}}^{\rm I}} v_{b,{\rm H}}(x,\mathbf Y;p_{\rm A}) }_{\mathcal J_{{\rm o},b}(x;p_{\rm A})}.
    \label{eq:H2G_moment_product_partition}
\end{align}
Here, $\mathcal J_{{\rm s},b}(x;p_{\rm A})$ represents the moment contribution of the serving-ring interferers, whereas $\mathcal J_{{\rm o},b}(x;p_{\rm A})$ represents the combined contribution of the interferers on all other patrol rings. By the Slivnyak-Mecke theorem and the independence of the ring-wise platform configurations, conditioning on the serving geometry preserves the independence of the residual serving ring and the non-serving rings. The latter are subject only to the distance-$x$ exclusion condition, so their conditional distribution depends on $x$ but not on $\varphi$. Consequently,
\begin{align}
    &\mathbb E\left[ P_{s,{\rm H2G}}(\tau_{\rm HG}\mid\Phi_{\rm H})^b \middle| D_{\rm HG}=x,\varphi_{\rm s}=\varphi \right] \nonumber\\ 
    &= \mathbb E\left[ \mathcal J_{{\rm s},b}(x;p_{\rm A}) \mathcal J_{{\rm o},b}(x;p_{\rm A}) \middle| D_{\rm HG}=x,\varphi_{\rm s}=\varphi \right] \nonumber\\ 
    &= \underbrace{ \mathbb E\left[ \mathcal J_{{\rm s},b}(x;p_{\rm A}) \middle| D_{\rm HG}=x,\varphi_{\rm s}=\varphi \right] }_{\mathcal T_{{\rm s},b}(x,\varphi;p_{\rm A})} \nonumber \\
    &\qquad \times \underbrace{ \mathbb E\left[ \mathcal J_{{\rm o},b}(x;p_{\rm A}) \middle| D_{\rm HG}=x \right] }_{\mathcal T_{{\rm o},b}(x;p_{\rm A})}.
    \label{eq:conditional_H2G_moment_MD}
\end{align}
Thus, $\mathcal T_{{\rm s},b}$ and $\mathcal T_{{\rm o},b}$ are the conditional moment functionals of the serving ring and all non-serving rings, respectively. Averaging \eqref{eq:conditional_H2G_moment_MD} over the finite joint density of the serving distance and serving-anchor angle gives
\begin{align}
    &M_{b,{\rm H2G}}(\tau_{\rm HG};p_{\rm A}) = \int_{D_{\min}^{\rm HG}}^{\mathcal D_{\rm HG}} \int_0^\pi \mathcal T_{{\rm s},b}(x,\varphi;p_{\rm A}) \nonumber\\ 
    &\hspace*{2cm} \times \mathcal T_{{\rm o},b}(x;p_{\rm A}) f_{D_{\rm HG},\varphi_{\rm s}}(x,\varphi) \,\mathrm d\varphi\,\mathrm dx.
    \label{eq:Mb_H2G_ring_decomposition}
\end{align}
It remains to evaluate the two moment functionals.

\textit{2) Moment contribution of the serving ring:} Consider the patrol ring containing the serving \ac{HAP}. Conditioned on $(D_{\rm HG},\varphi_{\rm s})=(x,\varphi)$, one of the $n_{\rm H}$ platforms on this ring realizes the serving distance $x$. Since $x<\mathcal D_{\rm HG}$, every platform within distance $x$ is necessarily visible. Consequently, each of the remaining $n_{\rm H}-1$ platforms must satisfy $d(\varphi,\alpha)>x$. The corresponding admissible angular set is $\mathcal A_{x,{\rm H}}(\varphi) \triangleq \left[ \alpha_0(x,\varphi), 2\pi-\alpha_0(x,\varphi) \right].$ Before conditioning, the platform phases on the ring are independent and uniformly distributed on $[0,2\pi)$. By exchangeability of the binomial platform locations, conditioned on one platform realizing the serving distance $x$, the remaining $n_{\rm H}-1$ phases are independent and uniformly distributed over $\mathcal A_{x,{\rm H}}(\varphi)$. Thus, for a generic residual platform, the conditional phase density is $f_{\alpha\mid d>x}(\alpha\mid\varphi,x) = \frac{ \mathbf 1\{\alpha\in\mathcal A_{x,{\rm H}}(\varphi)\} }{ 2[\pi-\alpha_0(x,\varphi)] }.$ As follows from \eqref{eq:d_phi_alpha_link_model}, $d(\varphi,\alpha)=d(\varphi,2\pi-\alpha).$ Therefore, we fold the admissible angular set onto $[\alpha_0(x,\varphi),\pi]$. Defining the folded phase as $\widetilde{\alpha}=\min\{\alpha,2\pi-\alpha\}$, its conditional density is
\begin{align}
    &f_{\widetilde{\alpha}\mid d>x}(\alpha\!\mid\!\varphi,x) \!=\! \frac{1}{\pi \!-\! \alpha_0(x,\varphi)},\quad \alpha_0(x,\varphi)\leq\alpha\leq\pi.
    \label{eq:folded_coordinate_Mb_H2G}
\end{align}
The nearest-distance exclusion and the visibility constraint play different roles. The former requires the residual platforms to lie farther than the serving platform, whereas the latter determines whether a residual platform can contribute interference. For a visible platform at folded phase $\alpha$, its contribution to the $b$th power of the \ac{CSP} is $\ell_{b,{\rm H}}(x;\varphi,\alpha;p_{\rm A}) \triangleq \left[ 1-p_{\rm A} + \frac{p_{\rm A}}{ 1+\tau_{\rm HG}x^{\alpha_{\rm H}} d(\varphi,\alpha)^{-\alpha_{\rm H}} } \right]^b.$ A platform outside the visibility region contributes the multiplicative factor one. Accordingly, define the complete single-platform factor as
\begin{align}
    g_{b,{\rm H}}(x;\varphi,\alpha;p_{\rm A}) &\triangleq
    \begin{cases}
        \ell_{b,{\rm H}}(x;\varphi,\alpha;p_{\rm A}), &d(\varphi,\alpha) \leq \mathcal D_{\rm HG},\\
        1, &d(\varphi,\alpha)>\mathcal D_{\rm HG}.
    \end{cases}
    \label{eq:complete_single_HAP_factor}
\end{align}
Over the folded admissible arc, the visible and invisible portions correspond, up to endpoints of zero angular measure, to $[\alpha_0(x,\varphi),\alpha_{\rm v}(\varphi)]$ and $[\alpha_{\rm v}(\varphi),\pi]$, respectively. Averaging~\eqref{eq:complete_single_HAP_factor} over the folded phase gives
\begin{align}
    &\mathbb E\left[ g_{b,{\rm H}}(x;\varphi,\widetilde{\alpha};p_{\rm A}) \middle| D_{\rm HG}=x,\varphi_{\rm s}=\varphi \right] \nonumber\\ 
    &= \int_{\alpha_0(x,\varphi)}^\pi g_{b,{\rm H}}(x;\varphi,\alpha;p_{\rm A})  f_{\widetilde{\alpha}\mid d>x} (\alpha\mid\varphi,x)\,\mathrm d\alpha \nonumber\\ 
    &= \frac{1}{\pi-\alpha_0(x,\varphi)} \Bigg[ \int_{\alpha_0(x,\varphi)}^{\alpha_{\rm v}(\varphi)} \ell_{b,{\rm H}}(x;\varphi,\alpha;p_{\rm A}) \,\mathrm d\alpha + \int_{\alpha_{\rm v}(\varphi)}^\pi 1\,\mathrm d\alpha \Bigg] \nonumber\\ 
    &= \frac{1}{\pi-\alpha_0(x,\varphi)} \Bigg[ \pi-\alpha_{\rm v}(\varphi) \nonumber\\ &\quad+ \int_{\alpha_0(x,\varphi)}^{\alpha_{\rm v}(\varphi)} \left( 1-p_{\rm A} + \frac{p_{\rm A}}{ 1+\tau_{\rm HG}x^{\alpha_{\rm H}} d(\varphi,\alpha)^{-\alpha_{\rm H}} } \right)^b \mathrm d\alpha \Bigg] \nonumber\\ 
    &= \mathcal Q_{b,{\rm H}}(x,\varphi;p_{\rm A}),
    \label{eq:single_HAP_moment_MD}
\end{align}
where the last equality follows from \eqref{eq:Qb_H_definition}. Let $\widetilde{\alpha}_1,\ldots,\widetilde{\alpha}_{n_{\rm H}-1}$ denote the folded phases of the residual platforms on the serving ring. Using their conditional independence, the serving-ring moment functional introduced in \eqref{eq:conditional_H2G_moment_MD} becomes
\begin{align}
    &\mathcal T_{{\rm s},b}(x,\varphi;p_{\rm A}) = \mathbb E\left[ \mathcal J_{{\rm s},b}(x;p_{\rm A}) \middle| D_{\rm HG}=x,\varphi_{\rm s}=\varphi \right] \nonumber\\ 
    &= \mathbb E\Bigg[ \prod_{k=1}^{n_{\rm H}-1} g_{b,{\rm H}} (x;\varphi,\widetilde{\alpha}_k;p_{\rm A}) \bigg| D_{\rm HG}=x,\varphi_{\rm s}=\varphi \Bigg] \nonumber\\ 
    &= \prod_{k=1}^{n_{\rm H}-1} \mathbb E\left[ g_{b,{\rm H}} (x;\varphi,\widetilde{\alpha}_k;p_{\rm A}) \middle| D_{\rm HG}=x,\varphi_{\rm s}=\varphi \right] \nonumber\\ 
    &= \prod_{k=1}^{n_{\rm H}-1} \mathcal Q_{b,{\rm H}}(x,\varphi;p_{\rm A}) = \mathcal Q_{b,{\rm H}}(x,\varphi;p_{\rm A})^{n_{\rm H}-1}.
    \label{eq:serving_ring_b_contribution}
\end{align}
For $n_{\rm H}=1$, the serving ring contains no residual platforms, and $\mathcal T_{{\rm s},b}(x,\varphi;p_{\rm A})=1$.

\textit{3) Moment contribution of a generic non-serving ring:} Consider a patrol ring associated with an anchor $\mathbf u$ at geocentric angle $\vartheta=\angle(\mathbf u,\mathbf n)$. Let $Z_{\rm v}(\mathbf u)$ denote the distance from the typical user to the nearest visible platform on this ring, with $Z_{\rm v}(\mathbf u)=\infty$ if the ring contains no visible platform. Conditioned on the global serving distance being $x$, every non-serving ring must satisfy the exclusion event $\mathcal E_{\mathbf u,x} \triangleq \{Z_{\rm v}(\mathbf u)>x\}.$ Since $x<\mathcal D_{\rm HG}$, this event is equivalent to requiring all $n_{\rm H}$ platforms on the ring to lie outside its distance-$x$ exclusion arc. Its probability is given by \eqref{eq:void_visible_ring_joint}, i.e., $\mathbb P(\mathcal E_{\mathbf u,x}\mid\mathbf u) = p_{{\rm void},{\rm B}}^{\rm v}(\vartheta,x).$ Whenever this probability is positive, conditioning on $\mathcal E_{\mathbf u,x}$ leaves the $n_{\rm H}$ platform phases independent and uniformly distributed over $\mathcal A_{x,{\rm H}}(\vartheta)$. Their folded phases therefore follow the density in \eqref{eq:folded_coordinate_Mb_H2G}, with $\varphi$ replaced by $\vartheta$.

Let $\mathcal J_{b,{\rm H}}(\mathbf u;x,p_{\rm A})$ denote the moment contribution of all platforms associated with the anchor $\mathbf u$. Using the complete single-platform factor in \eqref{eq:complete_single_HAP_factor}, we have
\begin{align}
    &\mathcal J_{b,{\rm H}}(\mathbf u;x,p_{\rm A}) \triangleq \prod_{k=1}^{n_{\rm H}} g_{b,{\rm H}} (x;\vartheta,\widetilde{\alpha}_k;p_{\rm A}).
    \label{eq:generic_ring_moment_functional}
\end{align}
Unlike the serving ring, where one platform is excluded from the interference contribution, all $n_{\rm H}$ platforms on a non-serving ring are potential interferers, subject to their individual visibility constraints. The conditional moment contribution of this ring is therefore
\begin{align}
    &\mathbb E\left[ \mathcal J_{b,{\rm H}}(\mathbf u;x,p_{\rm A}) \middle| \mathcal E_{\mathbf u,x},\!\mathbf u \right] \!=\! \mathbb E\left[ \prod_{k=1}^{n_{\rm H}} g_{b,{\rm H}} (x;\vartheta,\widetilde{\alpha}_k;p_{\rm A}) \bigg| \mathcal E_{\mathbf u,x},\!\mathbf u \right] \nonumber\\ 
    &= \prod_{k=1}^{n_{\rm H}} \mathbb E\left[ g_{b,{\rm H}} (x;\vartheta,\widetilde{\alpha}_k;p_{\rm A}) \middle| \mathcal E_{\mathbf u,x},\mathbf u \right] = \prod_{k=1}^{n_{\rm H}} \mathcal Q_{b,{\rm H}}(x,\vartheta;p_{\rm A}) \nonumber\\ 
    &= \mathcal Q_{b,{\rm H}}(x,\vartheta;p_{\rm A})^{n_{\rm H}}.
    \label{eq:ring_moment_conditional_MD}
\end{align}
The single-platform factor in \eqref{eq:ring_moment_conditional_MD} is identical to that derived for the residual serving-ring platforms in \eqref{eq:single_HAP_moment_MD}, since both follow the same conditional angular distribution. Combining the ring-wise exclusion probability with its conditional moment contribution gives
\begin{align}
    &\mathbb E\left[ \mathbf 1\{\mathcal E_{\mathbf u,x}\} \mathcal J_{b,{\rm H}}(\mathbf u;x,p_{\rm A}) \middle| \mathbf u \right] \nonumber\\ 
    &= \mathbb P(\mathcal E_{\mathbf u,x}\mid\mathbf u) \mathbb E\left[ \mathcal J_{b,{\rm H}}(\mathbf u;x,p_{\rm A}) \middle| \mathcal E_{\mathbf u,x},\mathbf u \right] \nonumber\\ 
    &= p_{{\rm void},{\rm B}}^{\rm v}(\vartheta,x) \mathcal Q_{b,{\rm H}}(x,\vartheta;p_{\rm A})^{n_{\rm H}}.
    \label{eq:ring_joint_void_moment_MD}
\end{align}
When the ring-wise exclusion probability is zero, both sides of \eqref{eq:ring_joint_void_moment_MD} are zero under the convention following \eqref{eq:Qb_H_definition}.

\textit{4) Aggregate moment contribution of all non-serving rings:} We now evaluate $\mathcal T_{{\rm o},b}(x;p_{\rm A})$ in \eqref{eq:conditional_H2G_moment_MD}. Let $\Phi_{\rm u}^{!}$ denote the remaining anchor process under the reduced Palm distribution at the serving anchor, before imposing the nearest-visible association condition. By the Slivnyak-Mecke theorem, $\Phi_{\rm u}^{!}$ is a homogeneous \ac{PPP} of intensity $\lambda_{\rm u}$ on $\mathbb S_{R_{\rm H}}$. The platform configurations associated with its anchors remain independently generated. Define the joint exclusion event of all non-serving rings as $\mathcal E_x \triangleq \bigcap_{\mathbf u\in\Phi_{\rm u}^{!}} \mathcal E_{\mathbf u,x}.$ Conditioning on the finite serving geometry imposes precisely $\mathcal E_x$ on the remaining marked anchor process. Denoting expectation and probability under the reduced Palm distribution by $\mathbb E^{!}$ and $\mathbb P^{!}$, respectively, we obtain
\begin{align}
    \mathcal T_{{\rm o},b}(x;p_{\rm A}) &= \mathbb E^{!}\left[ \mathcal J_{{\rm o},b}(x;p_{\rm A}) \middle| \mathcal E_x \right] \nonumber\\ 
    & = \mathbb E^{!}\Bigg[ \prod_{\mathbf u\in\Phi_{\rm u}^{!}} \mathcal J_{b,{\rm H}}(\mathbf u;x,p_{\rm A}) \bigg| \mathcal E_x \Bigg] \nonumber\\ 
    & = \frac{ \mathbb E^{!}\left[ \mathbf 1\{\mathcal E_x\} \displaystyle\prod_{\mathbf u\in\Phi_{\rm u}^{!}} \mathcal J_{b,{\rm H}}(\mathbf u;x,p_{\rm A}) \right] }{ \mathbb P^{!}(\mathcal E_x) }.
    \label{eq:other_ring_moment_ratio_MD}
\end{align}
We first evaluate the numerator of \eqref{eq:other_ring_moment_ratio_MD}. Since the joint exclusion event requires every non-serving ring to satisfy its own exclusion condition, $\mathbf 1\{\mathcal E_x\} = \prod_{\mathbf u\in\Phi_{\rm u}^{!}} \mathbf 1\{\mathcal E_{\mathbf u,x}\}.$ Consequently,
\begin{align}
    &\mathbb E^{!}\left[ \mathbf 1\{\mathcal E_x\} \prod_{\mathbf u\in\Phi_{\rm u}^{!}} \mathcal J_{b,{\rm H}}(\mathbf u;x,p_{\rm A}) \right] \nonumber \\
    &= \mathbb E^{!}\left[ \prod_{\mathbf u\in\Phi_{\rm u}^{!}} \mathbf 1\{\mathcal E_{\mathbf u,x}\} \mathcal J_{b,{\rm H}}(\mathbf u;x,p_{\rm A}) \right] \nonumber\\ 
    &\overset{(a)}{=} \mathbb E^{!}\Bigg[ \prod_{\mathbf u\in\Phi_{\rm u}^{!}} \mathbb E\left[ \mathbf 1\{\mathcal E_{\mathbf u,x}\} \mathcal J_{b,{\rm H}}(\mathbf u;x,p_{\rm A}) \middle| \mathbf u \right] \Bigg] \nonumber\\
    &\overset{(b)}{=} \mathbb E^{!}\Bigg[ \prod_{\mathbf u\in\Phi_{\rm u}^{!}} p_{{\rm void},{\rm B}}^{\rm v}(\vartheta_{\mathbf u},x) \mathcal Q_{b,{\rm H}} (x,\vartheta_{\mathbf u};p_{\rm A})^{n_{\rm H}} \Bigg],
    \label{eq:PGFL_moment_numerator_product_MD}
\end{align}
where $\vartheta_{\mathbf u}=\angle(\mathbf u,\mathbf n)$. Step~(a) follows from the independence of the platform configurations associated with different anchors, conditioned on the anchor process, and step~(b) follows from \eqref{eq:ring_joint_void_moment_MD}. The visibility constraint is imposed on the actual platform locations rather than on the patrol anchors. Hence, the PGFL is evaluated over the full spherical support of the anchor process. Using its angular intensity measure $2\pi\lambda_{\rm u}R_{\rm H}^{2}\sin\vartheta\,\mathrm d\vartheta$, we obtain
\begin{align}
    &\mathbb E^{!}\left[ \mathbf 1\{\mathcal E_x\} \prod_{\mathbf u\in\Phi_{\rm u}^{!}} \mathcal J_{b,{\rm H}}(\mathbf u;x,p_{\rm A}) \right] = \exp\Bigg( -2\pi\lambda_{\rm u}R_{\rm H}^{2} \nonumber \\
    &\int_0^\pi \Big[ 1-p_{{\rm void},{\rm B}}^{\rm v}(\vartheta,x)  \mathcal Q_{b,{\rm H}} (x,\vartheta;p_{\rm A})^{n_{\rm H}} \Big] \sin\vartheta\,\mathrm d\vartheta \Bigg).
    \label{eq:PGFL_moment_numerator_MD}
\end{align}
The PGFL also applies to complex moment orders, since the single-ring factors are bounded for fixed $b$ and $x$ and the anchor process has a finite intensity measure. Similarly, the denominator of \eqref{eq:other_ring_moment_ratio_MD} is
\begin{align}
    \mathbb P^{!}(\mathcal E_x) &= \mathbb E^{!}\left[ \prod_{\mathbf u\in\Phi_{\rm u}^{!}} \mathbf 1\{\mathcal E_{\mathbf u,x}\} \right] = \mathbb E^{!}\left[ \prod_{\mathbf u\in\Phi_{\rm u}^{!}} p_{{\rm void},{\rm B}}^{\rm v}(\vartheta_{\mathbf u},x) \right] \nonumber\\ 
    &= \exp\Bigg( -2\pi\lambda_{\rm u}R_{\rm H}^{2} \int_0^\pi \left[ 1-p_{{\rm void},{\rm B}}^{\rm v}(\vartheta,x) \right] \sin\vartheta\,\mathrm d\vartheta \Bigg) \nonumber\\ 
    &= V_{\rm H}(x),
    \label{eq:PGFL_moment_denominator_MD}
\end{align}
where the last equality follows from \eqref{eq:VH_unrestricted}. Substituting \eqref{eq:PGFL_moment_numerator_MD} and \eqref{eq:PGFL_moment_denominator_MD} into \eqref{eq:other_ring_moment_ratio_MD} gives
\begin{align}
    &\mathcal T_{{\rm o},b}(x;p_{\rm A}) = \frac{1}{V_{\rm H}(x)} \exp\bigg(\!\! -2\pi\lambda_{\rm u}R_{\rm H}^{2} \int_0^\pi \Big[ 1-p_{{\rm void},{\rm B}}^{\rm v}(\vartheta,x) \nonumber\\ &\hspace{2.0cm}\times \mathcal Q_{b,{\rm H}} (x,\vartheta;p_{\rm A})^{n_{\rm H}} \Big]\sin\vartheta\,\mathrm d\vartheta \bigg) \nonumber\\ 
    &= \exp\bigg( -2\pi\lambda_{\rm u}R_{\rm H}^{2} \int_0^\pi \Big[ 1-p_{{\rm void},{\rm B}}^{\rm v}(\vartheta,x)  \mathcal Q_{b,{\rm H}} (x,\vartheta;p_{\rm A})^{n_{\rm H}} \nonumber\\ 
    &\hspace{1.0cm}- \left( 1-p_{{\rm void},{\rm B}}^{\rm v}(\vartheta,x) \right) \Big]\sin\vartheta\,\mathrm d\vartheta \bigg) \nonumber\\ 
    &= \exp\bigg( -2\pi\lambda_{\rm u}R_{\rm H}^{2} \int_0^\pi p_{{\rm void},{\rm B}}^{\rm v}(\vartheta,x) \nonumber\\ &\hspace{2.0cm}\times \left[ 1-\mathcal Q_{b,{\rm H}} (x,\vartheta;p_{\rm A})^{n_{\rm H}} \right] \sin\vartheta\,\mathrm d\vartheta \bigg).
    \label{eq:other_rings_b_contribution}
\end{align}
This gives the aggregate conditional moment contribution of all non-serving patrol rings. The factor $p_{{\rm void},{\rm B}}^{\rm v}(\vartheta,x)$ in the integrand accounts for the nearest-visible association condition imposed on the non-serving rings.

\textit{5) Averaging over the serving geometry:} Substituting the serving-ring and non-serving-ring contributions into \eqref{eq:Mb_H2G_ring_decomposition} and using the joint serving-geometry density gives
\begin{align}
    &M_{b,{\rm H2G}}(\tau_{\rm HG};p_{\rm A}) \overset{(a)}{=} \int_{D_{\min}^{\rm HG}}^{\mathcal D_{\rm HG}} \int_0^\pi \mathcal Q_{b,{\rm H}} (x,\varphi;p_{\rm A})^{n_{\rm H}-1} \nonumber\\ 
    &\quad\times \exp\Bigg( -2\pi\lambda_{\rm u}R_{\rm H}^{2} \int_0^\pi p_{{\rm void},{\rm B}}^{\rm v}(\vartheta,x) \nonumber\\ 
    &\times \left[ 1-\mathcal Q_{b,{\rm H}} (x,\vartheta;p_{\rm A})^{n_{\rm H}} \right] \sin\vartheta\,\mathrm d\vartheta \Bigg) f_{D_{\rm HG},\varphi_{\rm s}}(x,\varphi) \,\mathrm d\varphi\,\mathrm dx \nonumber\\ 
    &\overset{(b)}{=} 2\pi\lambda_{\rm u}R_{\rm H}^{2} \int_{D_{\min}^{\rm HG}}^{\mathcal D_{\rm HG}} \int_0^\pi \mathcal Q_{b,{\rm H}} (x,\varphi;p_{\rm A})^{n_{\rm H}-1} \nonumber \\
    &\qquad \times \left[ -\partial_x p_{{\rm void},{\rm B}}^{\rm v}(\varphi,x) \right] \sin\varphi V_{\rm H}(x) \mathcal T_{{\rm o},b}(x;p_{\rm A}) \,\mathrm d\varphi\,\mathrm dx \nonumber\\ 
    &\overset{(c)}{=} 2\pi\lambda_{\rm u}R_{\rm H}^{2} \int_{D_{\min}^{\rm HG}}^{\mathcal D_{\rm HG}} \bigg[ \int_0^\pi \mathcal Q_{b,{\rm H}} (x,\varphi;p_{\rm A})^{n_{\rm H}-1} \nonumber \\
    &\times \left[ -\partial_x p_{{\rm void},{\rm B}}^{\rm v}(\varphi,x) \right] \sin\varphi\,\mathrm d\varphi \bigg]  \exp\bigg( -2\pi\lambda_{\rm u}R_{\rm H}^{2} \nonumber \\
    &\times \int_0^\pi \Big[ 1-p_{{\rm void},{\rm B}}^{\rm v}(\vartheta,x)  \mathcal Q_{b,{\rm H}} (x,\vartheta;p_{\rm A})^{n_{\rm H}} \Big] \sin\vartheta\,\mathrm d\vartheta \bigg) \mathrm dx.
    \label{eq:Mb_H2G_precompact}
\end{align}
Step~(a) substitutes the serving-ring contribution in \eqref{eq:serving_ring_b_contribution} and the aggregate non-serving-ring contribution in \eqref{eq:other_rings_b_contribution} into \eqref{eq:Mb_H2G_ring_decomposition}. Step~(b) uses the joint serving-geometry density in \eqref{eq:joint_pdf_DHG_phi_void}. Step~(c) follows by combining $V_{\rm H}(x)$ with $\mathcal T_{{\rm o},b}(x;p_{\rm A})$, which cancels the normalization factor introduced by the joint exclusion event in \eqref{eq:other_ring_moment_ratio_MD}.

In particular, the product $V_{\rm H}(x)\mathcal T_{{\rm o},b}(x;p_{\rm A})$ is precisely the numerator of \eqref{eq:other_ring_moment_ratio_MD}. Equation~\eqref{eq:Mb_H2G_precompact} therefore gives the generalized moment without the conditional normalization factors.

\textit{6) Compact representation:} Using the ring-wise void probability in \eqref{eq:void_visible_ring_joint} and the relation in \eqref{eq:Qb_Bb_relation}, we have
\begin{align}
    &p_{{\rm void},{\rm B}}^{\rm v}(\varphi,x) \mathcal Q_{b,{\rm H}} (x,\varphi;p_{\rm A})^{n_{\rm H}} \nonumber \\
    &\qquad = \left( 1-\frac{\alpha_0(x,\varphi)}{\pi} \right)^{n_{\rm H}} \mathcal Q_{b,{\rm H}} (x,\varphi;p_{\rm A})^{n_{\rm H}} \nonumber\\ 
    &\qquad= \left[ \left( 1-\frac{\alpha_0(x,\varphi)}{\pi} \right) \mathcal Q_{b,{\rm H}}(x,\varphi;p_{\rm A}) \right]^{n_{\rm H}} \nonumber\\ 
    &\qquad= \mathcal B_{b,{\rm H}} (x,\varphi;p_{\rm A})^{n_{\rm H}}.
    \label{eq:other_cancel_Mb_H2G}
\end{align}
Similarly, differentiating \eqref{eq:void_visible_ring_joint} with respect to $x$ gives, almost everywhere,
\begin{align}
    &-\partial_x p_{{\rm void},{\rm B}}^{\rm v}(\varphi,x) = -\frac{\partial}{\partial x} \left( 1-\frac{\alpha_0(x,\varphi)}{\pi} \right)^{n_{\rm H}} \nonumber\\ 
    &= \frac{n_{\rm H}}{\pi} \left( 1-\frac{\alpha_0(x,\varphi)}{\pi} \right)^{n_{\rm H}-1} \frac{\partial\alpha_0(x,\varphi)}{\partial x}.
    \label{eq:ring_void_derivative_Mb_H2G}
\end{align}
Multiplying \eqref{eq:ring_void_derivative_Mb_H2G} by $\mathcal Q_{b,{\rm H}}(x,\varphi;p_{\rm A})^{n_{\rm H}-1}$ and using \eqref{eq:Qb_Bb_relation} yields
\begin{align}
    &\mathcal Q_{b,{\rm H}} (x,\varphi;p_{\rm A})^{n_{\rm H}-1} \left[ -\partial_xp_{{\rm void},{\rm B}}^{\rm v}(\varphi,x) \right] \nonumber\\ 
    &= \frac{n_{\rm H}}{\pi} \left[ \left( 1-\frac{\alpha_0(x,\varphi)}{\pi} \right) \mathcal Q_{b,{\rm H}}(x,\varphi;p_{\rm A}) \right]^{n_{\rm H}-1} \frac{\partial\alpha_0(x,\varphi)}{\partial x} \nonumber\\ 
    &= \frac{n_{\rm H}}{\pi} \mathcal B_{b,{\rm H}} (x,\varphi;p_{\rm A})^{n_{\rm H}-1} \frac{\partial\alpha_0(x,\varphi)}{\partial x}.
    \label{eq:serv_cancel_Mb_H2G}
\end{align}
For $n_{\rm H}=1$, the zeroth powers are interpreted as empty products equal to one. Applying \eqref{eq:other_cancel_Mb_H2G} and \eqref{eq:serv_cancel_Mb_H2G} to \eqref{eq:Mb_H2G_precompact} gives
\begin{align}
    &M_{b,{\rm H2G}}(\tau_{\rm HG};p_{\rm A}) \!=\! 2n_{\rm H}\lambda_{\rm u}R_{\rm H}^{2}\! \int_{D_{\min}^{\rm HG}}^{\mathcal D_{\rm HG}}\! \bigg[\! \int_0^\pi \mathcal B_{b,{\rm H}} (x,\varphi;p_{\rm A})^{n_{\rm H}-1} \nonumber \\
    &\qquad \frac{\partial\alpha_0(x,\varphi)}{\partial x} \sin\varphi\,\mathrm d\varphi \bigg] \exp\bigg( -2\pi\lambda_{\rm u}R_{\rm H}^{2} \int_0^\pi \nonumber \\
    &\qquad \left[ 1-\mathcal B_{b,{\rm H}} (x,\vartheta;p_{\rm A})^{n_{\rm H}} \right] \sin\vartheta\,\mathrm d\vartheta \bigg) \mathrm dx.
    \label{eq:Mb_H2G_compact_before_derivative}
\end{align}
It remains to substitute the derivative of the exclusion half-angle. From \eqref{eq:alpha0_HG}, for $0<\varphi<\pi$ and $0<\Psi(\varphi,x)<2$,
\begin{align}
    \frac{\partial\alpha_0(x,\varphi)}{\partial x} &= \frac{\partial}{\partial x} \arccos\left(1-\Psi(\varphi,x)\right) \nonumber\\ 
    &= \frac{ \partial_x\Psi(\varphi,x) }{ \sqrt{1-[1-\Psi(\varphi,x)]^2} }.
    \label{eq:alpha0_derivative_intermediate_Mb}
\end{align}
Using the definition of $\Psi(\varphi,x)$ in \eqref{eq:Psi_HG_cov}, we have $\partial_x\Psi(\varphi,x) = \frac{x}{aR_{\rm e}\sin\varphi},$ and $1-[1-\Psi(\varphi,x)]^2=\Psi(\varphi,x)[2-\Psi(\varphi,x)].$ Consequently,
\begin{align}
    \frac{\partial\alpha_0(x,\varphi)}{\partial x} = \frac{x}{ aR_{\rm e}\sin\varphi \sqrt{\Psi(\varphi,x)[2-\Psi(\varphi,x)]} }.
    \label{eq:dalpha0_dx_H2G}
\end{align}
Outside the partial-intersection regime $0<\Psi(\varphi,x)<2$, the exclusion half-angle is constant and its derivative is zero almost everywhere. Thus,
\begin{align}
    &\int_0^\pi \mathcal B_{b,{\rm H}}(x,\varphi;p_{\rm A})^{n_{\rm H}-1} \frac{\partial\alpha_0(x,\varphi)}{\partial x} \sin\varphi\,\mathrm d\varphi \nonumber\\ 
    &= \frac{x}{aR_{\rm e}} \int_{\substack{ 0<\varphi<\pi:\\ 0<\Psi(\varphi,x)<2 }} \frac{ \mathcal B_{b,{\rm H}} (x,\varphi;p_{\rm A})^{n_{\rm H}-1} }{ \sqrt{\Psi(\varphi,x)[2-\Psi(\varphi,x)]} } \,\mathrm d\varphi.
    \label{eq:serving_integral_compact_Mb_H2G}
\end{align}
Substituting \eqref{eq:serving_integral_compact_Mb_H2G} into \eqref{eq:Mb_H2G_compact_before_derivative} yields the compact generalized-moment expression in \eqref{eq:Mb_H2G_compact}.
\end{IEEEproof}

\section{Proof of Lemma~\ref{lem:moment_factorization}}
\label{app:lemma5}
\begin{IEEEproof}
Recall that the static relay-network geometry is $\mathcal G=(\Psi_{\rm L},\Phi_{\rm H})$. From the \ac{CSP} in \eqref{eq:Ps_factorization_MD}, we have
\begin{align}
    P_s(\boldsymbol{\tau}\mid\mathcal G)^b = P_{s,{\rm L2H}} (\tau_{\rm LH}\mid\Psi_{\rm L},\mathbf Y_0)^b P_{s,{\rm H2G}} (\tau_{\rm HG}\mid\Phi_{\rm H})^b.
    \label{eq:Ps_relay_power_b}
\end{align}
Although the two spatial tiers are independent, the two \acp{CSP} share the serving-\ac{HAP} location $\mathbf Y_0$. To account for this common dependence, we first condition on the \ac{HAP} process $\Phi_{\rm H}$, which fixes the serving location $\mathbf Y_0$, the serving distance $D_{\rm HG}$, and the potential \ac{H2G} interferers. Using the generalized-moment definition in \eqref{eq:generic_moment_definition} and applying the law of iterated expectation gives
\begin{align}
    &M_{b,{\rm r}}(\boldsymbol{\tau};p_{\rm A}) = \mathbb E_{\Phi_{\rm H}}\Big[ P_{s,{\rm H2G}} (\tau_{\rm HG}\mid\Phi_{\rm H})^b \times \mathbb E_{\Psi_{\rm L}}\big[ \nonumber\\ 
    & P_{s,{\rm L2H}} (\tau_{\rm LH}\mid\Psi_{\rm L},\mathbf Y_0)^b; D_{\rm LH}<\infty \big| \Phi_{\rm H} \big]; D_{\rm HG}<\infty \Big],
    \label{eq:Mb_iterated_expectation}
\end{align}
where $\mathbb E[Z;B]$ denotes integration over the event $B$ without normalization, consistently with \eqref{eq:generic_moment_definition}.

For every realization admitting a serving \ac{HAP}, $\|\mathbf Y_0\|=R_{\rm F}$. Since the \ac{LEO} process is independent of $\Phi_{\rm H}$ and is isotropic, the conditional distribution of $D_{\rm LH}$ depends on the radial distance $R_{\rm F}$ but not on the angular location of $\mathbf Y_0$. Consequently, the inner expectation in \eqref{eq:Mb_iterated_expectation} can be evaluated using the feeder-distance density in \eqref{eq:pdf_DLH} as
\begin{align}
    &\mathbb E_{\Psi_{\rm L}}\left[ P_{s,{\rm L2H}} (\tau_{\rm LH}\mid\Psi_{\rm L},\mathbf Y_0)^b; D_{\rm LH}<\infty \middle| \Phi_{\rm H} \right] \nonumber\\ 
    &= \int_{D_{\min}^{\rm LH}}^{\mathcal D_{\rm LH}} \left[ \bar F_{H_{\rm t}} \left( \frac{\tau_{\rm LH}}{\bar\gamma_{\rm LH}(d)} \right) \right]^b f_{D_{\rm LH}}(d)\,\mathrm d d \overset{(a)}{=} M_{b,{\rm L2H}}(\tau_{\rm LH}),
    \label{eq:conditional_feeder_moment}
\end{align}
where step~(a) follows from Lemma~\ref{lem:L2H_moments}, in particular \eqref{eq:Mb_L2H_expanded}. Since $M_{b,{\rm L2H}}(\tau_{\rm LH})$ is independent of the realization of $\Phi_{\rm H}$, substituting \eqref{eq:conditional_feeder_moment} into \eqref{eq:Mb_iterated_expectation} gives
\begin{align}
    &M_{b,{\rm r}}(\boldsymbol{\tau};p_{\rm A}) \nonumber \\
    &= \mathbb E_{\Phi_{\rm H}}\left[ M_{b,{\rm L2H}}(\tau_{\rm LH}) P_{s,{\rm H2G}}(\tau_{\rm HG}\mid\Phi_{\rm H})^b; D_{\rm HG}<\infty \right] \nonumber\\ 
    &= M_{b,{\rm L2H}}(\tau_{\rm LH}) \mathbb E_{\Phi_{\rm H}}\left[ P_{s,{\rm H2G}}(\tau_{\rm HG}\mid\Phi_{\rm H})^b; D_{\rm HG}<\infty \right] \nonumber\\ 
    &\overset{(b)}{=} M_{b,{\rm L2H}}(\tau_{\rm LH}) M_{b,{\rm H2G}}(\tau_{\rm HG};p_{\rm A}),
    \label{eq:Mb_relay_factorization_proof}
\end{align}
where step~(b) follows from Theorem~\ref{thm:H2G_moments}, with the \ac{H2G} moment given in \eqref{eq:Mb_H2G_compact}. This establishes \eqref{eq:Mb_factorized}.
\end{IEEEproof}

\end{document}